\pdfoutput=1
\documentclass[11pt,a4paper]{article}
\usepackage[T1]{fontenc}
\usepackage{lmodern}
\usepackage[utf8]{inputenc}
\usepackage[english]{babel}
\usepackage{amsmath,amssymb,amsthm}
\usepackage[margin=2.3cm]{geometry}
\usepackage{graphicx,booktabs,xcolor,placeins,tikz,longtable}
\usepackage[colorlinks=true,linkcolor=blue!50!black,citecolor=blue!50!black,urlcolor=blue!50!black]{hyperref}
\numberwithin{equation}{section}
\newtheorem{theorem}{Theorem}[section]
\newtheorem{lemma}[theorem]{Lemma}
\newtheorem{prop}[theorem]{Proposition}
\newtheorem{proposition}[theorem]{Proposition}
\newtheorem{corollary}[theorem]{Corollary}
\theoremstyle{definition}
\newtheorem{definition}[theorem]{Definition}
\theoremstyle{remark}
\newtheorem{remark}[theorem]{Remark}
\theoremstyle{plain}
\newtheorem*{mainthm}{Main Theorem}
\newcommand{\Mf}{\mathcal M}
\newcommand{\D}{\mathcal D}
\newcommand{\Qc}{\mathcal Q}
\newcommand{\Pc}{\mathcal P}
\newcommand{\Ac}{\mathcal A}
\newcommand{\Rc}{\mathcal R}
\newcommand{\Tc}{\mathcal T}
\renewcommand{\le}{\leqslant}
\renewcommand{\ge}{\geqslant}

\allowdisplaybreaks

\title{The bifurcation set of the Kovalevskaya--Chaplygin--Yehia gyrostat.\\
I.~Center of mass on a principal axis of the quadratic potential}
\author{P.\,E.~Ryabov\thanks{Financial University under the Government of the Russian Federation, Moscow, Russia. E-mail: PERyabov@fa.ru.}}
\date{}

\begin{document}
\sloppy
\maketitle

\begin{abstract}
We consider the integrable Kovalevskaya--Chaplygin--Yehia gyrostat at zero area constant. This is a heavy rigid body
carrying a gyrostatic momentum $\lambda$ along the axis of dynamical symmetry and moving in a field with a linear
potential (coefficient $\gamma$) and a quadratic potential (coefficient $c$); we study the case where the center of mass
lies on a principal axis of the quadratic potential. The discriminant set of the polynomial associated with the spectral
curve consists of four curves $\D_1$--$\D_4$ in the plane of values of the energy integral and the additional Yehia
integral. Each curve corresponds to a critical subsystem defined by invariant relations; the motions on it reduce to
elliptic quadratures and generalize the Appelrot classes and the solutions of E.\,I.~Kharlamova and P.\,V.~Kharlamov.
The invariant relations of the subsystem corresponding to the parametric curve $\D_4$ are found by P.\,V.~Kharlamov's
method: the parameter of the curve is the value of a partial integral, and the phase variables are expressed explicitly
in terms of a single auxiliary variable. For $c=0$ this subsystem coincides with the solution of E.\,I.~Kharlamova and
P.\,V.~Kharlamov on the zero level of the area constant. The main result is as follows: for $\gamma\lambda c\ne0$ the
critical set of the momentum map on the symplectic leaf is the union of the four critical subsystems and the set of
equilibria; the image of the $k$th subsystem lies on the curve $\D_k$, and the equilibria are mapped to intersection
points of the curves. The key step is the exhaustion theorem, proved in Kovalevskaya-type variables. Thus the bifurcation
set and the bifurcation diagram are described completely.


\end{abstract}

\tableofcontents
\section{Introduction}\label{s:intro}

The problem of the motion of a heavy rigid body about a fixed point is one of the classical problems of analytical
mechanics. Among its exact solutions, a special place belongs to the case of S.\,V.~Kovalevskaya~\cite{Kow89}. For the
classical Kovalevskaya top, G.\,G.~Appelrot~\cite{Appel40} singled out four classes of especially remarkable motions
corresponding to multiple roots of an auxiliary polynomial; these classes also play a key role in modern topological
analysis~\cite{KhMP88,BF99}. S.\,A.~Chaplygin~\cite{Chap03} extended the Kovalevskaya conditions to the case of a
quadratic potential, and the generalization of the Kovalevskaya case to a gyrostat was obtained by
H.\,M.~Yehia~\cite{Yeh86,Yeh87}. The gyrostatic momentum destroys the classical structure of the additional integral, a
sum of squares, as well as its homogeneity: the new term is of third degree in the angular velocities, as in the
Goryachev--Chaplygin integral.

In this paper we consider the integrable Kovalevskaya--Chaplygin--Yehia gyrostat: a heavy rigid body with a fixed point
carrying a gyrostatic momentum along the axis of dynamical symmetry and moving in a field with linear and quadratic
potentials at zero area constant~\cite{Yeh87,RCD}. The Kovalevskaya--Yehia case, which corresponds to a linear field, has
been studied in detail: the bifurcation set was found in~\cite{KhR97,Ryab95,Gash95}, the topological invariants were
computed in~\cite{Mor07,Slav14}, and a complete description of the phase topology (the classification of critical points,
the bifurcation diagrams of the reduced systems, the Smale diagrams and the Fomenko--Zieschang invariants) was given
in~\cite{KhRKh16}. Adding a quadratic potential makes the picture considerably more complicated: the discriminant set
now consists of four components, among which there appears a straight line corresponding to common roots of the factors
of the spectral polynomial.

Let us briefly review previous work on the Kovalevskaya--Chaplygin--Goryachev--Yehia family. The generalization of the
Kovalevskaya--Chaplygin case to a potential with a singularity was first obtained by D.\,N.~Goryachev~\cite{Gor16}, and the
addition of a gyrostatic momentum along the axis of dynamical symmetry together with the corresponding additional
integral was found by H.\,M.~Yehia~\cite{Yeh96}. The case without the linear part of the potential (in the notation
of~\cite{RCD}, $\gamma=\delta=0$, where $\delta$ is the coefficient of the Goryachev term~\cite{Gor16}
$\delta\,\boldsymbol\alpha^2/\alpha_3^2$ in the Hamiltonian of the family~\cite{Yeh96}) leads to the Kirchhoff equations
with an additional integral of fourth degree; for this case the bifurcation set was constructed, the isoenergy manifolds
were studied and the Liouville classification with the Fomenko--Zieschang invariants was obtained in~\cite{OR01}, and the
bifurcation sets of this family were also studied in~\cite{Ryab99}. For the whole six-parameter family, the discriminant
surface was found in~\cite{RCD}, and for the center of mass on a principal axis of the quadratic potential the critical subsystems
were indicated there; one of them generalizes the solution of E.\,I.~Kharlamova and P.\,V.~Kharlamov to the case of a
quadratic potential. Explicit solutions of the critical subsystems of the integrable Kovalevskaya--Chaplygin family
($c_2=c_4=\lambda=\delta=0$, i.e., without gyrostatic momentum, with arbitrary $c_1=\gamma$ and normalization $c_3=1$)
were obtained in~\cite{NRS26}. For the center of mass on a principal axis with a diagonal quadratic part of the potential
($c_2=c_4=0$), with a gyrostatic momentum $\lambda$ and a singularity in the potential ($\delta$ arbitrary), a new class of
motions of the Kovalevskaya--Chaplygin--Goryachev--Yehia top was found in~\cite{Ryab27}: an invariant manifold
$Z_1=Z_2=0$ on the level $L=0$ on which the phase variables are expressed algebraically and the motion reduces to elliptic
quadratures. For $\delta=0$ this manifold coincides with the subsystem $\Mf_3$ of the present paper
(Section~\ref{s:M23}).

The central object of the paper is the bifurcation set of the momentum map. Let us recall the terminology. Consider the
momentum map
\[
J=L\times H\times F\colon \Pc^5\to\mathbb R^3 ,
\]
where $\Pc^5=\{\Gamma=1\}$, $H$ is the energy integral, $F$ is the Yehia integral, and $L$ is the area integral. Since $L$
is a Casimir function and is everywhere regular on $\Pc^5$, its levels
\[
\Pc_\ell^4=\{L=\ell\}\subset \Pc^5
\]
are smooth symplectic leaves. On a fixed leaf $\Pc_\ell^4$ we consider the restricted map
\[
J_\ell=H\times F\big|_{\Pc_\ell^4}\colon \Pc_\ell^4\to\mathbb R^2 .
\]
A point $x\in \Pc_\ell^4$ is called a critical point of the momentum map on this leaf if $\operatorname{rank}
dJ_\ell(x)<2$. The set of such points (the critical set) is stratified by rank:
\[
\mathcal C_\ell=\mathcal C_\ell^0\cup \mathcal C_\ell^1,\qquad
\mathcal C_\ell^i=\{x\in \Pc_\ell^4\mid \operatorname{rank} dJ_\ell(x)=i\}.
\]
Following~\cite[\S\,3.1]{KhMP88}, the \emph{bifurcation set} of the map $J_\ell$ is the set $\Sigma_\ell\subset\mathbb
R^2$ of points $(h,f)$ over which $J_\ell$ is not locally trivial, i.e., for no neighborhood $U$ of $(h,f)$ is the preimage
$J_\ell^{-1}(U)$ diffeomorphic to the direct product $J_\ell^{-1}(h,f)\times U$ with a compatible projection onto $U$. The
image of the critical set is always contained in $\Sigma_\ell$; since the fibers of $J_\ell$ are compact, the converse also
holds, so that $\Sigma_\ell=J_\ell(\mathcal C_\ell)$ is the set of critical values, i.e., the image of the set of points
where the rank drops. The set $\Sigma_\ell$ in the $(h,f)$-plane is also called the bifurcation diagram. The additional
Yehia integral exists only at zero area constant, so the main objects are the critical set $\mathcal C_0\subset \Pc_0^4$
and its image $\Sigma_0=J_0(\mathcal C_0)$. It is the bifurcation set that determines the critical subsystems and the
bifurcations of Liouville tori, and it serves as the basis for the topological analysis of the problem.

Let us note a methodological feature of finding the bifurcation set. If a real separation of variables is available, the
bifurcation diagram can be guessed as the set of multiple roots of the polynomial involved in the separation (in the
classical Kovalevskaya case this is a polynomial of degree five whose multiple roots determine the Appelrot
classes~\cite{Appel40}). If no real separation of variables is known, such a polynomial can be taken from the spectral
curve associated with a Lax representation. For certain values of the integrals this curve degenerates: it becomes
reducible or acquires a singular point. The bifurcation diagram is contained in the set of such values. In this way the
structure of the bifurcation diagram of the Kovalevskaya--Yehia gyrostat was predicted in~\cite{KhR97}; a rigorous proof
requires direct computations on the set of critical points~\cite{Ryab95,Gash95}. For the six-parameter integrable
Kovalevskaya--Chaplygin--Goryachev--Yehia family, of which the gyrostat under consideration is a special case, such a
polynomial $R(s)$ of degree five and its discriminant surface were found in~\cite{RCD}. There, for the center of mass on an
axis of the quadratic potential, the critical subsystems corresponding to the components of the discriminant set were
also indicated; however, the question of whether they exhaust the critical set remained open.

The main result of the present paper is an affirmative answer to this question.

\begin{mainthm}[Theorem~\ref{r5:t:bif}]
Let the center of mass lie on a principal axis of the quadratic potential \eqref{rcd:8.3} and let $\gamma\lambda c\ne0$. Then the
critical set of the momentum map $J_0\colon \Pc_0^4\to\mathbb R^2$ is the union of the critical subsystems $\Mf_1$,
$\Mf_2$, $\Mf_3$, $\Mf_4$ defined by the invariant relations \eqref{rcd:8.9}, \eqref{rcd:8.12}, \eqref{rcd:8.13},
\eqref{d4:eq:2.11}, and the set of equilibria, which coincide with the rank-$0$ points. The image $J_0(\Mf_k)$ lies on the
curve $\D_k$ of the discriminant set, $k=1,2,3,4$, and the images of the equilibria are intersection points of these
curves, so that $\Sigma_0\subset\D_1\cup\D_2\cup\D_3\cup\D_4$.
\end{mainthm}

The key part of the proof is the exhaustion theorem (Theorem~\ref{r5:t:main}): every critical point that is not an
equilibrium belongs to one of the subsystems $\Mf_1$--$\Mf_4$. The reverse inclusion is proved in
Section~\ref{s:podsist}, the equilibria are found explicitly in Section~\ref{s:rank0}, and the curves $\D_k$ are written
out in Section~\ref{s:diskr}. Thus the bifurcation set and the bifurcation diagram are described completely.

Theorem~\ref{r5:t:main} is proved in Kovalevskaya-type variables following the scheme proposed in~\cite{Gash95} for the
Kovalevskaya--Yehia case. The rank-drop condition is written as a Lagrange system with undetermined multipliers, the
symmetry of the problem splits the system into ``even'' and ``odd'' parts, and each step reduces to a substitution from an
equation linear in one of the variables followed by factorization. The invariant relations of the subsystem $\Mf_4$ are
found by P.\,V.~Kharlamov's method~\cite{Kh74,KhM86,Gorr17}: the value of the partial integral $S$ on $\Mf_4$ turns out to
be the parameter $s$ of the curve $\D_4$. On all four subsystems the motion is reduced to elliptic quadratures; the
subsystem $\Mf_2$ generalizes Appelrot class~IV and the solution of P.\,V.~Kharlamov~\cite{Kh71}, and for $c=0$,
$\gamma=1$ the subsystem $\Mf_4$ coincides with the solution of E.\,I.~Kharlamova and P.\,V.~Kharlamov~\cite{KhKh69},
which generalizes Appelrot classes~I--III, on the zero level of the area constant (Remark~\ref{d4:rem:KhKh}). For $\Mf_4$
all phase variables are expressed explicitly in terms of the parameter $s$ and one auxiliary variable~$q$ (formulas
\eqref{d4:eq:4.11}--\eqref{d4:eq:4.13} in Section~\ref{d4:s:quad}). In Section~\ref{s:isch} the subsystems are obtained
once again as a consequence of the criticality condition, and in Section~\ref{r5:s:subkov} in terms of symmetric functions
of the Kovalevskaya variables, so that for $\Mf_4$ there are three independent proofs of criticality and of the inclusion
$J_0(\Mf_4)\subset\D_4$, and for $\Mf_2$ and $\Mf_3$ two proofs each.

The paper is organized as follows. Section~\ref{s:post} presents the equations of motion, the integrals and the statement
of the problem for the center of mass on a principal axis of the quadratic potential. In Section~\ref{s:diskr} the discriminant set
is found. In Section~\ref{s:rank0} all equilibria are found and it is proved that they coincide exactly with the rank-0
points; their classification is postponed to the continuation of the present paper. Section~\ref{s:podsist} describes the
critical subsystems $\Mf_1$--$\Mf_4$ and their explicit integration; for $\Mf_4$ the construction of the invariant
relations by Kharlamov's method is given in detail, and it is proved that all its points are critical and that the rank of
the momentum map equals one everywhere except at the points over finitely many values of $s$. In Section~\ref{s:isch} the
exhaustion theorem and the main theorem (Theorem~\ref{r5:t:bif}) are proved. The results and problems for the
continuation of the work are summarized in the conclusion (Section~\ref{s:zakl}); bulky coefficients are collected in
Appendix~\ref{d4:app:c}.

\section{Statement of the problem}\label{s:post}
\paragraph{The Kovalevskaya--Chaplygin--Yehia gyrostat.} We consider the motion of a heavy gyrostat with a fixed point
whose gyrostatic momentum is directed along the axis of dynamical symmetry, $\boldsymbol\lambda=(0,0,\lambda)$, in a field
with a potential that is linear and quadratic in the direction cosines~\cite{Yeh87,RCD}. Besides the energy integral, the
geometric integral and the area integral
\begin{equation}\label{rcd:8.1}
\begin{gathered}
H=\omega_1^2+\omega_2^2+\tfrac12\omega_3^2+c_1\alpha_1+c_2\alpha_2+c_3(\alpha_1^2-\alpha_2^2)+2c_4\alpha_1\alpha_2=h,\qquad
\Gamma=\alpha_1^2+\alpha_2^2+\alpha_3^2=1,\\
L=\tfrac12\,\mathbf M\cdot\boldsymbol\alpha=\omega_1\alpha_1+\omega_2\alpha_2+\tfrac12(\omega_3+\lambda)\alpha_3=\ell,
\end{gathered}
\end{equation}
on the zero level of the area integral ($\ell=0$) the system has the additional Yehia integral~\cite{Yeh87}
\begin{equation}\label{rcd:8.2}
\begin{aligned}
F={}&\bigl(\omega_1^2-\omega_2^2-c_1\alpha_1+c_2\alpha_2+c_3\alpha_3^2\bigr)^2
+\bigl(2\omega_1\omega_2-(c_1\alpha_2+c_2\alpha_1)+c_4\alpha_3^2\bigr)^2+2\lambda(\omega_3-\lambda)(\omega_1^2+\omega_2^2)\\
&-4\lambda\alpha_3\bigl[\omega_1(c_1+c_3\alpha_1+c_4\alpha_2)+\omega_2(c_2+c_4\alpha_1-c_3\alpha_2)\bigr]=f .
\end{aligned}
\end{equation}

\paragraph{Center of mass on a principal axis of the quadratic potential.} In this paper we consider the configuration in
which the center of mass lies on one of the principal axes of the quadratic potential:
\begin{equation}\label{rcd:8.3}
c_1=\gamma,\qquad c_2=0,\qquad c_3=c,\qquad c_4=0,\qquad \lambda\ne0 .
\end{equation}
The case $c_2\ne0$ (center of mass off the axes of the quadratic potential) will be considered in the second part of the
work.

\paragraph{Phase space and equations of motion.} We consider the system on the coalgebra $e(3)^*$ with variables
$\mathbf M=(M_1,M_2,M_3)$, $\boldsymbol\alpha=(\alpha_1,\alpha_2,\alpha_3)$ and the bracket
\begin{equation*}
\{M_i,M_j\}=\varepsilon_{ijk}M_k,\qquad \{M_i,\alpha_j\}=\varepsilon_{ijk}\alpha_k,\qquad \{\alpha_i,\alpha_j\}=0 .
\end{equation*}
The components of the angular velocity are $\omega_1=M_1/2$, $\omega_2=M_2/2$, $\omega_3=M_3-\lambda$, i.e.,
$\mathbf M=(2\omega_1,2\omega_2,\omega_3+\lambda)$. The Casimir functions are $\Gamma=\alpha_1^2+\alpha_2^2+\alpha_3^2$ and
$L=\tfrac12\mathbf M\cdot\boldsymbol\alpha=\omega_1\alpha_1+\omega_2\alpha_2+\tfrac12(\omega_3+\lambda)\alpha_3$. In what
follows we consider the symplectic leaf
\begin{equation*}
\Pc_0^4=\{L=0,\ \Gamma=1\},\qquad \dim\Pc_0^4=4 .
\end{equation*}

In case~\eqref{rcd:8.3} ($c_1=\gamma$, $c_2=c_4=0$, $c_3=c$, $\lambda\ne0$) the Hamiltonian and the additional integral
\eqref{rcd:8.1}, \eqref{rcd:8.2} take the form
\begin{align}
H&=\omega_1^2+\omega_2^2+\tfrac12\omega_3^2+\gamma\alpha_1+c(\alpha_1^2-\alpha_2^2),\notag\\
F&=\bigl(\omega_1^2-\omega_2^2-\gamma\alpha_1+c\alpha_3^2\bigr)^2+\bigl(2\omega_1\omega_2-\gamma\alpha_2\bigr)^2
\notag\\&\quad+2\lambda(\omega_3-\lambda)(\omega_1^2+\omega_2^2)-4\lambda\alpha_3\bigl(\omega_1(\gamma+c\alpha_1)-c\,\omega_2\alpha_2\bigr).\notag
\end{align}
The Euler--Poisson equations $\dot Z=\{H,Z\}$ are obtained from
$\dot{\mathbf M}=\mathbf M\times\partial_{\mathbf M}H+\boldsymbol\alpha\times\partial_{\boldsymbol\alpha}H$,
$\dot{\boldsymbol\alpha}=\boldsymbol\alpha\times\partial_{\mathbf M}H$:
\begin{equation}\label{d4:eq:1.5}
\begin{aligned}
\dot\omega_1&=\tfrac12\omega_2(\omega_3-\lambda)+c\,\alpha_2\alpha_3, &\qquad \dot\alpha_1&=\alpha_2\omega_3-\alpha_3\omega_2,\\
\dot\omega_2&=-\tfrac12\omega_1(\omega_3-\lambda)+\tfrac12(\gamma+2c\alpha_1)\alpha_3, & \dot\alpha_2&=\alpha_3\omega_1-\alpha_1\omega_3,\\
\dot\omega_3&=-\alpha_2(\gamma+4c\alpha_1), & \dot\alpha_3&=\alpha_1\omega_2-\alpha_2\omega_1 .
\end{aligned}
\end{equation}
The functions $H$, $L$, $\Gamma$ are conserved identically, and $F$ is conserved on the level $L=0$ (the derivative $\dot F$
is divisible by $L$).

\begin{remark}[on the sign of $\gamma$]\label{v9:r:gamma}
Without loss of generality, $\gamma>0$. Indeed, the rotation of the body through the angle $\pi$ about the gyrostat axis
\begin{equation*}
\sigma:\ (\omega_1,\omega_2,\omega_3,\alpha_1,\alpha_2,\alpha_3)\mapsto(-\omega_1,-\omega_2,\omega_3,-\alpha_1,-\alpha_2,\alpha_3)
\qquad(\text{i.e.,}\ M_{1,2}\mapsto-M_{1,2})
\end{equation*}
preserves the bracket of the algebra $e(3)$ and the Casimir functions $L$, $\Gamma$. Under this map only the term
$\gamma\alpha_1$ in $H$ changes sign (the quadratic part $c(\alpha_1^2-\alpha_2^2)$ is invariant), while all terms of $F$
are mapped to themselves under the simultaneous replacement $\gamma\mapsto-\gamma$: $-\gamma\alpha_1\mapsto(-\gamma)(-\alpha_1)$,
$\;2\omega_1\omega_2-\gamma\alpha_2\mapsto2\omega_1\omega_2-(-\gamma)(-\alpha_2)$,
$\;\omega_1(\gamma+c\alpha_1)\mapsto(-\omega_1)(-\gamma-c\alpha_1)$, $\;\omega_2\alpha_2\mapsto(-\omega_2)(-\alpha_2)$. Therefore,
\[
H_{-\gamma}\circ\sigma=H_\gamma,\qquad F_{-\gamma}\circ\sigma=F_\gamma,
\]
and $\sigma$ maps the system with parameters $(\gamma,c,\lambda)$ to the system with parameters $(-\gamma,c,\lambda)$ with
the same values of $h$, $f$ and the same $\lambda$. Hence the discriminant set, the bifurcation diagrams and the types of
critical points for $\gamma$ and $-\gamma$ coincide; in agreement with this, the parameter $\gamma$ enters $R(s)$ and the
curves $\D_1$--$\D_4$ only through $\gamma^2$. The only difference is that $\sigma$ interchanges the points with
$\alpha_1=-1$ and $\alpha_1=1$. For $\gamma<0$ all statements of the paper remain valid after replacing $\gamma$ by
$|\gamma|$ wherever $\gamma$ enters to the first power.

The case $\gamma=0$ is excluded: the exhaustion theorem (Section~\ref{s:isch}) is proved for $\gamma\lambda c\ne0$; many
formulas involve division by $\gamma$; finally, for $\gamma=0$ an additional symmetry $\alpha_1\mapsto-\alpha_1$ appears,
and this is a different problem (a purely quadratic potential).
\end{remark}

\section{The discriminant set}\label{s:diskr}
In case~\eqref{rcd:8.3} the polynomial $R(s)$ of degree five from~\cite{RCD} factors into polynomials of degrees two and
three:
\begin{equation}\label{rcd:8.4}
R(s)=-\Bigl[s^2+2\Bigl(h+c+\frac{\lambda^2}2\Bigr)s+f+2\lambda^2(h+c)-\gamma^2\Bigr]
\Bigl[s^3+2\Bigl(h-c+\frac{\lambda^2}2\Bigr)s^2+\bigl(f+2\lambda^2(h-c)\bigr)s+\gamma^2\lambda^2\Bigr].
\end{equation}
The discriminant set of polynomial~\eqref{rcd:8.4} consists of the curves
\begin{equation}\label{rcd:8.5}
\begin{aligned}
&\D_1:\ f=\gamma^2,\qquad \D_2:\ f=\gamma^2+\Bigl(h+c-\frac{\lambda^2}2\Bigr)^2,\\
&\D_3:\ \bigl(4c(h-c)+\gamma^2\bigr)^2+4c\lambda^2\bigl(8c(h+c)+\gamma^2\bigr)-16c^2\bigl((h-c)^2-f\bigr)=0
\end{aligned}
\end{equation}
and the curve $\D_4$ of multiple roots of the cubic factor. Setting
\[
p_2=2(h-c)+\lambda^2,\qquad p_1=f+2\lambda^2(h-c),
\]
we write the cubic factor as $P_3(s)=s^3+p_2s^2+p_1s+\gamma^2\lambda^2$; its discriminant gives the implicit equation of
the curve $\D_4$ (cf.~\cite[(8.6)]{RCD}):
\begin{equation*}
\D_4:\qquad 4p_1^3-p_2^2p_1^2-18\gamma^2\lambda^2p_2p_1+4\gamma^2\lambda^2p_2^3+27\gamma^4\lambda^4=0 .
\end{equation*}
The curve $\D_2$ consists of multiple roots of the quadratic factor, while $\D_1$ and $\D_3$ correspond to common roots of
the factors: for $f=\gamma^2$ both factors vanish at $s=-\lambda^2$, and on $\D_3$ at $s=\gamma^2/(4c)$. After cancellation
of $(h-c)^2$ the equation of $\D_3$ is linear in $h$ and $f$, i.e., $\D_3$ is a straight line:
\begin{equation}\label{rcd:8.6}
\D_3:\quad f=-\frac{\gamma^2(h-c)}{2c}-\frac{\gamma^4}{16c^2}-2\lambda^2(h+c)-\frac{\gamma^2\lambda^2}{4c}.
\end{equation}
The curve $\D_4$ admits the parametric representation
\begin{equation}\label{rcd:8.7}
\D_4:\qquad f=(s+\lambda^2)^2-\frac{\gamma^2\lambda^2(2s+\lambda^2)}{s^2},\qquad
h=c-\frac{\lambda^2}2-s+\frac{\gamma^2\lambda^2}{2s^2}.
\end{equation}
For $\gamma=1$, $c=0$ parametrization~\eqref{rcd:8.7} turns into the parametric component of the discriminant set of the
Kovalevskaya--Yehia gyrostat that generalizes Appelrot classes~I--III~\cite{KhR97,RCD}. The parameter $s$ is the value of
the partial integral $S$ on the critical subsystem corresponding to the curve $\D_4$ (Section~\ref{s:M4}).

\paragraph{Intersections of the curves and key values of the parameter $\lambda$.}
From~\eqref{rcd:8.7} we have $f'(s)=-2(s+\lambda^2)\,h'(s)$ and $h'(s)=-1-\gamma^2\lambda^2/s^3$; hence the curve $\D_4$ has
a unique cusp at
\[
s=s_C=-(\gamma\lambda)^{2/3}.
\]
Substituting~\eqref{rcd:8.7} into the equations of $\D_1$ and $\D_3$~\eqref{rcd:8.6} gives
\begin{equation}\label{s:diskr:int}
\begin{gathered}
f-\gamma^2=\frac{(s-\gamma)(s+\gamma)(s+\lambda^2)^2}{s^2},\\
f-f_{\D_3}(h)=\frac{(s-2\lambda\sqrt{-c})(s+2\lambda\sqrt{-c})\bigl(s-\gamma^2/(4c)\bigr)^2}{s^2}
\end{gathered}
\end{equation}
(the second for $c<0$; here $f_{\D_3}(h)$ denotes the right-hand side of~\eqref{rcd:8.6}). Thus $\D_4$ intersects the line
$\D_1$ transversally at $s=\pm\gamma$ (these are the images of the equilibria $X_{41}^\pm$, Theorem~\ref{v3:t:eq}) and is
tangent to it at $s=-\lambda^2$; the curve $\D_4$ intersects the line $\D_3$ transversally at $s=\pm2\lambda\sqrt{-c}$ and
is tangent to it at $s=\gamma^2/(4c)$. The point $s=-2\lambda\sqrt{-c}$ is the image of the equilibria $X_{43}$ when they
exist.

For fixed $\gamma>0$ and $c$, the mutual arrangement of the curves $\D_1$--$\D_4$ changes as $\lambda>0$ varies at the
following values (all except $\lambda_3$ are defined for $c<0$):
\begin{equation}\label{s:diskr:lam}
\lambda_1=\frac{\gamma^2}{8(-c)^{3/2}},\qquad
\lambda_2=\frac{\gamma}{2\sqrt{-c}},\qquad
\lambda_3=\sqrt\gamma,\qquad
\lambda_4=2\sqrt{-c},\qquad
\lambda_5=\frac{16c^2+\gamma^2}{16(-c)^{3/2}}.
\end{equation}
Their meaning is as follows.
\begin{itemize}
\item $\lambda=\lambda_3$ ($\lambda^2=\gamma$): three points of the curve $\D_4$ merge, namely, the point of transversal
intersection with $\D_1$ ($s=-\gamma$), the point of tangency with $\D_1$ ($s=-\lambda^2$) and the cusp ($s_C=-\gamma$).
A triple root appears in~\eqref{s:diskr:int}: as $u=s+\gamma\to0$ we have $h-h(-\gamma)\sim u^2$, $f-\gamma^2\sim u^3$. The
image of $X_{41}^-$ becomes a cusp of $\D_4$ lying on $\D_1$, and the tangent to $\D_4$ at the cusp coincides with $\D_1$;
\item $\lambda=\lambda_1$: similarly, the point of transversal intersection with $\D_3$ ($s=-2\lambda\sqrt{-c}$), the point
of tangency with $\D_3$ ($s=\gamma^2/(4c)$) and the cusp merge; $h-h_0\sim u^2$, $f-f_{\D_3}(h)\sim u^3$. There are no
equilibria $X_{43}$ in this case: $\lambda_1<\lambda_5$ for $c<-\gamma/4$ and $\lambda_1\ge\lambda_4$ for
$-\gamma/4\le c<0$, i.e., $\lambda_1$ does not lie in the interval $(\lambda_5,\lambda_4)$;
\item $\lambda=\lambda_2$: the points of tangency of $\D_4$ with $\D_1$ ($s=-\lambda^2$) and with $\D_3$
($s=\gamma^2/(4c)$) coincide, i.e., $\D_1$, $\D_3$, $\D_4$ pass through one point; this is the condition
$\gamma^2+4c\lambda^2=0$, i.e., $c=c_*$ in~\eqref{d4:eq:2.18};
\item $\lambda=\lambda_4$ and $\lambda=\lambda_5$ are the boundaries of existence of the equilibria $X_{43}$
($\lambda_5<\lambda<\lambda_4$): for $\lambda=\lambda_4$ they merge with $X_{31}$, and for $\lambda=\lambda_5$ with $X_{42}$
(Section~\ref{s:rank0}). The interval is nonempty only for $c<-\gamma/4$; for $-\gamma/4\le c<0$ we have
$\lambda_5\ge\lambda_4$.
\end{itemize}
The order of these values depends on $c$. The values $\lambda_1$--$\lambda_3$ correspond to rearrangements of the
bifurcation diagram without a change in the set of equilibria. In the present paper we use $\lambda_4$, $\lambda_5$
(Section~\ref{s:rank0}).

\section{Equilibria and rank-0 points}\label{s:rank0}

The critical set of the momentum map $J_0=H\times F$ on $\Pc_0^4$ consists of points of rank~0 and rank~1. We begin with
the rank-0 points: in this section all equilibria on $\Pc_0^4$ are found, and it is shown that they coincide exactly with
the rank-0 points. The rank-1 points are described in Sections~\ref{s:podsist} and~\ref{s:isch} (the critical subsystems
and the exhaustion theorem).

We use the Poisson variables $M=(2\omega_1,2\omega_2,\omega_3+\lambda)$, $\boldsymbol\alpha$ with the bracket of the algebra
$e(3)$: $\{M_i,M_j\}=\varepsilon_{ijk}M_k$, $\{M_i,\alpha_j\}=\varepsilon_{ijk}\alpha_k$, $\{\alpha_i,\alpha_j\}=0$; its
matrix is
\[
\Pi=\begin{pmatrix}\widehat M&\widehat{\boldsymbol\alpha}\\ \widehat{\boldsymbol\alpha}&0\end{pmatrix},\qquad
\widehat v=\begin{pmatrix}0&-v_3&v_2\\ v_3&0&-v_1\\ -v_2&v_1&0\end{pmatrix}.
\]
The Casimir functions are $L=\tfrac12 M\cdot\boldsymbol\alpha$ and $\Gamma=\boldsymbol\alpha^2$, and the symplectic leaf is
$\Pc_0^4=\{L=0,\ \Gamma=1\}$.

\begin{definition}
A point $x\in \Pc_0^4$ is called an \emph{equilibrium} if $\Pi\nabla H(x)=0$, i.e.,
\begin{equation}\label{s:rank0:dH}
dH=a\,dL+b\,d\Gamma
\end{equation}
for some $a,b\in\mathbb R$. A point $x\in \Pc_0^4$ is called a \emph{rank-$0$ point} of the momentum map $J_0=H\times F$ if
$\operatorname{rank} dJ_0(x)=0$, i.e., together with~\eqref{s:rank0:dH} we have
\begin{equation}\label{s:rank0:dF}
dF=a'\,dL+b'\,d\Gamma
\end{equation}
for some $a',b'\in\mathbb R$; equivalently, $\Pi\nabla H(x)=\Pi\nabla F(x)=0$.
\end{definition}

Obviously, every rank-0 point is an equilibrium. The converse is proved below (Proposition~\ref{s:rank0:prop}).

The map $(\boldsymbol\omega,\boldsymbol\alpha,\lambda)\mapsto(-\boldsymbol\omega,\boldsymbol\alpha,-\lambda)$ preserves $H$, $F$
and the level $L=0$ (time reversal); therefore it suffices to consider $\lambda>0$. By Remark~\ref{v9:r:gamma}, we also
assume that $\gamma>0$.

\begin{lemma}\label{v3:l:eq}
On the leaf $\Pc_0^4$, condition~\eqref{s:rank0:dH} is equivalent to the system
\begin{gather}
\boldsymbol\omega=\tfrac a2\,\boldsymbol\alpha,\qquad a\,(2-\alpha_3^2)=-2\lambda\alpha_3,\label{v3:eq1}\\
\gamma+2c\alpha_1-\Bigl(\tfrac{a^2}2+2b\Bigr)\alpha_1=0,\qquad
\Bigl(2c+\tfrac{a^2}2+2b\Bigr)\alpha_2=0,\qquad
\tfrac a2\Bigl(\tfrac a2\alpha_3+\lambda\Bigr)+2b\alpha_3=0.\label{v3:eq2}
\end{gather}
\end{lemma}
\begin{proof}
The derivatives of $H-aL-b\Gamma$ with respect to $M_1,M_2,M_3$ are $\omega_1-\tfrac a2\alpha_1$, $\omega_2-\tfrac a2\alpha_2$,
$\omega_3-\tfrac a2\alpha_3$. Substituting $\boldsymbol\omega=\tfrac a2\boldsymbol\alpha$ into
$2L=2\omega_1\alpha_1+2\omega_2\alpha_2+(\omega_3+\lambda)\alpha_3$ with $\Gamma=1$ gives
$4L=a(2-\alpha_3^2)+2\lambda\alpha_3$. The derivatives with respect to $\alpha_i$ give~\eqref{v3:eq2}.
\end{proof}
Since $2-\alpha_3^2\ge1$, it follows from~\eqref{v3:eq1} for $\lambda\ne0$ that $a=0\iff\alpha_3=0$.

Below, for $c<0$, we use the key values $\lambda_4=2\sqrt{-c}$ and $\lambda_5=(16c^2+\gamma^2)/(16(-c)^{3/2})$
from~\eqref{s:diskr:lam}.

\begin{theorem}\label{v3:t:eq}
Let $\gamma>0$, $\lambda>0$, $c\ne0$. All equilibria on $\Pc_0^4$ are exhausted by the following families
($\boldsymbol\omega=\tfrac a2\boldsymbol\alpha$ in all cases):
\begin{enumerate}
\item[$X_{41}^\pm$:] here $\boldsymbol\alpha=(\mp1,0,0)$, $a=0$; the image $(h,f)=(c\mp\gamma,\ \gamma^2)$ is a point of
$\D_1\cap\D_4$ (the parameter value $s=\pm\gamma$ in~\eqref{rcd:8.7});
\item[$X_{31}$:] here $\alpha_1=-\dfrac{\gamma}{4c}$, $\alpha_2=\pm\sqrt{1-\dfrac{\gamma^2}{16c^2}}$, $\alpha_3=0$, $a=0$
(they exist for $\gamma<4|c|$); the image $(h,f)=\Bigl(-c-\dfrac{\gamma^2}{8c},\ \gamma^2\Bigr)$ is a point of $\D_1\cap\D_3$;
\item[$X_{42}$:] here $\boldsymbol\alpha=(w,0,\pm\sqrt{1-w^2})$, $a=-\dfrac{2\lambda\alpha_3}{1+w^2}$, where $w\in(-1,1)$,
$w\ne0$, is a root of the equation
\begin{equation}\label{v3:w}
2\lambda^2w=(\gamma+2cw)(1+w^2)^2;
\end{equation}
the image
\begin{equation*}
\begin{gathered}
h=\frac{\gamma(1+4w^2-w^4)+2cw(1+2w^2-w^4)}{4w},\\
f=\frac{1+w^2}{4}\Bigl[4c^2(1-w^2)^2(1+w^2)+4c\gamma w(1-w^2)^2+\gamma^2(w^4-3w^2+4)\Bigr]
\end{gathered}
\end{equation*}
lies on $\D_2$ and on $\D_4$ at $s=-\dfrac{\gamma(1+w^2)}{2w}$;
\item[$X_{43}$:] they exist only for $c<0$ and $\lambda_5<\lambda<\lambda_4$; here $\alpha_1=-\dfrac{\gamma}{4c}$,
$\alpha_3^2=2-\dfrac{\lambda}{\sqrt{-c}}$, $\alpha_2^2=1-\alpha_1^2-\alpha_3^2$, $a=-2\sqrt{-c}\,\alpha_3$ (four points: the
signs of $\alpha_2$ and $\alpha_3$ are independent); the image
\[
h=c+2\lambda\sqrt{-c}-\frac{\lambda^2}2-\frac{\gamma^2}{8c},\qquad
f=-\frac{\lambda}{4c}\Bigl(\gamma^2\bigl(4\sqrt{-c}-\lambda\bigr)-4c\lambda\bigl(2\sqrt{-c}-\lambda\bigr)^2\Bigr)
\]
is a point of $\D_3\cap\D_4$ at $s=-2\lambda\sqrt{-c}$.
\end{enumerate}
\end{theorem}
\begin{proof}
We use Lemma~\ref{v3:l:eq}.

\emph{(i) $a=0$}, i.e., $\alpha_3=0$ and $\boldsymbol\omega=0$; the third equation in~\eqref{v3:eq2} holds. If $\alpha_2=0$,
then $\alpha_1=\pm1$, which gives the points $X_{41}^\pm$ (the first equation determines $b=c+\gamma/(2\alpha_1)$). If
$\alpha_2\ne0$, then the second equation gives $b=-c$, and the first one becomes $\gamma+4c\alpha_1=0$, which gives the
points $X_{31}$; the condition $|\alpha_1|<1$ is equivalent to $\gamma<4|c|$.

\emph{(ii) $a\ne0$, $\alpha_2=0$.} Then $\alpha_3\ne0$, $\alpha_1^2+\alpha_3^2=1$, $2-\alpha_3^2=1+\alpha_1^2$, and
by~\eqref{v3:eq1} $a/\alpha_3=-2\lambda/(1+\alpha_1^2)$. From the third equation in~\eqref{v3:eq2} we find
$2b=-\tfrac{a^2}4-\tfrac{a\lambda}{2\alpha_3}$, so that
\[
\frac{a^2}2+2b=\frac{a^2}4-\frac{a\lambda}{2\alpha_3}=\frac{\lambda^2(1-\alpha_1^2)}{(1+\alpha_1^2)^2}+\frac{\lambda^2}{1+\alpha_1^2}
=\frac{2\lambda^2}{(1+\alpha_1^2)^2}.
\]
The first equation in~\eqref{v3:eq2} takes the form~\eqref{v3:w} with $w=\alpha_1$; the values $w=\pm1$ are impossible
($\alpha_3\ne0$), and $w=0$ is impossible for $\gamma\ne0$.

\emph{(iii) $a\ne0$, $\alpha_2\ne0$.} The second equation gives $2b=-2c-\tfrac{a^2}2$, after which the first one becomes
$\gamma+4c\alpha_1=0$, and the third one becomes $-\tfrac{a^2}4+\tfrac{a\lambda}{2\alpha_3}-2c=0$. Substituting
$a=-2\lambda\alpha_3/(2-\alpha_3^2)$, we obtain
\[
\frac{2\lambda^2}{(2-\alpha_3^2)^2}=-2c .
\]
Hence $c<0$ and $2-\alpha_3^2=\lambda/\sqrt{-c}$ (both sides are positive), whence $a=-2\sqrt{-c}\,\alpha_3$. The condition
$\alpha_3^2>0$ means that $\lambda<\lambda_4$, and the condition $\alpha_2^2=\lambda/\sqrt{-c}-1-\gamma^2/(16c^2)>0$ means
that $\lambda>\lambda_5$; moreover, $\alpha_3^2<1$.

The images are computed by substitution into $H$ and $F$ (for $X_{42}$, with elimination of $\lambda^2$
by~\eqref{v3:w}). That the images belong to the indicated curves is verified by substitution
into~\eqref{rcd:8.5}--\eqref{rcd:8.7}: for example, for $X_{41}^\pm$ at $s=\pm\gamma$ we obtain from~\eqref{rcd:8.7}
$h=c\mp\gamma$, $f=(\pm\gamma+\lambda^2)^2-\lambda^2(\pm2\gamma+\lambda^2)=\gamma^2$.
\end{proof}

\begin{proposition}\label{s:rank0:prop}
Every equilibrium on $\Pc_0^4$ is a rank-0 point of the momentum map $J_0$. The Lagrange multipliers
in~\eqref{s:rank0:dH}, \eqref{s:rank0:dF} are as follows:
\begin{center}\small
\renewcommand{\arraystretch}{1.6}\setlength{\tabcolsep}{4pt}
\begin{tabular}{@{}lllll@{}}
\toprule
& $a$ & $b$ & $a'$ & $b'$\\\midrule
$X_{41}^\pm$ & $0$ & $c\mp\dfrac\gamma2$ & $0$ & $\gamma^2$\\
$X_{31}$ & $0$ & $-c$ & $0$ & $\gamma^2$\\
$X_{42}$ & $-\dfrac{2\lambda\alpha_3}{1+w^2}$ & $\dfrac{w(\gamma+2cw)}2$ & $2\lambda w(\gamma+2cw)\,\alpha_3$ &
$\dfrac{1+w^2}2\Bigl[4c(1-w^2)\bigl(c(1+w^2)+\gamma w\bigr)+\gamma^2(2-w^2)\Bigr]$\\
$X_{43}$ & $-2\sqrt{-c}\,\alpha_3$ & $c+\lambda\sqrt{-c}$ & $4\lambda\bigl(c+\lambda\sqrt{-c}\bigr)\alpha_3$ & $\dfrac{\lambda\,(\gamma^2+4c\lambda^2-8c\lambda\sqrt{-c})}{2\sqrt{-c}}$\\
\bottomrule
\end{tabular}
\end{center}
Thus the rank-0 points on $\Pc_0^4$ are exactly the equilibria of Theorem~\ref{v3:t:eq}, and their images lie on the
curves of the discriminant set.
\end{proposition}
\begin{proof}
We work in the variables $(\boldsymbol\omega,\boldsymbol\alpha)$; condition~\eqref{s:rank0:dF} means six scalar equalities
$\nabla F=a'\nabla L+b'\nabla\Gamma$. For $H$ the corresponding statement is Lemma~\ref{v3:l:eq}, so at all equilibria
$\boldsymbol\omega=\tfrac a2\boldsymbol\alpha$. We write $F=A^2+B^2+2\lambda(\omega_3-\lambda)(\omega_1^2+\omega_2^2)
-4\lambda\alpha_3\bigl[\omega_1(\gamma+c\alpha_1)-c\,\omega_2\alpha_2\bigr]$, where
$A=\omega_1^2-\omega_2^2-\gamma\alpha_1+c\alpha_3^2$, $B=2\omega_1\omega_2-\gamma\alpha_2$. Direct differentiation and the
substitution $\boldsymbol\omega=\tfrac a2\boldsymbol\alpha$ give
\begin{equation}\label{s:rank0:gradF}
\begin{aligned}
\frac{\partial F}{\partial\omega_1}&=\tfrac12\Bigl[a^3\alpha_1(\alpha_1^2+\alpha_2^2)+2a^2\lambda\alpha_1\alpha_3-4a\gamma(\alpha_1^2+\alpha_2^2)+4ac\,\alpha_1\alpha_3^2
-4a\lambda^2\alpha_1-8c\lambda\alpha_1\alpha_3-8\gamma\lambda\alpha_3\Bigr],\\
\frac{\partial F}{\partial\omega_2}&=\tfrac12\,\alpha_2\Bigl[a^3(\alpha_1^2+\alpha_2^2)+2a^2\lambda\alpha_3-4ac\,\alpha_3^2-4a\lambda^2+8c\lambda\alpha_3\Bigr],\\
\frac{\partial F}{\partial\omega_3}&=\tfrac12\,a^2\lambda(\alpha_1^2+\alpha_2^2),\\
\frac{\partial F}{\partial\alpha_1}&=-\tfrac12\Bigl[a^2\gamma(\alpha_1^2-\alpha_2^2)+4ac\lambda\,\alpha_1\alpha_3-4\gamma^2\alpha_1+4c\gamma\,\alpha_3^2\Bigr],\\
\frac{\partial F}{\partial\alpha_2}&=-\alpha_2\Bigl[a^2\gamma\alpha_1-2ac\lambda\,\alpha_3-2\gamma^2\Bigr],\\
\frac{\partial F}{\partial\alpha_3}&=a^2c\,\alpha_3(\alpha_1^2-\alpha_2^2)-2a\lambda\bigl[c(\alpha_1^2-\alpha_2^2)+\gamma\alpha_1\bigr]
-4c\gamma\,\alpha_1\alpha_3+4c^2\alpha_3^3,
\end{aligned}
\end{equation}
and
\[
\nabla L=\Bigl(\alpha_1,\ \alpha_2,\ \tfrac12\alpha_3,\ \tfrac a2\alpha_1,\ \tfrac a2\alpha_2,\ \tfrac14(a\alpha_3+2\lambda)\Bigr),\qquad
\nabla\Gamma=(0,0,0,\ 2\alpha_1,\ 2\alpha_2,\ 2\alpha_3).
\]

\emph{The points $X_{41}^\pm$, $X_{31}$.} Here $a=0$, $\alpha_3=0$. By~\eqref{s:rank0:gradF}, all derivatives with respect
to $\omega_i$ and $\partial F/\partial\alpha_3$ vanish, while $\partial F/\partial\alpha_1=2\gamma^2\alpha_1$,
$\partial F/\partial\alpha_2=2\gamma^2\alpha_2$. Moreover, $\nabla L=(\alpha_1,\alpha_2,0,0,0,\lambda/2)$,
$\nabla\Gamma=(0,0,0,2\alpha_1,2\alpha_2,0)$. Therefore $\nabla F=\gamma^2\nabla\Gamma$, i.e., $a'=0$, $b'=\gamma^2$.

\emph{The points $X_{42}$.} Let $\alpha_1=w$, $\alpha_2=0$, $\alpha_3^2=1-w^2$, $a=-2\lambda\alpha_3/(1+w^2)$. The equalities
for the components $\omega_2$, $\alpha_2$ hold identically (both sides contain the factor $\alpha_2$). The component
$\omega_3$ gives $\tfrac12a^2\lambda w^2=\tfrac12a'\alpha_3$, whence
\[
a'=\frac{a^2\lambda w^2}{\alpha_3}=\frac{4\lambda^3w^2\alpha_3}{(1+w^2)^2}=2\lambda w(\gamma+2cw)\,\alpha_3
\]
(the last equality follows from~\eqref{v3:w}). The component $\alpha_1$ is linear in $b'$ and determines it; after
eliminating $\lambda^2$ by~\eqref{v3:w} and using $\alpha_3^2=1-w^2$ we obtain the value given in the table. After
substitution of the found $a'$, $b'$ and $\alpha_3^2=1-w^2$, the remaining components $\omega_1$ and $\alpha_3$ reduce to
polynomials in $\lambda^2$ divisible by $2\lambda^2w-(\gamma+2cw)(1+w^2)^2$, i.e., they vanish by virtue of~\eqref{v3:w}.

\emph{The points $X_{43}$.} Let $c<0$, $\alpha_1=-\gamma/(4c)$, $\alpha_3^2=2-\lambda/\sqrt{-c}$,
$\alpha_2^2=1-\alpha_1^2-\alpha_3^2\ne0$, $a=-2\sqrt{-c}\,\alpha_3$. Taking into account
$\alpha_1^2+\alpha_2^2=1-\alpha_3^2=\lambda/\sqrt{-c}-1$, the component $\omega_3$ gives
\[
a'=\frac{a^2\lambda(\alpha_1^2+\alpha_2^2)}{\alpha_3}=-4c\lambda\Bigl(\frac{\lambda}{\sqrt{-c}}-1\Bigr)\alpha_3=4\lambda\bigl(c+\lambda\sqrt{-c}\bigr)\alpha_3 .
\]
The component $\alpha_2$ (after cancellation of $\alpha_2\ne0$) has the form
$-a^2\gamma\alpha_1+2ac\lambda\alpha_3+2\gamma^2=\tfrac12aa'+2b'$; for $\alpha_3^2=2-\lambda/\sqrt{-c}$ it gives
$b'=\lambda(\gamma^2+4c\lambda^2-8c\lambda\sqrt{-c})/(2\sqrt{-c})$. After substitution of $\alpha_1$, $a$, $a'$, $b'$ and
$\alpha_3^2=2-\lambda/\sqrt{-c}$, the remaining four components are proportional to the quantity
\[
\Delta=\frac{\lambda}{\sqrt{-c}}-1-\frac{\gamma^2}{16c^2}-\alpha_2^2 ,
\]
namely, they are equal to
\[
\begin{gathered}
\omega_1:\ -16c^2\gamma\bigl(\lambda+2\sqrt{-c}\bigr)\alpha_3\,\Delta,\qquad
\omega_2:\ 16c^2\bigl(2\sqrt{-c}-\lambda\bigr)\alpha_2\alpha_3\,\Delta,\\
\alpha_1:\ -16c^2\gamma\bigl(2\sqrt{-c}-\lambda\bigr)\Delta,\qquad
\alpha_3:\ -32c^2\sqrt{-c}\,\alpha_3\,\Delta .
\end{gathered}
\]
All of them vanish, since $\Delta=0$ by virtue of $\alpha_2^2=1-\alpha_1^2-\alpha_3^2=\lambda/\sqrt{-c}-1-\gamma^2/(16c^2)$.

Thus $dF\in\operatorname{span}(dL,d\Gamma)$ at all equilibria. The last statement of the proposition follows from
Theorem~\ref{v3:t:eq}.
\end{proof}

The properties of a rank-0 point are determined by the linearizations
\[
A_0^H=\Pi\,d^2(H-aL-b\Gamma),\qquad A_0^F=\Pi\,d^2(F-a'L-b'\Gamma),
\]
which commute on the tangent space of the leaf. According to~\cite{BF99}, a rank-0 point is called
\emph{nondegenerate} if $A_0^H$ and $A_0^F$ generate a Cartan subalgebra in $sp(4,\mathbb R)$, and \emph{degenerate}
otherwise. The type of a nondegenerate point (center--center, center--saddle, saddle--saddle, focus--focus) is determined
by the eigenvalues of these operators.

\begin{remark}
The classification of rank-0 points (computation of the characteristic exponents, verification of nondegeneracy,
determination of the types, identification of degenerate points, and partition of the parameter plane into classes with
the same set of rank-0 points and the same types) is needed for constructing the topological atlas of the gyrostat and
will be given in the continuation of the present paper.
\end{remark}

\section{Critical subsystems and their explicit integration}\label{s:podsist}
Each component of the discriminant set corresponds to a critical subsystem; in all cases the motion reduces to elliptic
quadratures. We use the components of the angular velocity $\omega_1=M_1/2$, $\omega_2=M_2/2$, $\omega_3=M_3-\lambda$ and
the equations of motion~\eqref{d4:eq:1.5}.

\subsection{The subsystem $\Mf_1$ (the curve $\D_1$)}\label{s:M1}
The line $\D_1:\ f=\gamma^2$ is the image of the set
\begin{equation}\label{rcd:8.9}
\Mf_1:\qquad \omega_1=0,\qquad \omega_2=0,\qquad \alpha_3=0 .
\end{equation}
This set is invariant: by~\eqref{d4:eq:1.5}, the derivatives $\dot\omega_1$, $\dot\omega_2$, $\dot\alpha_3$ are linear
homogeneous functions of $\omega_1,\omega_2,\alpha_3$ and vanish on~\eqref{rcd:8.9}. On $\Mf_1$ we have identically $L=0$,
$F=\gamma^2(\alpha_1^2+\alpha_2^2)=\gamma^2$ and $dF=\gamma^2d\Gamma$; therefore $dF$ vanishes on the leaf $\{L=0,\ \Gamma=1\}$,
and all points of $\Mf_1$ are critical ($dF=\kappa\,dH$, $\kappa=0$). The motions on $\Mf_1$ are pendulum-type rotations
about the horizontal axis $Oe_3$. Setting $\alpha_1=\cos\varphi$, $\alpha_2=\sin\varphi$, we obtain $\omega_3=-\dot\varphi$ and
\begin{equation*}
\ddot\varphi=\sin\varphi\,(\gamma+4c\cos\varphi),\qquad \tfrac12\dot\varphi^{\,2}+\gamma\cos\varphi+c\cos2\varphi=h .
\end{equation*}
For $x=\alpha_1=\cos\varphi$ this gives the elliptic quadrature
\begin{equation}\label{rcd:8.11}
\Bigl(\frac{dx}{dt}\Bigr)^2=2(1-x^2)\bigl(h+c-\gamma x-2cx^2\bigr),\qquad \omega_3=\pm\sqrt{2\bigl(h+c-\gamma x-2cx^2\bigr)} .
\end{equation}
Real motions exist for $h\ge h_{\min}=\min_{|x|\le1}\bigl(\gamma x+c(2x^2-1)\bigr)$, i.e.,
$h_{\min}=-c-\gamma^2/(8c)$ for $c>0$, $|\gamma|\le4c$, and $h_{\min}=c-|\gamma|$ otherwise.

\subsection{The subsystems $\Mf_2$ and $\Mf_3$ (the curves $\D_2$, $\D_3$)}\label{s:M23}
The curves $\D_2$ and $\D_3$ carry critical subsystems defined by pairs of invariant relations:
\begin{equation}\label{rcd:8.12}
\Mf_2:\qquad \omega_2=0,\qquad \Phi:=\alpha_3(2c\alpha_1+\gamma)-\omega_1(\omega_3-\lambda)=0;
\end{equation}
\begin{equation}\label{rcd:8.13}
\Mf_3:\qquad
\begin{aligned}
Z_1&:=4c\bigl(\omega_1^2+\omega_2^2+\lambda\omega_3\bigr)+(2c\alpha_1+\gamma)^2+4c^2(\alpha_2^2-1)=0,\\
Z_2&:=4c\,\omega_1\alpha_3+\gamma(\omega_3+\lambda)-2\lambda(\gamma+2c\alpha_1)=0 .
\end{aligned}
\end{equation}
\subsubsection{Invariance of the sets $\Mf_2$ and $\Mf_3$}\label{s:M23:inv}
Let us show that the sets~\eqref{rcd:8.12} and~\eqref{rcd:8.13} are invariant and are critical subsystems. By virtue of the
equations of motion~\eqref{d4:eq:1.5} we have
\begin{equation*}
\dot\omega_2=\tfrac12\Phi,\qquad
\dot\Phi=2c\alpha_2L+\tfrac12\omega_2\Bigl[2\gamma\alpha_1+4c(\alpha_1^2-\alpha_2^2-\alpha_3^2)-(\omega_3-\lambda)^2\Bigr],
\end{equation*}
\begin{equation*}
\dot Z_1=4c\,\alpha_2 Z_2,\qquad \dot Z_2=-\alpha_2 Z_1+4c\,\omega_2L+4c^2\alpha_2(\Gamma-1).
\end{equation*}
Consequently, on the level $\Gamma=1$, $L=0$ the right-hand sides vanish on the sets~\eqref{rcd:8.12}
and~\eqref{rcd:8.13}, and these sets are invariant. Substituting the solutions of~\eqref{rcd:8.12} and~\eqref{rcd:8.13}
into integral~\eqref{rcd:8.2}, we obtain $F=\gamma^2+(h+c-\lambda^2/2)^2$ and the equation of $\D_3$, respectively; thus
$\Mf_2$ and $\Mf_3$ are the critical subsystems of the curves $\D_2$ and $\D_3$.

\subsubsection{Reduction to an elliptic quadrature on $\Mf_2$}
Let us show that the motion on $\Mf_2$ reduces to an elliptic quadrature. We introduce the auxiliary variable
$p=\omega_1/\alpha_3$. Solving the equations $L=0$, $\Phi=0$ and $H=h$ on $\Mf_2$, we express all phase variables in terms
of $p$:
\begin{equation*}
\begin{gathered}
\omega_2=0,\qquad \alpha_1=-\frac{\gamma+2\lambda p}{2(p^2+c)},\qquad \omega_3=\frac{\lambda p^2+\gamma p-\lambda c}{p^2+c},\\
\alpha_3^2=\frac{2h+2c-\lambda^2}{2(p^2+c)},\qquad \omega_1=p\,\alpha_3,\qquad \alpha_2=\frac{\dot p}{p^2+c}.
\end{gathered}
\end{equation*}
Indeed, the equations of motion give $\dot p=\alpha_2(p^2+c)$, and the geometric integral gives
$\alpha_2^2=1-\alpha_1^2-\alpha_3^2=P(p)/(p^2+c)^2$. Therefore
\begin{equation}\label{rcd:8.17}
\Bigl(\frac{dp}{dt}\Bigr)^2=P(p),\qquad P(p)=p^4-\Bigl(h-c+\frac{\lambda^2}2\Bigr)p^2-\gamma\lambda p-\frac{\gamma^2}4-c\Bigl(h-\frac{\lambda^2}2\Bigr),
\end{equation}
and the motion on $\Mf_2$ is given by the elliptic quadrature $t-t_0=\int dp/\sqrt{P(p)}$. Real motions correspond to the
intervals of $p$ where $(2h+2c-\lambda^2)/(p^2+c)>0$ and $P(p)\ge0$. For $c=0$ relations~\eqref{rcd:8.12} turn into the
invariant relations of the Kovalevskaya gyrostat that generalize Appelrot class~IV; the corresponding motions were found by
P.\,V.~Kharlamov~\cite{Kh71}. Thus $\Mf_2$ is a further generalization of Appelrot class~IV to the case of a quadratic
potential ($c\ne0$).

\subsubsection{Reduction to an elliptic quadrature on $\Mf_3$}
Similarly, we reduce the motion on $\Mf_3$ to an elliptic quadrature. Let $k^2=2h-2c+\lambda^2+\gamma^2/(2c)$ ($k\ne0$).
Eliminating $\omega_1^2+\omega_2^2$ from $H=h$ and $Z_1=0$, we obtain $4c\,\alpha_2^2=(\omega_3-\lambda)^2-k^2$. This relation
is uniformized by an auxiliary variable $u$:
\begin{equation}\label{rcd:8.18}
\omega_3=\lambda+k\,\frac{1+u^2}{1-u^2},\qquad \alpha_2=\varepsilon_2\,\frac{k\,u}{\sqrt c\,(1-u^2)} .
\end{equation}
The remaining equations $Z_2=0$, $L=0$, $\Gamma=1$ lead to a quadratic equation for $2c\alpha_1(2c\alpha_1+\gamma)$ whose
discriminant is proportional to $(\omega_3-\lambda)^2-k^2$; therefore, after substitution of~\eqref{rcd:8.18}, all phase
variables are expressed in terms of $u$ and the square root of a polynomial of degree four:
\begin{equation}\label{rcd:8.19}
\begin{gathered}
\alpha_1=-\frac{\gamma}{4c}+\varepsilon_1\frac{\sqrt{Q(u)}}{\sqrt c\,(1-u^2)},\qquad \alpha_3=\varepsilon_3\sqrt{1-\alpha_1^2-\alpha_2^2},\\
\omega_1=\frac{4c\lambda\alpha_1-\gamma(\omega_3-\lambda)}{4c\,\alpha_3},\qquad \omega_2=-\frac{2\omega_1\alpha_1+(\omega_3+\lambda)\alpha_3}{2\alpha_2},
\end{gathered}
\end{equation}
where $\varepsilon_{1,2,3}=\pm1$ and
\begin{equation*}
Q(u)=\Bigl(c+\frac{\gamma^2}{16c}\Bigr)(1-u^2)^2-k^2u^2-\frac{2c\lambda}{k}(u^4-1)+\nu\,u(u^2-1),\qquad
\nu^2=\frac{(k^2+4c)(16c^2\lambda^2-\gamma^2k^2)}{4c\,k^2}
\end{equation*}
(both signs of $\nu$ are admissible and correspond to the two roots of the quadratic equation). The equation
$\dot\omega_3=-\alpha_2(\gamma+4c\alpha_1)$ and formulas~\eqref{rcd:8.18}, \eqref{rcd:8.19} give
\begin{equation}\label{rcd:8.21}
\Bigl(\frac{du}{dt}\Bigr)^2=Q(u),
\end{equation}
so that the motion on $\Mf_3$ reduces to the elliptic quadrature $t-t_0=\int du/\sqrt{Q(u)}$. For $c>0$, $k^2>0$ the
formulas are real for real $u$; for $c<0$, $k^2>0$ the substitution $u=i v$ makes them real, and $(dv/dt)^2=-Q(i v)$.
\begin{remark}
In~\cite[(8.19)]{RCD} the denominator in the formula for $\alpha_1$ is misprinted as $c\,(1-u^2)$; the correct one is
$\sqrt c\,(1-u^2)$, i.e., $(\gamma+4c\alpha_1)^2=16c\,Q(u)/(1-u^2)^2$. With the misprint one obtains $\dot u^{\,2}=Q(u)/c$.
\end{remark}

\subsection{The subsystem $\Mf_4$ (the curve $\D_4$): the method of invariant relations}\label{s:M4}
Sections~\ref{s:M4}--\ref{d4:s:crit} are devoted to the subsystem $\Mf_4$ corresponding to the curve $\D_4$. Unlike the
subsystems $\Mf_1$--$\Mf_3$, it is not defined by relations known in advance: it has to be constructed, and for this
purpose P.\,V.~Kharlamov's method of invariant relations is applied. For $c=0$, $\gamma=1$ the subsystem $\Mf_4$ turns into
the solution of E.\,I.~Kharlamova and P.\,V.~Kharlamov~\cite{KhKh69}, which generalizes Appelrot classes~I--III, so that
the solution constructed below generalizes it to the case of a quadratic potential.

In this section we present the parametrization of the curve $\D_4$, the criticality condition for points whose images lie
on $\D_4$, and the function $S$ whose value, as will be shown, coincides with the parameter of the curve. Then the set of
critical points over $\D_4$ is constructed by the method of invariant relations (Section~\ref{d4:s:inv}), the meaning of the
parameter $s$ is established (Section~\ref{d4:s:S}), the motion on $\Mf_4$ is integrated in elliptic quadratures
(Section~\ref{d4:s:quad}), and it is proved that the points of $\Mf_4$ are rank-1 critical points of the momentum map
(Section~\ref{d4:s:crit}). The final description of the subsystem $\Mf_4$ is given in Theorem~\ref{d4:th:M4}.

\subsubsection{The curve $\D_4$}
The cubic factor $P_3(s)=s^3+2\bigl(h-c+\frac{\lambda^2}2\bigr)s^2+\bigl(f+2\lambda^2(h-c)\bigr)s+\gamma^2\lambda^2$ of
polynomial~\eqref{rcd:8.4} has a multiple root ($P_3=P_3'=0$) on curve~\eqref{rcd:8.7}:
\begin{equation}\label{d4:eq:1.6}
\D_4:\qquad f(s)=(s+\lambda^2)^2-\frac{\gamma^2\lambda^2(2s+\lambda^2)}{s^2},\qquad
h(s)=c-\frac{\lambda^2}2-s+\frac{\gamma^2\lambda^2}{2s^2}.
\end{equation}
Differentiating, we obtain
\begin{equation}\label{d4:eq:1.7}
h'(s)=-1-\frac{\gamma^2\lambda^2}{s^3},\qquad f'(s)=-2(s+\lambda^2)\,h'(s),\qquad \frac{df}{dh}=-2(s+\lambda^2).
\end{equation}

\subsubsection{Critical points over $\D_4$}
A point $x\in\Pc_0^4$ is critical if $dH|_{\Pc_0^4}$ and $dF|_{\Pc_0^4}$ are linearly dependent. If the image of a
one-parameter family of rank-1 critical points sweeps out the curve $\D_4$, then at its points $dF=\kappa\,dH$ on
$T_x\Pc_0^4$ and $f'(s)=\kappa h'(s)$, i.e., $\kappa=-2(s+\lambda^2)$ by~\eqref{d4:eq:1.7}. Thus these are the points of the
level $\{L=0,\ \Gamma=1\}$ at which $dF+2(s+\lambda^2)\,dH=0$. Since $\Pc_0^4$ is a symplectic leaf, this is equivalent to
the vanishing of the Hamiltonian vector field of the function
\begin{equation*}
G_s=F+2(s+\lambda^2)H\qquad(s\ \text{is a fixed number}).
\end{equation*}

\subsubsection{The function $S$}
To describe the critical points over $\D_4$, we consider the function
\begin{equation}\label{rcd:8.22}
S=\frac{\gamma\lambda\,\alpha_3}{2\,\omega_1}.
\end{equation}
Along trajectories on the level $L=0$ we have
\begin{equation}\label{rcd:8.23}
\alpha_3^2\,\frac{d}{dt}\Bigl(\frac{\omega_1}{\alpha_3}\Bigr)=\Psi,\qquad
\Psi=(\omega_1^2-\omega_2^2+c\alpha_3^2)\,\alpha_2-2\omega_1\omega_2\alpha_1-\lambda\omega_2\alpha_3 .
\end{equation}
The function $S$ is constant along a trajectory if and only if $\Psi=0$ on it. This will be proved in
Section~\ref{d4:ss:Sint}; it will also be shown there that on the subsystem $\Mf_4$ the value of $S$ coincides with the
parameter $s$ of curve~\eqref{d4:eq:1.6}.

\subsection{Invariant relations (P.\,V.~Kharlamov's method)}\label{d4:s:inv}

\subsubsection{The notion of an invariant relation: Poincar\'e, Levi-Civita, Kharlamov}
We present three definitions as they are given in the monograph of E.\,I.~Kharlamova and G.\,V.~Mozalevskaya
\cite[\S\,1.4, pp.~16--18]{KhM86}; the numbers of formulas in the book are indicated in square brackets. Consider the system
\begin{equation*}
\frac{dx_i}{dt}=X_i(x_1,\dots,x_n)\qquad(i=1,\dots,n)\qquad[1.18].
\end{equation*}
A first integral $J(x)=C$ defines a surface foliated into integral curves; both an integral curve and a level surface of a
first integral are particular (generally speaking, extreme) cases of an \emph{invariant manifold} generated by an invariant
relation.

\paragraph{H. Poincar\'e} \cite{Poinc} (quoted from \cite{KhM86}). One considers a collection of relations
\begin{equation}\label{d4:eq:2.1b}
f_j(x_1,\dots,x_n)=0\qquad(j=1,\dots,k)\qquad[1.21],
\end{equation}
and requires that the conditions
\begin{equation}\label{d4:eq:2.1v}
\sum_{i=1}^nX_i\,\frac{\partial f_j}{\partial x_i}=0\qquad[1.22]
\end{equation}
be their \emph{consequence}. Then the relations that hold at one point hold along the entire integral curve passing through
it. Poincar\'e does not indicate a method for constructing relations~\eqref{d4:eq:2.1b}.

\paragraph{T. Levi-Civita} \cite{LC} (quoted from \cite{KhM86}). Introducing undetermined multipliers $\lambda_{mj}(x)$, he
combined \eqref{d4:eq:2.1b} and \eqref{d4:eq:2.1v} into the form
\begin{equation}\label{d4:eq:2.1g}
\sum_{i=1}^nX_i\,\frac{\partial f_m}{\partial x_i}=\sum_{j=1}^k\lambda_{mj}f_j\qquad(m=1,\dots,k)\qquad[1.23].
\end{equation}
Finding the $f_j$ then reduces to a system of partial differential equations which, moreover, contains the unknown
multipliers $\lambda_{mj}$; in the opinion of the authors of~\cite{KhM86}, this way of introducing invariant relations is
not constructive.

\paragraph{P. V. Kharlamov} \cite{Kh74} (as presented in \cite{KhM86}). The system is considered together with parameters
$a=(a_1,\dots,a_m)$ and independent first integrals:
\begin{equation}\label{d4:eq:2.1d}
\frac{dx_i}{dt}=X_i(x,a)\quad(i=1,\dots,n)\quad[1.24],\qquad J_j(x,a)=C_j\quad(j=1,\dots,s)\quad[1.25].
\end{equation}
One takes a function $f(x,a,c)$ from a class depending on parameters $c=(c_1,\dots,c_h)$ (for example, polynomials in $x$
with coefficients $c_i$); generally speaking, $f$ is not an integral. One constructs the sequence of derivatives by virtue
of the system
\begin{equation}\label{d4:eq:2.1e}
f^{(0)}=f,\qquad f^{(i)}(x,a,c)=\sum_{j=1}^nX_j(x,a)\,\frac{\partial f^{(i-1)}}{\partial x_j}\qquad(i=1,2,\dots)\qquad[1.26],\,[1.27],
\end{equation}
and considers the system of finite equations
\begin{equation}\label{d4:eq:2.1zh}
J_i(x,a)=C_i\ (i=1,\dots,s),\qquad f(x,a,c)=0,\qquad f^{(j)}(x,a,c)=0\ (j=1,2,\dots)\qquad[1.28]\text{--}[1.30].
\end{equation}
\begin{definition}[P.\,V.~Kharlamov \cite{Kh74,KhM86}]\label{d4:def:Kh}
Suppose that system \eqref{d4:eq:2.1zh} is consistent for some values $a_*,c_*,C_*$ of the parameters $a,c$ and of the
constants $C$, and that the first $l<n-s-1$ equations $f^{(j)}=0$ are functionally independent together with $J_i=C_i$ and
$f=0$. Then the relation $f(x,a_*,c_*)=0$ is called an \emph{invariant relation} of system \eqref{d4:eq:2.1d} for the values
$a_*$ of the parameters and the values $C_*$ of the constants of the integrals.
\end{definition}
According to~\cite{KhM86}, this definition covers both the notion of a first integral and the notion of an integral curve;
it is constructive, since it requires only differentiation (the construction of \eqref{d4:eq:2.1e}) and the computation of
Jacobians (the verification of functional independence). If $X_i$, $J_j$ and $f$ are algebraic, the analysis of system
\eqref{d4:eq:2.1zh} is carried out by algebraic means. The corresponding invariant set
\[
\{J_i=C_{*i},\ f=f^{(1)}=\dots=f^{(l)}=0\}
\]
has dimension $n-s-1-l\ge1$, so the condition $l<n-s-1$ means that it contains at least one trajectory.

\paragraph{A working form of the definition.} We now give the working form of the definition that will be used below. The
relations are constructed according to Kharlamov's scheme (successive differentiation,
Sections~\ref{d4:ss:step1}--\ref{d4:ss:step3}, where $f^{(0)}=G_1$), and the final result is verified in the Levi-Civita
form: a collection $\varphi_1,\dots,\varphi_k$ is called a \emph{system of invariant relations} if smooth functions
$a_{ij}$ are found such that
\begin{equation}\label{d4:eq:2.1}
\dot\varphi_i=\sum_{j=1}^k a_{ij}\,\varphi_j\qquad(i=1,\dots,k)
\end{equation}
on the level of the Casimir functions under consideration. This is the form \eqref{d4:eq:2.1g} with \emph{explicitly found}
multipliers $\lambda_{ij}=a_{ij}$. Then along any trajectory the vector $(\varphi_1,\dots,\varphi_k)$ satisfies a linear
homogeneous system with coefficients $a_{ij}(t)$ and, by the uniqueness theorem, vanishes identically if it vanishes at the
initial moment. Hence the Poincar\'e condition \eqref{d4:eq:2.1v} also holds: on the set $\{\varphi_j=0\}$ the derivatives
$\dot\varphi_i$ vanish.

Unlike a first integral ($\dot J\equiv0$ in the whole space, and every level $J=\mathrm{const}$ is invariant), for an
invariant relation only the \emph{zero} level is invariant. A systematic exposition of the method and its applications to
the equations of rigid body dynamics is given in the monographs \cite{KhM86,Gorr17}; in \cite{Gorr17} Kharlamov's
definition is also compared with the definitions of Poincar\'e and Levi-Civita.

\subsubsection{Complex form of the equations on the level $L=0$}
To construct the relations, it is convenient to write the equations of motion on the level $L=0$ in complex form. We set
\begin{equation}\label{d4:eq:2.2}
w=p+\mathrm i q=\frac{\omega_1+\mathrm i\,\omega_2}{\alpha_3},\qquad a=\alpha_1+\mathrm i\,\alpha_2,\qquad \vartheta=\alpha_3^2 .
\end{equation}
From $L=0$ we obtain $\omega_3\alpha_3=-2(\omega_1\alpha_1+\omega_2\alpha_2)-\lambda\alpha_3$, i.e.,
$\omega_3=-\lambda-2\operatorname{Re}(\bar wa)=-\lambda-2(p\alpha_1+q\alpha_2)$. Substituting this into \eqref{d4:eq:1.5} and
computing $\dot w=(\dot\omega_1+\mathrm i\dot\omega_2)/\alpha_3-w\,\dot\alpha_3/\alpha_3$, $\dot a$,
$\dot \vartheta=2\alpha_3\dot\alpha_3$, we obtain (cf.\ formula (8.24) in~\cite{RCD})
\begin{equation}\label{d4:eq:2.3}
\dot w=\mathrm i\Bigl[(w^2+c)\,\bar a+\lambda w+\frac{\gamma}{2}\Bigr],\qquad \dot a=\mathrm i\,(\vartheta w-\omega_3 a),\qquad \dot \vartheta=-2\vartheta\operatorname{Im}(\bar w a).
\end{equation}
The second and the third equations are $\dot{\boldsymbol\alpha}=\boldsymbol\alpha\times\boldsymbol\omega$ with
$\boldsymbol\omega=(\alpha_3p,\alpha_3q,\omega_3)$.

\subsubsection{The function $\Psi$}
We single out the function $\Psi$ in terms of which the derivative of the ratio $p=\omega_1/\alpha_3$ is expressed. This
derivative is given by the real part of the first equation in \eqref{d4:eq:2.3}. For what follows it is important that the
corresponding formula also holds off the level $L=0$: a direct computation using \eqref{d4:eq:1.5} gives the
\emph{identity in the whole of $\mathbb R^6$}
\begin{equation}\label{d4:eq:2.4}
\alpha_3^2\,\frac{d}{dt}\Bigl(\frac{\omega_1}{\alpha_3}\Bigr)=\Psi+\omega_2L,\qquad
\Psi=(\omega_1^2-\omega_2^2+c\,\alpha_3^2)\,\alpha_2-2\omega_1\omega_2\alpha_1-\lambda\,\omega_2\alpha_3
\end{equation}
(on the level $L=0$ this is formula \eqref{rcd:8.23}). In the variables \eqref{d4:eq:2.2}
\begin{equation}\label{d4:eq:2.5}
\Psi=\vartheta\bigl[(p^2-q^2+c)\,\alpha_2-2pq\,\alpha_1-\lambda q\bigr],\qquad \dot p=\frac{\Psi}{\vartheta}\quad(L=0).
\end{equation}
The imaginary part of the first equation in \eqref{d4:eq:2.3} is the equation of motion for $q$:
\begin{equation}\label{d4:eq:2.6}
\dot q=(p^2+c-q^2)\,\alpha_1+2pq\,\alpha_2+\lambda p+\frac{\gamma}{2}.
\end{equation}

\subsubsection{The first relation}\label{d4:ss:step1}
We seek motions on which
\begin{equation*}
G_1:=\omega_1-p\,\alpha_3=0,\qquad p=\mathrm{const}.
\end{equation*}
By \eqref{d4:eq:2.5}, the constancy of $p$ along a trajectory is equivalent to $\Psi=0$. Hence $\Psi=0$ must hold on the
required set, and this relation must be preserved.

\subsubsection{The second relation: preservation of $\Psi=0$}\label{d4:ss:step2}
Let us find out under what condition the relation $\Psi=0$ is preserved along a trajectory. To this end, we differentiate
$\Psi/\alpha_3^2$ by virtue of \eqref{d4:eq:2.3}, \eqref{d4:eq:2.6} on the set $\{\omega_1=p\alpha_3,\ \Psi=0,\ L=0\}$,
regarding $p$ as constant (we express $\alpha_2$ from $\Psi=0$ and $\omega_3$ from $L=0$). A direct computation gives
\begin{equation}\label{d4:eq:2.7}
\frac{d}{dt}\Bigl(\frac{\Psi}{\alpha_3^2}\Bigr)=-\frac{p^2+c+q^2}{2(p^2+c-q^2)}\,\varphi_2,\qquad
\varphi_2=(\gamma+2\lambda p)(2p\alpha_1+\lambda)-2p\,\alpha_3^2\,(p^2+c-q^2).
\end{equation}
Consequently, for $p^2+c+q^2\ne0$ the relation $\Psi=0$ is preserved only if $\varphi_2=0$; this is the second relation.
If $\varphi_2=0$, then $2p\alpha_1+\lambda=2p\vartheta(p^2+c-q^2)/(\gamma+2\lambda p)$, and \eqref{d4:eq:2.5} takes the form
\begin{equation}\label{d4:eq:2.8}
\frac{\Psi}{\alpha_3^2}=\frac{p^2+c-q^2}{\gamma+2\lambda p}\,\bigl[(\gamma+2\lambda p)\,\alpha_2-2pq\,\vartheta\bigr].
\end{equation}
Thus, for $p^2+c-q^2\ne0$ (and $\varphi_2=0$), the condition $\Psi=0$ is equivalent to $(\gamma+2\lambda p)\alpha_2=2pq\vartheta$.

\subsubsection{The system of three relations for fixed $p$}\label{d4:ss:step3}
Let us combine the conditions obtained and return to the original variables ($q\alpha_3=\omega_2$). We obtain the system
(cf.\ formula (8.25) in~\cite{RCD})
\begin{equation}\label{d4:eq:2.9}
G_1=\omega_1-p\,\alpha_3,\qquad G_2=(\gamma+2\lambda p)\,\alpha_2-2p\,\omega_2\alpha_3,\qquad
G_3=(\gamma+2\lambda p)(2p\alpha_1+\lambda)-2p\bigl[(p^2+c)\alpha_3^2-\omega_2^2\bigr].
\end{equation}
Here $G_3=\varphi_2$ for $\omega_1=p\alpha_3$, and $G_2=0$ is equivalent to $\Psi=0$ by virtue of \eqref{d4:eq:2.8}. This is
a system of invariant relations in the sense of \eqref{d4:eq:2.1} (the Levi-Civita form \eqref{d4:eq:2.1g}): a direct
computation of $\dot G_i=\{H,G_i\}$ using \eqref{d4:eq:1.5} gives
\begin{equation}\label{d4:eq:2.10}
\begin{aligned}
\alpha_3\dot G_1&=(p\,\alpha_2\alpha_3-\omega_2\alpha_1)\,G_1+\Bigl(\alpha_1+\frac{\lambda}{2p}\Bigr)G_2-\frac{\alpha_2}{2p}\,G_3+\omega_2L,\\
\alpha_3\dot G_2&=B_0\,G_1+2\omega_2\alpha_1\,G_2+\alpha_1\alpha_3\,G_3\\&\quad+2\bigl(p^2\alpha_3^2-(\gamma+2\lambda p)\alpha_1\bigr)L,\\
\dot G_3&=2\bigl[p\,\omega_2(\lambda-\omega_3-2p\alpha_1)+2p(p^2+c)\alpha_2\alpha_3\bigr]G_1\\&\quad+2p(\omega_3+2p\alpha_1+\lambda)\,G_2-2p\,\alpha_2\,G_3+4p^2\omega_2L,
\end{aligned}
\end{equation}
where $B_0=2p\,\omega_2\alpha_2\alpha_3+p\,\omega_3\alpha_3^2-2p^2\alpha_1\alpha_3^2+2(\gamma+2\lambda p)\alpha_1^2+(\gamma+\lambda p)\alpha_3^2$.
On the level $L=0$ the right-hand sides are linear and homogeneous in $G_1,G_2,G_3$; therefore the set
$\{G_1=G_2=G_3=0,\ L=0\}$ is invariant (the integral $\Gamma$ is not used here).

\subsubsection{Construction of Kharlamov's sequence $f^{(k)}$}
Let us show that the construction of Sections~\ref{d4:ss:step1}--\ref{d4:ss:step3} is the computation of the first terms of
sequence \eqref{d4:eq:2.1e}. To this end, we write out this sequence explicitly up to $f^{(3)}$ inclusive and find the number
$l$ from Definition~\ref{d4:def:Kh}.

First, let us specify how the data of Definition~\ref{d4:def:Kh} look in our problem. The phase variable is
$x=(\boldsymbol\omega,\boldsymbol\alpha)$, so that $n=6$, and the parameters of the system are $a=(\gamma,c,\lambda)$. As the
integrals $J$ we take the Casimir functions $\Gamma$ and $L$; then $s=2$ and $C_*=(1,0)$, and the Hamiltonian is not yet
included in $J$. The class of functions consists of the linear functions $f=\omega_1-p\,\alpha_3$ with one parameter
$c_*=p$, and $f^{(0)}=G_1$.

Let us establish the relation of the terms of the sequence to the functions $\Psi$ and $\varphi_2$ introduced above. A
direct computation gives the identity in the whole of $\mathbb R^6$ (here $p$ is a parameter)
\begin{equation*}
\alpha_3\,f^{(1)}=\Psi+\omega_2L+\dot\alpha_3\,G_1 ,
\end{equation*}
so on $\{f^{(0)}=0,\ L=0\}$ the equation $f^{(1)}=0$ is equivalent to $\Psi=0$ (Section~\ref{d4:ss:step1}). Further, on
$\{f^{(0)}=f^{(1)}=0,\ L=0\}$, by \eqref{d4:eq:2.7},
\begin{equation}\label{d4:eq:2.8b}
f^{(2)}=-\alpha_3\,\frac{p^2+c+q^2}{2(p^2+c-q^2)}\,\varphi_2 ,
\end{equation}
i.e., for $p^2+c+q^2\ne0$ the equation $f^{(2)}=0$ is equivalent to $\varphi_2=0$ (Section~\ref{d4:ss:step2}); formula
\eqref{d4:eq:2.8b} itself holds for $p^2+c-q^2\ne0$.

Let us now write out the terms of the sequence explicitly. Since $p$ is a constant and the function $f$ is linear, we have
\begin{equation*}
f^{(k)}=\omega_1^{(k)}-p\,\alpha_3^{(k)}\qquad(k=0,1,2,\dots),
\end{equation*}
where $\omega_1^{(k)}$, $\alpha_3^{(k)}$ are the $k$th derivatives by virtue of \eqref{d4:eq:1.5}, i.e., polynomials in
$(\boldsymbol\omega,\boldsymbol\alpha)$. The first three terms are
\begin{align}
f^{(1)}&=\tfrac12\,\omega_2(\omega_3-\lambda)+c\,\alpha_2\alpha_3-p\,\dot\alpha_3,\qquad \dot\alpha_3=\alpha_1\omega_2-\alpha_2\omega_1,\notag\\[1mm]
f^{(2)}&=\ddot\omega_1-p\,\ddot\alpha_3,\notag\\
\ddot\omega_1&=c\bigl[\omega_1(\alpha_3^2-\alpha_2^2)-\alpha_1\alpha_2\omega_2-\tfrac12\alpha_1\alpha_3(\omega_3+\lambda)\bigr]
+\tfrac{\gamma}{4}\bigl[\alpha_3(\omega_3-\lambda)-2\alpha_2\omega_2\bigr]-\tfrac14\,\omega_1(\omega_3-\lambda)^2,\notag\\
\ddot\alpha_3&=\tfrac12(\omega_3+\lambda)(\alpha_1\omega_1+\alpha_2\omega_2)+\tfrac12\gamma\alpha_1\alpha_3-\alpha_3(\omega_1^2+\omega_2^2)
+c\,\alpha_3(\alpha_1^2-\alpha_2^2),\notag
\end{align}
\begin{equation*}
f^{(3)}=\dddot\omega_1-p\,\dddot\alpha_3 ,
\end{equation*}
\begin{equation*}
\begin{aligned}
\dddot\omega_1={}&-\tfrac12\gamma^2\alpha_2\alpha_3+c^2\alpha_2\alpha_3(\alpha_1^2-\alpha_2^2+\alpha_3^2)
-\tfrac18\,\omega_2(\omega_3-\lambda)^3\\
&+c\Bigl[\tfrac12\alpha_1^2\omega_2(\omega_3-\lambda)-\tfrac32\gamma\alpha_1\alpha_2\alpha_3+\alpha_1\alpha_2\omega_1(5\omega_3-2\lambda)
+\alpha_1\alpha_3\omega_1\omega_2+\tfrac12\alpha_2^2\omega_2(\lambda-3\omega_3)\\
&\qquad-\alpha_2\alpha_3\bigl(\tfrac14\lambda^2+4\omega_1^2-\omega_2^2+\tfrac34\omega_3^2\bigr)+\alpha_3^2\omega_2\omega_3\Bigr]\\
&+\gamma\Bigl[\tfrac14\alpha_1\omega_2(3\omega_3-\lambda)+\tfrac12\alpha_2\omega_1(\omega_3-\lambda)-\tfrac12\alpha_3\omega_1\omega_2\Bigr],\\[1mm]
\dddot\alpha_3={}&-\dot\alpha_3\bigl(\omega_1^2+\omega_2^2+\tfrac14(\omega_3+\lambda)^2\bigr)\\
&-c\bigl[-\alpha_1^3\omega_2+3\alpha_1^2\alpha_2\omega_1+3\alpha_1\alpha_2^2\omega_2-\alpha_2^3\omega_1\\
&\qquad-\alpha_1\alpha_2\alpha_3(\lambda+5\omega_3)+4\alpha_3^2(\alpha_1\omega_2+\alpha_2\omega_1)\bigr]\\
&-\gamma\bigl[-\tfrac12\alpha_1^2\omega_2+\alpha_1\alpha_2\omega_1+\tfrac12\alpha_2^2\omega_2-\tfrac14\alpha_2\alpha_3(\lambda+3\omega_3)
+\tfrac32\alpha_3^2\omega_2\bigr].
\end{aligned}
\end{equation*}
Thus $f^{(1)}$, $f^{(2)}$, $f^{(3)}$ are polynomials of degrees 2, 3, 4 (with 5, 20 and 50 monomials), linear in $p$.

Let us expand the terms of the sequence in the functions $G_1,G_2,G_3,L$. To this end, we write \eqref{d4:eq:2.10} in the
form $\dot G_i=\sum_{j=1}^3\mathbb M_{ij}G_j+\mathbb M_{i4}L$, where
\[
\mathbb M=\setlength{\arraycolsep}{3pt}\begin{pmatrix}
\dfrac{p\alpha_2\alpha_3-\omega_2\alpha_1}{\alpha_3} & \dfrac{\alpha_1+\lambda/(2p)}{\alpha_3} & -\dfrac{\alpha_2}{2p\alpha_3} & \dfrac{\omega_2}{\alpha_3}\\[3mm]
\dfrac{B_0}{\alpha_3} & \dfrac{2\omega_2\alpha_1}{\alpha_3} & \alpha_1 & \dfrac{2(p^2\alpha_3^2-K_p\alpha_1)}{\alpha_3}\\[3mm]
2\bigl[p\omega_2(\lambda-\omega_3-2p\alpha_1)+2p(p^2+c)\alpha_2\alpha_3\bigr] & 2p(\omega_3+2p\alpha_1+\lambda) & -2p\alpha_2 & 4p^2\omega_2
\end{pmatrix},
\]
and $K_p=\gamma+2\lambda p$. Then all terms of the sequence are expanded in $G_1,G_2,G_3,L$ with coefficients satisfying the
recurrence relation
\begin{equation}\label{d4:eq:2.8zh}
f^{(k)}=c_{k1}G_1+c_{k2}G_2+c_{k3}G_3+c_{k4}L,\qquad
\mathbf c^{(0)}=(1,0,0,0),\qquad
\mathbf c^{(k+1)}=\dot{\mathbf c}^{(k)}+\bigl(c_{k1},c_{k2},c_{k3}\bigr)\,\mathbb M .
\end{equation}
The recurrence relation follows from $\dot L=0$:
$\frac{d}{dt}\bigl(\sum_jc_{kj}G_j+c_{k4}L\bigr)=\sum_j\dot c_{kj}G_j+\dot c_{k4}L+\sum_jc_{kj}\dot G_j$. In particular,
$\mathbf c^{(1)}$ is the first row of $\mathbb M$, and $\mathbf c^{(2)}$, $\mathbf c^{(3)}$ are explicit rational functions of the
phase variables with denominators $p\alpha_3^2$ and $p\alpha_3^3$. Their complete expressions are given in
Appendix~\ref{d4:app:c}.

Let us find the values of the coefficients on the set $S_p=\{G_1=G_2=G_3=0,\ L=0\}$. On it we have $\omega_1=p\alpha_3$,
$\omega_2=q\alpha_3$, $\vartheta=\alpha_3^2$, $\alpha_2=2pq\vartheta/K_p$, $2p\alpha_1+\lambda=2p\vartheta(p^2+c-q^2)/K_p$, and
\begin{equation*}
\begin{aligned}
\mathbf c^{(1)}\big|_{S_p}&=\Bigl(\frac{q\,[2p\vartheta(p^2-c+q^2)+\lambda K_p]}{2pK_p},\ \ \frac{\alpha_3(p^2+c-q^2)}{K_p},\ \ -\frac{\alpha_3\,q}{K_p},\ \ q\Bigr),\\
\bigl(c_{22},c_{23}\bigr)\big|_{S_p}&=\Bigl(-\alpha_3\,q,\ -\tfrac12\alpha_3\Bigr),
\end{aligned}
\end{equation*}
\begin{equation}\label{d4:eq:2.8i}
\det\begin{pmatrix}c_{12}&c_{13}\\ c_{22}&c_{23}\end{pmatrix}\Bigg|_{S_p}=-\,\frac{\vartheta\,(p^2+c+q^2)}{2\,(\gamma+2\lambda p)} .
\end{equation}

Now we can find the number $l$. First of all, the functions $\Gamma,L,G_1,G_2,G_3$ are independent: their Jacobian with
respect to $(\omega_1,\omega_3,\alpha_1,\alpha_2,\alpha_3)$ is
\begin{equation*}
\Delta=2p\,K_p\,\alpha_3\bigl(2(p^2+c)\alpha_1\alpha_3+2p\,\alpha_2\omega_2+K_p\alpha_3\bigr),
\end{equation*}
and $\Delta\ne0$ at generic points of $S_p$. Moreover, it follows from \eqref{d4:eq:2.8zh} that at the points of $S_p$, where
all $G_j$ and $L$ vanish,
\[
df^{(k)}=\sum_{j=1}^3c_{kj}\,dG_j+c_{k4}\,dL\qquad(k=0,1,2,\dots).
\]
Hence the collection $\Gamma,L,f^{(0)},f^{(1)},f^{(2)}$ is independent if and only if determinant \eqref{d4:eq:2.8i} is
nonzero, i.e., for $\vartheta\ne0$, $p^2+c+q^2\ne0$. Therefore $f^{(1)}$ and $f^{(2)}$ are functionally independent together
with $\Gamma=1$, $L=0$, $f=0$. At the same time, the differential $df^{(3)}$ (and, in general, $df^{(k)}$ for $k\ge3$) lies in
the linear span of $dG_1,dG_2,dG_3,dL$: the equation $f^{(3)}=0$ depends on the previous ones, and on $S_p$ the function
$f^{(3)}$ itself vanishes identically. Thus $l=2<n-s-1=3$. Moreover, for $p^2+c+q^2\ne0$ the transition matrix from
$(G_1,G_2,G_3)$ to $(f^{(0)},f^{(1)},f^{(2)})$ is nondegenerate; therefore, near $S_p$ the systems
$\{f^{(0)}=f^{(1)}=f^{(2)}=0,\ L=0\}$ and $\{G_1=G_2=G_3=0,\ L=0\}$ define the same set. For fixed $p$ and $\Gamma=1$ its
dimension is $6-2-1-2=1$: this is a trajectory.

Note that, starting from $k=3$, each term is expressed linearly in terms of $f^{(0)},f^{(1)},f^{(2)}$ and $L$. Therefore,
along a trajectory the function $f=G_1$ satisfies a linear differential equation of third order. Let us show this in matrix
form.

We set $\mathbf G=(G_1,G_2,G_3)^{\mathsf T}$ and $\mathbf f=(f^{(0)},f^{(1)},f^{(2)})^{\mathsf T}$. Let $\mathbb M_0$ be the
first three columns of the matrix $\mathbb M$, and let $\mathbf m$ be its fourth column. Then \eqref{d4:eq:2.10} is written as
\begin{equation}\label{d4:eq:2.8l}
\dot{\mathbf G}=\mathbb M_0\,\mathbf G+\mathbf m\,L .
\end{equation}
This is precisely the closedness of the system $G_1,G_2,G_3$: their derivatives are expressed in terms of themselves and $L$.
The expansion \eqref{d4:eq:2.8zh} for $k=0,1,2$ in matrix form becomes
\begin{equation}\label{d4:eq:2.8m}
\mathbf f=\mathbf C\,\mathbf G+\mathbf d\,L,\qquad
\mathbf C=\begin{pmatrix}1&0&0\\ c_{11}&c_{12}&c_{13}\\ c_{21}&c_{22}&c_{23}\end{pmatrix},\qquad
\mathbf d=\begin{pmatrix}0\\ c_{14}\\ c_{24}\end{pmatrix}.
\end{equation}
The coefficients $\mathbf c^{(1)}$ form the first row of $\mathbb M$:
\[
c_{11}=\frac{p\alpha_2\alpha_3-\omega_2\alpha_1}{\alpha_3},\qquad c_{12}=\frac{2p\alpha_1+\lambda}{2p\alpha_3},\qquad
c_{13}=-\frac{\alpha_2}{2p\alpha_3},\qquad c_{14}=\frac{\omega_2}{\alpha_3}.
\]
The coefficients $\mathbf c^{(2)}$ are found by the formula $\mathbf c^{(2)}=\dot{\mathbf c}^{(1)}+(c_{11},c_{12},c_{13})\mathbb M$;
it is convenient to write the middle two of them by separating $G_1$ and $L$:
\begin{equation*}
c_{22}=-\omega_2+\frac{\alpha_2(2p\alpha_1+\lambda)}{2p\alpha_3^2}\,G_1,\qquad
c_{23}=-\frac{\omega_1}{2p}+\frac{2\alpha_1L-(2\alpha_1^2+\alpha_2^2)\,G_1}{2p\alpha_3^2}.
\end{equation*}
The coefficients $c_{21}$ and $c_{24}$ (19 and 13 monomials in the numerator, denominator $2p\alpha_3^2$) are given in
Appendix~\ref{d4:app:c}. The determinant of the matrix $\mathbf C$ is
\begin{equation*}
\begin{gathered}
\det\mathbf C=c_{12}c_{23}-c_{13}c_{22}=\frac{N}{4p^2\alpha_3^3},\\
N=\alpha_1(2p\alpha_1+\lambda)\bigl(2p\alpha_1\alpha_3+2\alpha_2\omega_2+\alpha_3(\omega_3+\lambda)\bigr)
-\alpha_3^2\bigl(2p(\alpha_1\omega_1+\alpha_2\omega_2)+\lambda\omega_1\bigr).
\end{gathered}
\end{equation*}
On $S_p$ it equals $-\vartheta(p^2+c+q^2)/(2K_p)$, which agrees with \eqref{d4:eq:2.8i}.

Let us now differentiate \eqref{d4:eq:2.8m} using \eqref{d4:eq:2.8l}:
\[
\dot{\mathbf f}=\bigl(\dot{\mathbf C}+\mathbf C\mathbb M_0\bigr)\mathbf G+\bigl(\dot{\mathbf d}+\mathbf C\mathbf m\bigr)L .
\]
Since $\dot f^{(0)}=f^{(1)}$ and $\dot f^{(1)}=f^{(2)}$, the first two rows of the matrix
$\bigl(\dot{\mathbf C}+\mathbf C\mathbb M_0\,\big|\,\dot{\mathbf d}+\mathbf C\mathbf m\bigr)$ coincide with the second and
third rows of $(\mathbf C\,|\,\mathbf d)$; this is precisely recurrence relation \eqref{d4:eq:2.8zh}. The third row is
$\mathbf c^{(3)}=(c_{31},c_{32},c_{33},c_{34})$. Its components are rational functions with denominators $4p\alpha_3^3$ and
$4p^2\alpha_3^3$ and with 70, 51, 35 and 55 monomials in the numerators; they are given in Appendix~\ref{d4:app:c}. Thus,
\begin{equation}\label{d4:eq:2.8p}
f^{(3)}=c_{31}G_1+c_{32}G_2+c_{33}G_3+c_{34}L .
\end{equation}

Let us now express $f^{(3)}$ in terms of the previous terms of the sequence. Where $\det\mathbf C\ne0$, we find from
\eqref{d4:eq:2.8m} that $\mathbf G=\mathbf C^{-1}(\mathbf f-\mathbf d L)$. Substituting this into \eqref{d4:eq:2.8p}, we obtain
\begin{equation}\label{d4:eq:2.8r}
f^{(3)}=r_0f^{(0)}+r_1f^{(1)}+r_2f^{(2)}+r_3L,\qquad (r_0,r_1,r_2)=(c_{31},c_{32},c_{33})\,\mathbf C^{-1},\qquad r_3=c_{34}-(r_0,r_1,r_2)\,\mathbf d .
\end{equation}
In matrix form,
\begin{equation*}
\dot{\mathbf f}=\mathbb A\,\mathbf f+\begin{pmatrix}0\\0\\r_3\end{pmatrix}L,\qquad
\mathbb A=\bigl(\dot{\mathbf C}+\mathbf C\mathbb M_0\bigr)\mathbf C^{-1}=\begin{pmatrix}0&1&0\\0&0&1\\ r_0&r_1&r_2\end{pmatrix}.
\end{equation*}
The matrix $\mathbb A$ is obtained from $\mathbb M_0$ by the transformation $\mathbf C$: $\mathbb A=\mathbf C\mathbb M_0\mathbf C^{-1}+\dot{\mathbf C}\mathbf C^{-1}$. On the level
$L=0$ it follows that along any trajectory the function $f=\omega_1-p\alpha_3$ satisfies the linear third-order equation
\begin{equation*}
\dddot f=r_2\,\ddot f+r_1\,\dot f+r_0\,f .
\end{equation*}
If $f=\dot f=\ddot f=0$ at the initial moment, then $f\equiv0$: this is the invariant relation in Kharlamov's sense written
in the Levi-Civita form \eqref{d4:eq:2.1g} for the chain $(f^{(0)},f^{(1)},f^{(2)})$. All subsequent terms are expressed in
terms of the first three recursively, $\mathbf f^{(k+1)}$ via $\mathbb A$; therefore $l=2$.

On $S_p$ the coefficient $r_2$ has the form
\begin{equation}\label{d4:eq:2.8u}
\begin{gathered}
r_2\big|_{S_p}=\frac{q\,R_2}{2p\,K_p\,(p^2+c+q^2)},\\
R_2=2p\vartheta\bigl(5c^2+4cp^2-4cq^2-(p^2+q^2)^2\bigr)+2\gamma^2p+3\gamma\lambda p^2-5c\gamma\lambda-\gamma\lambda q^2
-2\lambda^2p(5c+p^2+q^2).
\end{gathered}
\end{equation}
The values of $r_0,r_1,r_3$ on $S_p$ are cumbersome and are given in Appendix~\ref{d4:app:c}. Their denominators contain the
factor $p^2+c+q^2$; therefore representation \eqref{d4:eq:2.8r} holds wherever $\det\mathbf C\ne0$.

Note that the coefficients $c_{kj}$ themselves are not uniquely determined by expansion \eqref{d4:eq:2.8zh}: one can add to
them expressions that vanish upon substitution into the expansion, for example, add $G_2$ to $c_{k1}$ and simultaneously
subtract $G_1$ from $c_{k2}$. However, their values on $S_p$ are uniquely determined, since the differentials
$dG_1,dG_2,dG_3,dL$ are independent there. It is these values that enter formulas \eqref{d4:eq:2.8i} and \eqref{d4:eq:2.8u}.

In conclusion, let us note the role of the values of the integrals. By Definition~\ref{d4:def:Kh}, system \eqref{d4:eq:2.1zh}
must be \emph{consistent for some} $C_*$. If the Hamiltonian is also included in $J$, then consistency holds only for
$H=h(s)$ (and $F=f(s)$), $s=\gamma\lambda/(2p)$; this is the statement of Proposition~\ref{d4:prop:HF}. It is precisely this
forced relation between the values of the integrals that makes the points of $\Mf_4$ critical (Section~\ref{d4:s:crit}).

\subsubsection{Elimination of $p$: two invariant relations}
Definition~\ref{d4:def:Kh} refers to a fixed value $c_*=p$. Below the parameter $p$ is eliminated, and the family of
one-parameter invariant sets over all $p$ is defined by two relations containing no parameters. The eliminated parameter
returns as a partial integral: $p=\omega_1/\alpha_3=\gamma\lambda/(2S)$ (Section~\ref{d4:s:S}).

Relations \eqref{d4:eq:2.9} contain the constant $p$, a parameter of the solution. We eliminate it by setting
$p=\omega_1/\alpha_3$ at each point (then $G_1=0$ automatically). Multiplying $G_2$ by $\alpha_3$ and $G_3$ by $\alpha_3^2$,
we obtain polynomials in the phase variables (cf.\ formulas (8.25a), (8.25b) in~\cite{RCD}):
\begin{equation}\label{d4:eq:2.11}
\begin{aligned}
\Psi_1&=(\gamma\alpha_3+2\lambda\omega_1)\,\alpha_2-2\omega_1\omega_2\alpha_3,\\
\Psi_2&=(\gamma\alpha_3+2\lambda\omega_1)(2\omega_1\alpha_1+\lambda\alpha_3)-2\omega_1\alpha_3\bigl(\omega_1^2-\omega_2^2+c\,\alpha_3^2\bigr),
\end{aligned}
\end{equation}
and
\begin{equation*}
\Psi_1=\alpha_3\,G_2\big|_{p=\omega_1/\alpha_3},\qquad \Psi_2=\alpha_3^2\,G_3\big|_{p=\omega_1/\alpha_3},\qquad
\Psi_2+2\mathrm i\,\omega_1\Psi_1=\vartheta\,\Theta,
\end{equation*}
where $\Theta=(\gamma+2\lambda p)(2pa+\lambda)-2p\vartheta(w^2+c)$, $p=\operatorname{Re}w$. In complex notation,
$\Psi_1=\Psi_2=0$ $\Longleftrightarrow$
$(\gamma\alpha_3+2\lambda\omega_1)\bigl(2\omega_1(\alpha_1+\mathrm i\alpha_2)+\lambda\alpha_3\bigr)=2\omega_1\alpha_3\bigl[(\omega_1+\mathrm i\omega_2)^2+c\,\alpha_3^2\bigr]$.

\begin{definition}
The critical subsystem of the curve $\D_4$ is the set
\begin{equation}\label{d4:eq:2.13}
\begin{gathered}\Mf_4=\bigl\{x\in\Pc_0^4:\ \Psi_1(x)=0,\ \Psi_2(x)=0\bigr\},\qquad \alpha_3\,\omega_1\,K\ne0,\\ K=\gamma\alpha_3+2\lambda\omega_1 .
\end{gathered}
\end{equation}
\end{definition}
Relations \eqref{d4:eq:2.11} contain no parameters of the solution. They are linear in $\alpha_2$ and in $\alpha_1$ with the
coefficients $\partial\Psi_1/\partial\alpha_2=K$, $\partial\Psi_2/\partial\alpha_1=2\omega_1K$, which are nonzero; therefore
the differentials $d\Psi_1,d\Psi_2,dL,d\Gamma$ are independent (the rank of the Jacobian equals 4) and $\Mf_4$ is a
two-dimensional submanifold of $\Pc_0^4$. For $c\ne-\gamma^2/(4\lambda^2)$, the condition $K\ne0$ holds automatically on
$\{\Psi_1=\Psi_2=0,\ \alpha_3\omega_1\ne0\}$ (Section~\ref{d4:ss:inv}, \eqref{d4:eq:2.18}).

\subsubsection{Invariance of $\Mf_4$}\label{d4:ss:inv}
We introduce the notation
\begin{equation*}
\begin{gathered}K=\gamma\alpha_3+2\lambda\omega_1,\quad D=\omega_1^2-\omega_2^2+c\,\alpha_3^2,\quad W=\lambda\alpha_2-\omega_2\alpha_3,\\
N=\gamma\alpha_1\alpha_3+4\lambda\omega_1\alpha_1+\lambda^2\alpha_3-\alpha_3\bigl(3\omega_1^2-\omega_2^2+c\,\alpha_3^2\bigr).
\end{gathered}
\end{equation*}
Expanding the brackets directly, we obtain the polynomial identity
\begin{equation}\label{d4:eq:2.15}
K\,\Psi=D\,\Psi_1-\omega_2\,\Psi_2 .
\end{equation}
It is not necessary to divide by $K$ here. Let $U=2\omega_1\alpha_1+\lambda\alpha_3$. Then $\Psi=D\alpha_2-\omega_2U$, and
relations \eqref{d4:eq:2.11} are written in matrix form
\begin{equation}\label{d4:eq:2.15a}
\begin{pmatrix}\Psi_1\\ \Psi_2\end{pmatrix}=\mathbf P\begin{pmatrix}K\\ 2\omega_1\alpha_3\end{pmatrix},\qquad
\mathbf P=\begin{pmatrix}\alpha_2&-\omega_2\\ U&-D\end{pmatrix},\qquad \det\mathbf P=\omega_2U-\alpha_2D=-\Psi .
\end{equation}
By Cramer's rule, $(\det\mathbf P)\cdot K$ and $(\det\mathbf P)\cdot2\omega_1\alpha_3$ are expressed in terms of
$\Psi_1,\Psi_2$. This gives identity \eqref{d4:eq:2.15} and the second identity
\begin{equation}\label{d4:eq:2.15b}
2\omega_1\alpha_3\,\Psi=\bigl(2\omega_1\alpha_1+\lambda\alpha_3\bigr)\Psi_1-\alpha_2\,\Psi_2 .
\end{equation}
The components of the vector $(K,\,2\omega_1\alpha_3)$ do not vanish simultaneously where $\alpha_3\omega_1\ne0$. Therefore
it follows from the two identities that $\Psi_1=\Psi_2=0$ implies $\Psi=0$ at all points with $\alpha_3\omega_1\ne0$, without
the condition $K\ne0$.

\begin{theorem}\label{d4:th:inv}
The identities
\begin{equation}\label{d4:eq:2.16}
\alpha_3K\,\dot\Psi_i=A_{i1}\Psi_1+A_{i2}\Psi_2+A_{i3}L,\qquad i=1,2,
\end{equation}
hold in the whole phase space, with the polynomial coefficients
\begin{equation}\label{d4:eq:2.17}
\begin{aligned}
A_{11}&=K(3\alpha_1\omega_2-\alpha_2\omega_1)+2WD, & A_{21}&=2\omega_1K(\alpha_3\omega_3+2\omega_1\alpha_1+\lambda\alpha_3)+2ND,\\
A_{12}&=K\alpha_1-2\omega_2W, & A_{22}&=2K(\alpha_1\omega_2-2\alpha_2\omega_1)-2\omega_2N,\\
A_{13}&=2K\bigl(\alpha_3\omega_1^2-K\alpha_1+\omega_2W\bigr), & A_{23}&=2\omega_2K\bigl(2\omega_1^2\alpha_3+N\bigr).
\end{aligned}
\end{equation}
Thus $\Psi_1=0$, $\Psi_2=0$ is a system of invariant relations on the level $L=0$, and the set $\Mf_4$ is invariant.
\end{theorem}

\begin{proof}
At each point we set $p=\omega_1/\alpha_3$; then $\Psi_1=\alpha_3G_2(x;p)$, $\Psi_2=\alpha_3^2G_3(x;p)$, and by the chain rule
\[
\dot\Psi_1=\dot\alpha_3G_2+\alpha_3\bigl(\dot G_2\big|_p+\partial_pG_2\,\dot p\bigr),\qquad
\dot\Psi_2=2\alpha_3\dot\alpha_3G_3+\alpha_3^2\bigl(\dot G_3\big|_p+\partial_pG_3\,\dot p\bigr),
\]
where $\dot G_i|_p$ are formulas \eqref{d4:eq:2.10} with $G_1=0$. We use: (i) $\dot p=(\Psi+\omega_2L)/\alpha_3^2$ by
\eqref{d4:eq:2.4}; (ii) identity \eqref{d4:eq:2.15}; (iii) $\partial_pG_2=2W$, $\alpha_3\partial_pG_3=2N$ for
$p=\omega_1/\alpha_3$; (iv) $\dot\alpha_3=\alpha_1\omega_2-\alpha_2\omega_1$; (v) $p^2\alpha_3^2=\omega_1^2$,
$(\gamma+2\lambda p)\alpha_3=K$. We substitute $G_2=\Psi_1/\alpha_3$, $G_3=\Psi_2/\alpha_3^2$, multiply by $\alpha_3K$ and
replace $K\Psi$ by \eqref{d4:eq:2.15}. For $\Psi_1$:
\[
\begin{aligned}\alpha_3K\dot\Psi_1={}&K(\alpha_1\omega_2-\alpha_2\omega_1)\Psi_1+K(2\omega_2\alpha_1\Psi_1+\alpha_1\Psi_2)\\&+2K(\alpha_3\omega_1^2-K\alpha_1)L+2W(D\Psi_1-\omega_2\Psi_2+K\omega_2L),\end{aligned}
\]
which, after collecting similar terms, gives the row $i=1$ in \eqref{d4:eq:2.17}. Similarly, for $\Psi_2$
\[
\begin{aligned}\alpha_3K\dot\Psi_2={}&2K(\alpha_1\omega_2-\alpha_2\omega_1)\Psi_2+2\omega_1K(\alpha_3\omega_3+2\omega_1\alpha_1+\lambda\alpha_3)\Psi_1\\
&-2K\omega_1\alpha_2\Psi_2+4K\omega_1^2\omega_2\alpha_3L+2N(D\Psi_1-\omega_2\Psi_2+K\omega_2L),\end{aligned}
\]
which gives the row $i=2$.
\end{proof}

\paragraph{A form without the factor $K$.} We give a form of the equations for $\dot\Psi_1$, $\dot\Psi_2$ that does not
contain the factor $K$. Coefficients \eqref{d4:eq:2.17} were obtained by replacing $K\Psi$ by \eqref{d4:eq:2.15}. Before this
replacement, the derivatives have the form
\begin{equation*}
\begin{aligned}
\alpha_3\dot\Psi_1&=(3\alpha_1\omega_2-\alpha_2\omega_1)\Psi_1+\alpha_1\Psi_2+2(\alpha_3\omega_1^2-K\alpha_1)L+2W\,(\Psi+\omega_2L),\\
\alpha_3\dot\Psi_2&=2\omega_1(\alpha_3\omega_3+2\omega_1\alpha_1+\lambda\alpha_3)\Psi_1+2(\alpha_1\omega_2-2\alpha_2\omega_1)\Psi_2
+4\omega_1^2\omega_2\alpha_3L+2N\,(\Psi+\omega_2L).
\end{aligned}
\end{equation*}
If $\Psi$ is replaced not by \eqref{d4:eq:2.15} but by \eqref{d4:eq:2.15b}, we obtain identities with the factor
$2\omega_1\alpha_3^2$ instead of $\alpha_3K$:
\begin{equation}\label{d4:eq:2.16b}
2\omega_1\alpha_3^2\,\dot\Psi_i=B_{i1}\Psi_1+B_{i2}\Psi_2+B_{i3}L,\qquad i=1,2,
\end{equation}
\begin{equation*}
\begin{aligned}
B_{11}&=2\bigl(2\lambda\alpha_1\alpha_2\omega_1+\alpha_1\alpha_3\omega_1\omega_2+\lambda^2\alpha_2\alpha_3-\alpha_2\alpha_3\omega_1^2-\lambda\alpha_3^2\omega_2\bigr),\\
B_{12}&=2\bigl(\alpha_1\alpha_3\omega_1-\lambda\alpha_2^2+\alpha_2\alpha_3\omega_2\bigr),\\
B_{13}&=-4\alpha_3\omega_1\bigl(\gamma\alpha_1\alpha_3+2\lambda\alpha_1\omega_1-\lambda\alpha_2\omega_2-\alpha_3\omega_1^2+\alpha_3\omega_2^2\bigr),\\
B_{21}&=2\omega_1\alpha_3\cdot2\omega_1(\alpha_3\omega_3+2\omega_1\alpha_1+\lambda\alpha_3)+2NU,\\
B_{22}&=4\omega_1\alpha_3(\alpha_1\omega_2-2\alpha_2\omega_1)-2N\alpha_2,\\
B_{23}&=4\omega_1\omega_2\alpha_3\bigl(2\omega_1^2\alpha_3+N\bigr).
\end{aligned}
\end{equation*}
Hence $\Psi_1=\Psi_2=0$ is a system of invariant relations on the level $L=0$ wherever $\alpha_3\omega_1\ne0$, including the
case $K=0$.

\paragraph{Justification of the condition $K\ne0$.} It is seen from \eqref{d4:eq:2.15} and \eqref{d4:eq:2.15b},
\eqref{d4:eq:2.16} and \eqref{d4:eq:2.16b} that neither the equality $\Psi=0$ nor the invariance requires $K\ne0$. The
condition $K\ne0$ in definition \eqref{d4:eq:2.13} is needed for another purpose: it ensures the independence of
$d\Psi_1,d\Psi_2$ (since $\partial\Psi_1/\partial\alpha_2=K$, $\partial\Psi_2/\partial\alpha_1=2\omega_1K$); together with
$dL$, $d\Gamma$ they form a collection of rank~4, so $\Mf_4$ is a smooth two-dimensional submanifold ($6-4=2$). Let us find
out when this condition holds automatically.

\emph{(a) Consequences of the equality $K=0$.} Let $\alpha_3\omega_1\ne0$, $\Psi_1=\Psi_2=0$ and $K=0$. By
\eqref{d4:eq:2.15a}, $\Psi_1=-2\omega_1\omega_2\alpha_3$ and $\Psi_2=-2\omega_1\alpha_3D$, whence $\omega_2=0$ and
$D=\omega_1^2+c\alpha_3^2=0$. Together with $K=0$, i.e., $\omega_1=-\gamma\alpha_3/(2\lambda)$, this gives
\begin{equation}\label{d4:eq:2.18}
c=c_*:=-\frac{\gamma^2}{4\lambda^2}.
\end{equation}
Thus, \emph{for $c\ne c_*$ the condition $K\ne0$ holds automatically on
$\{\Psi_1=\Psi_2=0\}\cap\{\alpha_3\omega_1\ne0\}$}, and it can be omitted in definition \eqref{d4:eq:2.13}. In terms of the
parameter $p=\omega_1/\alpha_3$ we have $K=\alpha_3(\gamma+2\lambda p)$. On $\Mf_4(s)$ this is
$K=\alpha_3\gamma(s+\lambda^2)/s$; therefore $K=0$ corresponds to the value $s=-\lambda^2$ ($\varrho=0$). At this value
formulas \eqref{d4:eq:3.7} degenerate: their denominators contain $\varrho$.

\emph{(b) The exceptional case $c=c_*$.} The set
\[
\mathcal K=\bigl\{\omega_2=0,\ \gamma\alpha_3+2\lambda\omega_1=0,\ L=0,\ \Gamma=1\bigr\}
\]
is two-dimensional and lies in $\{\Psi_1=\Psi_2=0\}$; on it $D=0$ and $\Psi=0$. In terms of $p,q$ this is
$p=-\gamma/(2\lambda)$, $q=0$, $p^2+c=0$. A direct computation shows that for $c=c_*$ and $L=0$ we have $\dot\omega_2=0$ and
$\dot K=0$ on $\mathcal K$, i.e., $\mathcal K$ is invariant, and
\begin{equation}\label{d4:eq:2.19}
H\big|_{\mathcal K}=\frac{\gamma^2+2\lambda^4}{4\lambda^2}=h(-\lambda^2),\qquad F\big|_{\mathcal K}=\gamma^2=f(-\lambda^2).
\end{equation}
The whole two-dimensional set $\mathcal K$ is mapped to the single point $s=-\lambda^2$ of the curve $\D_4$. On $\mathcal K$
the partial integral $S=\gamma\lambda\alpha_3/(2\omega_1)$ takes the single value $s=-\lambda^2$ ($\varrho=0$), at which
formulas \eqref{d4:eq:3.7} lose their meaning. The condition $K\ne0$ in \eqref{d4:eq:2.13} separates $\mathcal K$ from
$\Mf_4$. At the same time, on $\mathcal K$ we have $\omega_2=0$ and
$\Phi=\alpha_3(2c\alpha_1+\gamma)-\omega_1(\omega_3-\lambda)=0$, i.e., $\mathcal K\subset\Mf_2$ (see~\eqref{rcd:8.12} and
Section~\ref{r5:s:b}); in particular, all points of $\mathcal K$ are critical, and the point $J_0(\mathcal K)$ lies on the
intersection $\D_2\cap\D_4$. A detailed analysis of this exceptional case will be given in the continuation of the present
paper.

\begin{remark}[on the case $p^2+c-q^2=0$]
The condition $p^2+c-q^2\ne0$ adopted in Section~\ref{d4:ss:step2} is of a technical nature: in the derivation, $\alpha_2$
was expressed from $\Psi=0$, and the coefficient of $\alpha_2$ in~\eqref{d4:eq:2.5} equals $\vartheta(p^2+c-q^2)$. The
final formulas do not depend on it: the relations $\Psi_1=\Psi_2=0$ and the identities for their derivatives contain no
division by $p^2+c-q^2$; therefore the invariance of $\Mf_4$ and the equality $l=2$ are preserved at the points where
$p^2+c-q^2=0$ as well. Along trajectories on $\Mf_4$ this quantity vanishes only at isolated moments of time (at such points
$\dot q\ne0$, except for finitely many values of $s$), so the set $\{p^2+c-q^2=0\}\cap\Mf_4$ is not an invariant set.
Division by $p^2+c-q^2$ discards only the noninvariant branch
$\{\omega_1^2-\omega_2^2+c\alpha_3^2=0,\ 2\omega_1\alpha_1+\lambda\alpha_3=0\}$, which trajectories leave immediately.
\end{remark}

\subsection{The partial integral $S$ and the parameter $s$ of the curve $\D_4$}\label{d4:s:S}

\subsubsection{The partial integral}\label{d4:ss:Sint}
Consider the function (formula \eqref{rcd:8.22})
\begin{equation*}
S=\frac{\gamma\lambda\,\alpha_3}{2\,\omega_1}=\frac{\gamma\lambda}{2p},\qquad p=\frac{\omega_1}{\alpha_3}.
\end{equation*}
By \eqref{d4:eq:2.4}, in the whole phase space
\begin{equation}\label{d4:eq:3.2}
\dot S=-\frac{\gamma\lambda}{2p^2}\,\dot p=-\frac{\gamma\lambda}{2\omega_1^2}\,\bigl(\Psi+\omega_2L\bigr).
\end{equation}
For $L=0$ formula \eqref{d4:eq:3.2} takes the form $\dot S=-\gamma\lambda\,\Psi/(2\omega_1^2)$. Therefore, for
$\gamma\lambda\ne0$ the derivative $\dot S$ vanishes exactly at those points of the level $L=0$ where $\Psi=0$, and the
function $S$ is constant along a trajectory lying on the level $L=0$ if and only if $\Psi=0$ at all its points. Let us show
that this condition holds on $\Mf_4$.

\begin{lemma}\label{d4:lem:psi}
The function $\Psi$ vanishes identically on the set $\Mf_4$.
\end{lemma}
\begin{proof}
By identity \eqref{d4:eq:2.15}, $\Psi=(D\Psi_1-\omega_2\Psi_2)/K$, and $K\ne0$ on $\Mf_4$ by definition \eqref{d4:eq:2.13}.
Identity \eqref{d4:eq:2.15b} gives the same conclusion without any condition on $K$:
$\Psi=\bigl((2\omega_1\alpha_1+\lambda\alpha_3)\Psi_1-\alpha_2\Psi_2\bigr)/(2\omega_1\alpha_3)$, and $\omega_1\alpha_3\ne0$.
Therefore $\Psi_1=\Psi_2=0$ implies $\Psi=0$.
\end{proof}

\begin{remark}
The single relation $\Psi=0$ (without $\Psi_1=\Psi_2=0$) is not sufficient to describe $\Mf_4$: by virtue of
\eqref{d4:eq:2.8}, the pair $\{\Psi=0,\ \Psi_2=0\}$ contains, besides $\Mf_4$, the two-dimensional set $\mathcal E$:
$\omega_1^2-\omega_2^2+c\alpha_3^2=0$, $2\omega_1\alpha_1+\lambda\alpha_3=0$, on which (off $\Mf_4$)
$\dot\Psi=-\alpha_3q\Psi_1\ne0$ for $q\ne0$. Therefore $\Mf_4$ is defined precisely by the pair $\Psi_1=\Psi_2=0$.
\end{remark}

\begin{corollary}\label{d4:cor:S}
The function $S$ is a partial integral on $\Mf_4$: $\dot S=0$ on $\Mf_4$.
\end{corollary}
\begin{proof}
On $\Mf_4$ we have $L=0$ and, by Lemma~\ref{d4:lem:psi}, $\Psi=0$; therefore $\dot S=0$ by \eqref{d4:eq:3.2}. A trajectory
starting on $\Mf_4$ remains in $\Mf_4$ (Theorem~\ref{d4:th:inv}); hence $S$ is constant along the whole trajectory.
\end{proof}
The function $S$ is not a first integral of the whole system: off $\Mf_4$, generally speaking, $\Psi\ne0$ and $S$ varies.
Therefore $S$ is a \emph{partial integral} that exists only on the invariant set $\Mf_4$. We denote its value by $s$ and set
\[
\Mf_4(s)=\Mf_4\cap\{S=s\},\qquad \Mf_4=\bigcup_s\Mf_4(s).
\]

\subsubsection{The fibers $\Mf_4(s)$ and the relations $G_1$, $G_2$, $G_3$}
On $\Mf_4(s)$ we have $p=\omega_1/\alpha_3=\gamma\lambda/(2s)$, a \emph{constant} number, and
\begin{equation}\label{d4:eq:3.3}
\begin{gathered}G_1=0,\qquad G_2=\Psi_1/\alpha_3=0,\qquad G_3=\Psi_2/\alpha_3^2=0,\\
\gamma+2\lambda p=\frac{\gamma(s+\lambda^2)}{s},\qquad K=\alpha_3\,\frac{\gamma(s+\lambda^2)}{s}.
\end{gathered}
\end{equation}
Thus $\Mf_4(s)=\{G_1=G_2=G_3=0,\ L=0,\ \Gamma=1\}$ with $p=\gamma\lambda/(2s)$, i.e., this is precisely the set constructed
in Section~\ref{d4:s:inv} for fixed $p$. Let us show that the parameter $s$ coincides with the parameter of curve
\eqref{d4:eq:1.6}.

\subsubsection{The values of the integrals $H$ and $F$ on $\Mf_4(s)$}
\begin{prop}\label{d4:prop:HF}
On the set $\{G_1=G_2=G_3=0,\ L=0\}$ with $p=\gamma\lambda/(2s)$ (the integral $\Gamma$ is not fixed)
\begin{equation}\label{d4:eq:3.4}
\begin{gathered}H-h(s)=(c+2p^2)\,(\Gamma-1),\qquad F-f(s)=-4p^2(2s+\lambda^2)\,(\Gamma-1),\\ 2p^2=\frac{\gamma^2\lambda^2}{2s^2}.
\end{gathered}
\end{equation}
In particular, on $\Mf_4(s)$ ($\Gamma=1$) we have $H=h(s)$, $F=f(s)$, and the image of $\Mf_4(s)$ under the momentum map is
the point of the curve $\D_4$ with the parameter $s=S$.
\end{prop}

For the proof we introduce the notation $\varrho=s+\lambda^2$, $\vartheta=\alpha_3^2$, $q=\omega_2/\alpha_3$ and
\begin{equation}\label{d4:eq:3.5}
B=p^2+c-q^2,\qquad E=p^2+c+q^2,\qquad A=B^2+4p^2q^2=\bigl|(p+\mathrm iq)^2+c\bigr|^2 .
\end{equation}
For $p=\gamma\lambda/(2s)$ they lead to the relations $\gamma\lambda=2ps$, $ps/\gamma=\lambda/2$,
$\gamma^2\lambda^2/s^2=4p^2$, which will be used constantly, and to the identities
\begin{equation}\label{d4:eq:3.6}
E^2-4cq^2=A,\qquad (p^2+q^2)E+c\,(p^2+c-3q^2)=A
\end{equation}
(both left-hand sides equal $(p^2+q^2)^2+2c(p^2-q^2)+c^2$).

\begin{proof}
First, we find $\alpha_1$ and $\alpha_2$ from the system $G_2=G_3=0$. For $\omega_1=p\alpha_3$, $\omega_2=q\alpha_3$ the
relations $G_2=0$, $G_3=0$ are linear in $\alpha_2$ and $\alpha_1$, respectively; solving them with
$\gamma+2\lambda p=\gamma\varrho/s$ taken into account, we obtain
\begin{equation}\label{d4:eq:3.7}
\alpha_1=\frac{s}{\gamma}\Bigl(\frac{\vartheta B}{\varrho}-1\Bigr),\qquad \alpha_2=\frac{\lambda q\vartheta}{\varrho},\qquad
\alpha_1+\mathrm i\alpha_2=\frac{s}{\gamma}\Bigl[\frac{\vartheta\bigl((p+\mathrm iq)^2+c\bigr)}{\varrho}-1\Bigr].
\end{equation}
Hence $p\alpha_1=\frac{\lambda}2\bigl(\frac{\vartheta B}{\varrho}-1\bigr)$, $q\alpha_2=\frac{\lambda q^2\vartheta}{\varrho}$,
$p\alpha_1+q\alpha_2=\frac{\lambda}{2}\bigl(\frac{\vartheta E}{\varrho}-1\bigr)$, and from $L=0$
\begin{equation}\label{d4:eq:3.8}
\omega_3=-\lambda-2(p\alpha_1+q\alpha_2)=-\frac{\lambda \vartheta E}{\varrho}.
\end{equation}

Now we compose a quadratic equation for $\vartheta$. Substituting \eqref{d4:eq:3.7} into $\Gamma-1$ and multiplying by
$\gamma^2\varrho^2$, we obtain the identity
\begin{equation}\label{d4:eq:3.9}
\gamma^2\varrho^2(\Gamma-1)=s^2A\vartheta^2-\varrho\bigl(2s^2B-\gamma^2\varrho\bigr)\vartheta+\varrho^2(s^2-\gamma^2),
\end{equation}
whence
\begin{equation}\label{d4:eq:3.10}
\frac{A\vartheta^2}{\varrho^2}=\frac{1}{s^2}\Bigl[\gamma^2(\Gamma-1)+\frac{(2s^2B-\gamma^2\varrho)\vartheta}{\varrho}-(s^2-\gamma^2)\Bigr].
\end{equation}

Let us compute the energy integral. Substituting \eqref{d4:eq:3.7}, \eqref{d4:eq:3.8} into the expression
$H=(p^2+q^2)\vartheta+\frac12\omega_3^2+\gamma\alpha_1+c(\alpha_1^2-\alpha_2^2)$ and taking into account that
$\gamma\alpha_1=\frac{s\vartheta B}{\varrho}-s$, $\alpha_1^2-\alpha_2^2=(\Gamma-1)+1-\vartheta-2\alpha_2^2$,
$\frac12\omega_3^2=\frac{\lambda^2\vartheta^2E^2}{2\varrho^2}$, we obtain with the help of the first identity in
\eqref{d4:eq:3.6}
\[
H=c-s+\vartheta\Bigl[p^2+q^2-c+\frac{sB}{\varrho}\Bigr]+\frac{\lambda^2A\vartheta^2}{2\varrho^2}+c(\Gamma-1).
\]
We express the last term in terms of $\vartheta$ by \eqref{d4:eq:3.10}; taking into account $\gamma^2\lambda^2/(2s^2)=2p^2$,
we have
$\frac{\lambda^2A\vartheta^2}{2\varrho^2}=2p^2(\Gamma-1)+\frac{\lambda^2B\vartheta}{\varrho}-2p^2\vartheta-\frac{\lambda^2}{2}+2p^2$.
Since $h(s)=c-\frac{\lambda^2}2-s+2p^2$ and $\frac{sB}{\varrho}+\frac{\lambda^2B}{\varrho}=B$, we obtain
\[
H-h(s)=\vartheta\bigl[p^2+q^2-c+B-2p^2\bigr]+(c+2p^2)(\Gamma-1)=(c+2p^2)(\Gamma-1),
\]
since $p^2+q^2-c+(p^2+c-q^2)-2p^2=0$.

We now turn to the integral $F$. For the first two terms, since $\omega_1^2-\omega_2^2+c\alpha_3^2=\vartheta B$, we find
\[
\omega_1^2-\omega_2^2-\gamma\alpha_1+c\alpha_3^2=s+\frac{\lambda^2\vartheta B}{\varrho},\qquad
2\omega_1\omega_2-\gamma\alpha_2=2pq\vartheta-\frac{\gamma\lambda q\vartheta}{\varrho}=\frac{2pq\lambda^2\vartheta}{\varrho}
\]
(in the second equality we used $\gamma\lambda=2ps$ and $1-s/\varrho=\lambda^2/\varrho$). Consequently, the sum of their
squares equals $s^2+\frac{2s\lambda^2\vartheta B}{\varrho}+\frac{\lambda^4A\vartheta^2}{\varrho^2}$.

The remaining terms of the integral $F$ are computed similarly. By \eqref{d4:eq:3.8},
$2\lambda(\omega_3-\lambda)(\omega_1^2+\omega_2^2)=-2\lambda^2(p^2+q^2)\vartheta\bigl(1+\frac{\vartheta E}{\varrho}\bigr)$;
since $p\alpha_1-q\alpha_2=\frac{\lambda}{2}\bigl(\frac{\vartheta(p^2+c-3q^2)}{\varrho}-1\bigr)$ and
$4\lambda\gamma p=8p^2s=2\gamma^2\lambda^2/s$,
\[
-4\lambda\alpha_3\bigl(\omega_1(\gamma+c\alpha_1)-c\omega_2\alpha_2\bigr)=-4\lambda \vartheta\bigl(\gamma p+c(p\alpha_1-q\alpha_2)\bigr)
=-\frac{2\gamma^2\lambda^2\vartheta}{s}+2c\lambda^2\vartheta-\frac{2c\lambda^2(p^2+c-3q^2)\vartheta^2}{\varrho}.
\]

Substituting the expressions found into the integral $F$ and using the second identity in \eqref{d4:eq:3.6} for the
coefficient of $\vartheta^2$, we obtain
\[
F=s^2+2\lambda^2\vartheta\Bigl[\frac{sB}{\varrho}-(p^2+q^2)+c-\frac{\gamma^2}{s}\Bigr]-\frac{\lambda^2(2s+\lambda^2)A\vartheta^2}{\varrho^2}.
\]
Let us now eliminate $\vartheta^2$ with the help of \eqref{d4:eq:3.10} and take into account that
$f(s)=\varrho^2-\gamma^2\lambda^2(2s+\lambda^2)/s^2$. The terms containing neither $\vartheta$ nor $\Gamma-1$ give
$s^2-\varrho^2+\lambda^2(2s+\lambda^2)=0$; the coefficient of $\vartheta$ equals
\[
\begin{aligned}
&\lambda^2\Bigl[\frac{2sB}{\varrho}-2(p^2+q^2-c)-\frac{2\gamma^2}{s}-(2s+\lambda^2)\Bigl(\frac{2B}{\varrho}-\frac{\gamma^2}{s^2}\Bigr)\Bigr]
=\lambda^2\Bigl[-2B-2(p^2+q^2-c)+\frac{\gamma^2\lambda^2}{s^2}\Bigr]\\
&\qquad=\lambda^2\bigl[-2(p^2+c-q^2)-2(p^2+q^2-c)+4p^2\bigr]=0,\end{aligned}
\]
and the remainder equals $-\frac{\gamma^2\lambda^2(2s+\lambda^2)}{s^2}(\Gamma-1)=-4p^2(2s+\lambda^2)(\Gamma-1)$, which proves
\eqref{d4:eq:3.4}.
\end{proof}

\paragraph{Comment on Section~\ref{d4:s:S}.} The results of this section give a mechanical interpretation of the parameter
$s$ of the curve $\D_4$. On the set $\Mf_4$ the function $\Psi$ vanishes identically (Lemma~\ref{d4:lem:psi}); by virtue of
\eqref{d4:eq:3.2}, this means that $\dot S=0$, i.e., along each trajectory in $\Mf_4$ the function
$S=\gamma\lambda\alpha_3/(2\omega_1)$ keeps a certain value $s$ (Corollary~\ref{d4:cor:S}). For this value the ratio
$p=\omega_1/\alpha_3=\gamma\lambda/(2s)$ is constant, and the functions $\Psi_1$, $\Psi_2$ turn into $\alpha_3G_2$ and
$\alpha_3^2G_3$ (see~\eqref{d4:eq:3.3}). Finally, on the set $\{G_1=G_2=G_3=0,\ L=0,\ \Gamma=1\}$ the equalities $H=h(s)$,
$F=f(s)$ hold by Proposition~\ref{d4:prop:HF}. Thus a trajectory with the value $S=s$ of the partial integral is mapped to
the point of the curve $\D_4$ \emph{with the same} parameter $s$, i.e., the spectral parameter $s$ of curve \eqref{rcd:8.7} is
the value of the partial integral~$S$.

\subsection{Reduction to elliptic quadratures}\label{d4:s:quad}
Let us show that the motion on $\Mf_4$ reduces to an elliptic quadrature. We fix $s$ and consider a trajectory lying in
$\Mf_4(s)$. We introduce the auxiliary quantities
\begin{equation}\label{d4:eq:4.1}
\begin{gathered}p=\frac{\omega_1}{\alpha_3}=\frac{\gamma\lambda}{2s}\ \ (\text{a constant}),\qquad q=\frac{\omega_2}{\alpha_3}\ \ (\text{an auxiliary variable}),\\
\vartheta=\alpha_3^2,\qquad \varrho=s+\lambda^2,
\end{gathered}
\end{equation}
and keep the notation $B$, $E$, $A(q)$ from \eqref{d4:eq:3.5}, where $A(q)=(p^2+q^2)^2+2c(p^2-q^2)+c^2$.

The variables $\alpha_1$, $\alpha_2$, $\omega_3$ have already been expressed in terms of $q$ and $\vartheta$ by formulas
\eqref{d4:eq:3.7}, \eqref{d4:eq:3.8}: the relations $G_2=G_3=0$ are linear in $\alpha_2$, $\alpha_1$, and $\omega_3$ is found
from $L=0$. Let us now express $\vartheta$ in terms of $q$ and $\dot q$. To this end, we substitute \eqref{d4:eq:3.7} into
equation \eqref{d4:eq:2.6} for $q$. Taking into account that $2p\lambda=\gamma\lambda^2/s$, we find
\[
(p^2+c-q^2)\alpha_1+2pq\alpha_2=\frac{s}{\gamma}\Bigl[\frac{\vartheta B^2}{\varrho}-B\Bigr]+\frac{2pq^2\lambda \vartheta}{\varrho}
=\frac{s}{\gamma}\Bigl[\frac{\vartheta(B^2+4p^2q^2)}{\varrho}-B\Bigr],
\]
since $2pq^2\lambda=\frac{s}{\gamma}\cdot4p^2q^2$ (because $\lambda=2ps/\gamma$). Adding
$\lambda p+\frac{\gamma}{2}=\frac{\gamma\varrho}{2s}$, we obtain
\begin{equation*}
\dot q=\frac{s}{\gamma}\Bigl[\frac{A(q)\,\vartheta}{\varrho}-B\Bigr]+\frac{\gamma\varrho}{2s}.
\end{equation*}
This equation is linear in $\vartheta$; therefore, for $A(q)\ne0$,
\begin{equation}\label{d4:eq:4.3}
\vartheta=\alpha_3^2=\frac{\varrho}{A(q)}\Bigl[p^2+c-q^2+\frac{\gamma}{s}\,\dot q-\frac{\gamma^2\varrho}{2s^2}\Bigr].
\end{equation}

Combining \eqref{d4:eq:4.3} with formulas \eqref{d4:eq:3.7}, \eqref{d4:eq:3.8}, \eqref{d4:eq:4.1}, we express all phase
variables in terms of $q$ and $\dot q$ (cf.\ formula (8.26) in~\cite{RCD}):
\begin{equation}\label{d4:eq:4.4}
\begin{aligned}
\alpha_3^2&=\frac{s+\lambda^2}{A(q)}\Bigl[p^2+c-q^2+\frac{\gamma}{s}\,\dot q-\frac{\gamma^2(s+\lambda^2)}{2s^2}\Bigr],\\
\alpha_1+\mathrm i\alpha_2&=\frac{s}{\gamma}\Bigl[\frac{\alpha_3^2\bigl((p+\mathrm iq)^2+c\bigr)}{s+\lambda^2}-1\Bigr],\\
\omega_1&=p\,\alpha_3,\qquad \omega_2=q\,\alpha_3,\\ \omega_3&=-\lambda-2(p\alpha_1+q\alpha_2)=-\frac{\lambda\,\alpha_3^2\,(p^2+c+q^2)}{s+\lambda^2}.
\end{aligned}
\end{equation}
Thus all six variables $(\boldsymbol\omega,\boldsymbol\alpha)$ are rational functions of $q$, $\dot q$ and
$\alpha_3=\sqrt{\vartheta}$ (the sign of $\alpha_3$ is given by the choice of the branch; $\omega_1,\omega_2$ change sign
together with it).

Let us now derive a differential equation for $q$. So far the condition $\Gamma=1$ has not been used; by \eqref{d4:eq:3.9}, it
is equivalent to the quadratic equation for $\vartheta$
\begin{equation}\label{d4:eq:4.5}
s^2A(q)\,\vartheta^2-(s+\lambda^2)\bigl(2s^2(p^2+c-q^2)-\gamma^2(s+\lambda^2)\bigr)\,\vartheta+(s+\lambda^2)^2(s^2-\gamma^2)=0 .
\end{equation}
We substitute $\vartheta$ from \eqref{d4:eq:4.3} into it. Let $U=\frac{\gamma}{s}\dot q-\frac{\gamma^2\varrho}{2s^2}$, so that
$A\vartheta=\varrho(B+U)$; then
\[
s^2A\vartheta^2-\varrho(2s^2B-\gamma^2\varrho)\vartheta+\varrho^2(s^2-\gamma^2)
=\frac{\varrho^2}{A}\Bigl[s^2(B+U)^2-(2s^2B-\gamma^2\varrho)(B+U)+(s^2-\gamma^2)A\Bigr].
\]
Expanding the square bracket and substituting $U$, $A=B^2+4p^2q^2$, $4p^2=\gamma^2\lambda^2/s^2$, we find that it equals
$\gamma^2\bigl(\dot q^{\,2}-\Qc_4(q)\bigr)$. Thus the identity
\begin{equation*}
\Gamma-1=\frac{\dot q^{\,2}-\Qc_4(q)}{A(q)},
\end{equation*}
holds, where
\begin{equation}\label{d4:eq:4.7}
\Qc_4(q)=q^4+\bigl(s-2c+2p^2\bigr)q^2+(p^2+c)^2-c\,(s+\lambda^2)+\frac{\gamma^2}{4}\Bigl(1+\frac{\lambda^2}{s}\Bigr),\qquad p=\frac{\gamma\lambda}{2s}.
\end{equation}
Consequently, on $\Mf_4(s)$, where $\Gamma=1$, the auxiliary variable $q$ satisfies the equation (cf.\ formula (8.27)
in~\cite{RCD})
\begin{equation}\label{d4:eq:4.8}
\Bigl(\frac{dq}{dt}\Bigr)^2=\Qc_4(q),\qquad t-t_0=\int\frac{dq}{\sqrt{\Qc_4(q)}} .
\end{equation}
The two roots of quadratic equation \eqref{d4:eq:4.5} in $\vartheta$ correspond to the two signs
$\dot q=\pm\sqrt{\Qc_4(q)}$.

Let us verify that the functions constructed indeed give a solution of the equations of motion. Differentiating
\eqref{d4:eq:4.8}, we obtain $\ddot q=\tfrac12\Qc_4'(q)$. Substitution of \eqref{d4:eq:4.4} into the equations
$\dot\alpha_1=\alpha_2\omega_3-\alpha_3\omega_2$, $\dot\alpha_2=\alpha_3\omega_1-\alpha_1\omega_3$,
$\dot \vartheta=-2\vartheta(p\alpha_2-q\alpha_1)$ with $\dot q^{\,2}=\Qc_4$, $\ddot q=\frac12\Qc_4'$ gives identities; equation
\eqref{d4:eq:2.6} for $q$ holds by construction \eqref{d4:eq:4.3}; the equations for $\omega_1=p\alpha_3$, $\omega_2=q\alpha_3$
follow from $\dot p=0$ (since $\Psi=0$) and \eqref{d4:eq:2.6}; the equation for $\omega_3$ follows from $L=0$. Thus, for each
$s$, formulas \eqref{d4:eq:4.4} with $q(t)$ from \eqref{d4:eq:4.8} give a solution of equations \eqref{d4:eq:1.5}, and as $s$
varies they give the two-dimensional invariant set $\Mf_4$.

It remains to bring quadrature \eqref{d4:eq:4.8} to normal form. The polynomial $\Qc_4$ is biquadratic:
\begin{equation*}
\Qc_4(q)=q^4+2B_q\,q^2+C_q,\qquad B_q=\frac s2-c+p^2,\qquad C_q=(p^2+c)^2-c(s+\lambda^2)+\frac{\gamma^2}{4}\Bigl(1+\frac{\lambda^2}{s}\Bigr),
\end{equation*}
and a direct computation gives
\begin{equation}\label{d4:eq:4.10}
\begin{gathered}B_q^2-C_q=\frac{(s^2-\gamma^2)(s^2+4c\lambda^2)}{4s^2},\\
\Qc_4(q)=(q^2-e_1)(q^2-e_2),\quad e_{1,2}=-B_q\pm\frac{1}{2|s|}\sqrt{(s^2-\gamma^2)(s^2+4c\lambda^2)} .
\end{gathered}
\end{equation}
Depending on the arrangement of $e_1,e_2$, integral \eqref{d4:eq:4.8} is reduced to the Legendre normal form; for example,
for $e_1=-b^2$, $e_2=-a^2$, $a>b>0$:
$\int_0^q\frac{dq}{\sqrt{(q^2+a^2)(q^2+b^2)}}=\frac1a F\bigl(\arctan\frac qb,\,k\bigr)$, $k^2=1-\frac{b^2}{a^2}$, and
$q=b\,\mathrm{tn}\bigl(a(t-t_0),k\bigr)$. Real motions correspond to the intervals of $q$ on which $\Qc_4(q)\ge0$ and
$0\le\alpha_3^2\le1$.

\paragraph{Explicit expressions of the phase variables.} Formulas \eqref{d4:eq:4.4} contain the auxiliary quantities $p$,
$\varrho$, $A(q)$ and the derivative $\dot q$. Let us eliminate them and express all phase variables directly in terms of the
constants $\gamma$, $\lambda$, $c$, the parameter $s$ and the variable $q$. To this end, we substitute $p=\gamma\lambda/(2s)$
and $\dot q=\varepsilon_1\sqrt{\Qc_4(q)}$, where $\varepsilon_1=\pm1$ is the sign of $\dot q$. The denominators containing $s$
are eliminated by multiplication by $16s^4$, and the following polynomials arise:
\begin{equation}\label{d4:eq:4.11}
\begin{aligned}
\Ac(q)&=16s^4A(q)=16s^4q^4+8s^2\bigl(\gamma^2\lambda^2-4cs^2\bigr)q^2+\bigl(\gamma^2\lambda^2+4cs^2\bigr)^2,\\
\Rc(q)&=16s^4\,\Qc_4(q)=16s^4q^4+8s^2\bigl(2s^3-4cs^2+\gamma^2\lambda^2\bigr)q^2+\bigl(\gamma^2\lambda^2+4cs^2\bigr)^2
\\&\quad+4s^3(s+\lambda^2)\bigl(\gamma^2-4cs\bigr).
\end{aligned}
\end{equation}
Since $4s^2\bigl((p+\mathrm iq)^2+c\bigr)=\gamma^2\lambda^2+4cs^2-4s^2q^2+4\mathrm i\gamma\lambda sq$, the polynomial $\Ac(q)$ is
the squared modulus of this expression. By virtue of \eqref{d4:eq:4.10}, the polynomial $\Rc(q)$ can be written in the form
\[
\Rc(q)=\bigl(4s^2q^2+2s^3-4cs^2+\gamma^2\lambda^2\bigr)^2-4s^2\bigl(s^2-\gamma^2\bigr)\bigl(s^2+4c\lambda^2\bigr)=16s^4(q^2-e_1)(q^2-e_2),
\]
and equation \eqref{d4:eq:4.8} takes the form $dq/dt=\varepsilon_1\sqrt{\Rc(q)}/(4s^2)$.

The root $\sqrt{\Rc(q)}$ enters all subsequent formulas through a single function
\[
\Tc(q)=\varepsilon_1\gamma\sqrt{\Rc(q)}-s\bigl(4s^2q^2-4cs^2+2\gamma^2s+\gamma^2\lambda^2\bigr),
\]
which is related to the quantities \eqref{d4:eq:4.3} by the equality $\Tc=4s^3A\vartheta/\varrho$. Substituting these
expressions into \eqref{d4:eq:4.4}, we obtain
\begin{equation}\label{d4:eq:4.12}
\begin{aligned}
\alpha_3^2&=\frac{4s(s+\lambda^2)\,\Tc(q)}{\Ac(q)}
=\frac{4s(s+\lambda^2)\Bigl[\varepsilon_1\gamma\sqrt{\Rc(q)}-s\bigl(4s^2q^2-4cs^2+2\gamma^2s+\gamma^2\lambda^2\bigr)\Bigr]}{\Ac(q)},\\[2mm]
\alpha_1&=\frac{\varepsilon_1\bigl(\gamma^2\lambda^2+4cs^2-4s^2q^2\bigr)\sqrt{\Rc(q)}
+2\gamma s\Bigl[4s^2(s-\lambda^2)\,q^2-(s+\lambda^2)\bigl(\gamma^2\lambda^2+4cs^2\bigr)\Bigr]}{\Ac(q)},\\[2mm]
\alpha_2&=\frac{4\lambda s\,q\,\Tc(q)}{\Ac(q)}
=\frac{4\lambda s\,q\Bigl[\varepsilon_1\gamma\sqrt{\Rc(q)}-s\bigl(4s^2q^2-4cs^2+2\gamma^2s+\gamma^2\lambda^2\bigr)\Bigr]}{\Ac(q)},\\[2mm]
\omega_1&=\frac{\gamma\lambda}{2s}\,\alpha_3,\qquad \omega_2=q\,\alpha_3,\qquad
\alpha_3=\varepsilon_2\sqrt{\frac{4s(s+\lambda^2)\,\Tc(q)}{\Ac(q)}},\qquad \varepsilon_2=\pm1,\\[2mm]
\omega_3&=-\frac{\lambda\bigl(\gamma^2\lambda^2+4cs^2+4s^2q^2\bigr)\Tc(q)}{s\,\Ac(q)}\\
&=\frac{\lambda\bigl(\gamma^2\lambda^2+4cs^2+4s^2q^2\bigr)\Bigl[s\bigl(4s^2q^2-4cs^2+2\gamma^2s+\gamma^2\lambda^2\bigr)
-\varepsilon_1\gamma\sqrt{\Rc(q)}\Bigr]}{s\,\Ac(q)}.
\end{aligned}
\end{equation}
It is convenient to combine the components $\alpha_1$ and $\alpha_2$. From the second formula in \eqref{d4:eq:4.4} and the fact
that $\Ac(q)$ is the squared modulus of the expression $\gamma^2\lambda^2+4cs^2-4s^2q^2+4\mathrm i\gamma\lambda sq$, it follows
that
\begin{equation}\label{d4:eq:4.13}
\alpha_1+\mathrm i\alpha_2=\frac1\gamma\Bigl[\frac{\Tc(q)}{\gamma^2\lambda^2+4cs^2-4s^2q^2-4\mathrm i\gamma\lambda sq}-s\Bigr].
\end{equation}

Formulas \eqref{d4:eq:4.12} contain two independent signs. The sign $\varepsilon_1$ coincides with the sign of $\dot q$ and
corresponds to the choice of one of the two roots of quadratic equation \eqref{d4:eq:4.5} for $\alpha_3^2$. The sign
$\varepsilon_2$ is the sign of $\alpha_3$: when it changes, $\omega_1$, $\omega_2$ and $\alpha_3$ change sign simultaneously,
while $\alpha_1$, $\alpha_2$, $\omega_3$ are preserved. Real motions correspond to the values of $q$ for which $\Rc(q)\ge0$ and
$0\le\alpha_3^2\le1$. The formulas lose their meaning for $\Ac(q)=0$, i.e., for $(p+\mathrm iq)^2+c=0$, and for $s=-\lambda^2$
they give $\alpha_3\equiv0$; this agrees with the degeneration noted in Section~\ref{d4:ss:inv}.

\begin{remark}[the case $c=0$]
For $c=0$, $\gamma=1$: $A(q)=(p^2+q^2)^2$, $\Qc_4(q)=q^4+(s+2p^2)q^2+p^4+\frac14\bigl(1+\frac{\lambda^2}{s}\bigr)$,
$B_q^2-C_q=\frac{s^2-1}{4}$. Formulas \eqref{d4:eq:4.4}--\eqref{d4:eq:4.8} describe the solution of E.\,I.~Kharlamova and
P.\,V.~Kharlamov for the Kovalevskaya gyrostat that generalizes Appelrot classes I--III; thus $\Mf_4$ generalizes this
solution to a quadratic potential ($c\ne0$). In this case $\Ac(q)=(\lambda^2+4s^2q^2)^2$,
$\Rc(q)=16s^4q^4+8s^2(2s^3+\lambda^2)q^2+\lambda^4+4s^3(s+\lambda^2)$, and the explicit formulas \eqref{d4:eq:4.12} take the
form
\[
\begin{aligned}
\alpha_3^2&=\frac{4s(s+\lambda^2)\bigl[\varepsilon_1\sqrt{\Rc(q)}-s(4s^2q^2+2s+\lambda^2)\bigr]}{(\lambda^2+4s^2q^2)^2},\\
\alpha_2&=\frac{4\lambda sq\bigl[\varepsilon_1\sqrt{\Rc(q)}-s(4s^2q^2+2s+\lambda^2)\bigr]}{(\lambda^2+4s^2q^2)^2},\\
\alpha_1&=\frac{\varepsilon_1(\lambda^2-4s^2q^2)\sqrt{\Rc(q)}+2s\bigl[4s^2(s-\lambda^2)q^2-\lambda^2(s+\lambda^2)\bigr]}{(\lambda^2+4s^2q^2)^2},\\
\omega_3&=\frac{\lambda\bigl[s(4s^2q^2+2s+\lambda^2)-\varepsilon_1\sqrt{\Rc(q)}\bigr]}{s(\lambda^2+4s^2q^2)} .
\end{aligned}
\]
\end{remark}

\begin{remark}[the Kharlamovs' solution for $c=0$ and an arbitrary area constant]\label{d4:rem:KhKh}
For $c=0$ the function $F$ is a first integral of system \eqref{d4:eq:1.5} on the whole phase space, not only on the level
$L=0$. After the change $\boldsymbol\alpha\mapsto-\boldsymbol\alpha$, equations \eqref{d4:eq:1.5} with $c=0$, $\gamma=1$
coincide with the equations of the Kovalevskaya--Yehia gyrostat in the form \cite[(1.9)]{KhRKh16}, and the functions $H$,
$L$, $F$ turn into the integrals $H$, $-L$, $K$ of \cite[(1.10)]{KhRKh16}. For this system P.\,V.~Kharlamov and
E.\,I.~Kharlamova~\cite{KhKh69,Kh71} constructed a solution that exists on any level of the area integral. We present it in
the form \cite[(1.27)--(1.29)]{KhRKh16}, passing to our notation; the area constant $\ell$ below is the value of our integral
$L$, and the parameter and the auxiliary variable denoted in \cite{KhRKh16} by $s$ and $\sigma$ are denoted by $\tau$ and
$\varphi$.

We fix $\ell$ and a number $\tau\ne0$ and set
\[
\varkappa^2=\ell^2+\lambda^2\tau^2,\qquad \rho^2=1-\frac{2\varkappa^2}{\tau},\qquad
\mathcal G^2=\frac12\Bigl[\Bigl(X+\frac{\lambda}{\varkappa}\Bigr)^2+\Bigl(\rho Y-\frac{\ell}{\tau\varkappa}\Bigr)^2-1\Bigr],
\]
where $(X,Y)=(\cos\varphi,\sin\varphi)$ for $\rho^2\ge0$ and
$(X,Y)=\varepsilon\,(\operatorname{ch}\varphi,\mathrm i\operatorname{sh}\varphi)$, $\varepsilon=\pm1$, for $\rho^2<0$. In both
cases $X^2+Y^2=1$. Then the formulas
\[
\begin{aligned}
\omega_1&=\frac{\ell}{\tau}-\varkappa\rho Y,\qquad \omega_2=-\rho\sqrt{\tau}\,\mathcal G,\qquad \omega_3=\lambda+2\varkappa X,\\
\alpha_1&=2\varkappa^2Y^2-\frac{\lambda\tau X-\ell\rho Y}{\varkappa},\qquad \alpha_2=2\varkappa\sqrt{\tau}\,Y\mathcal G,\qquad
\alpha_3=\frac{\ell X+\lambda\tau\rho Y}{\varkappa},
\end{aligned}
\]
in which $\varphi(t)$ is determined by the equation $\dot\varphi^{\,2}=\operatorname{sgn}(\rho^2)\,\tau\,\mathcal G^2$, give a
solution of equations \eqref{d4:eq:1.5} for $c=0$, $\gamma=1$. In \cite{KhRKh16} one takes $\varepsilon=1$; replacing
$\varepsilon$ by $-\varepsilon$ is equivalent to the shift $\varphi\mapsto\varphi+\mathrm i\pi$ and also gives a solution. The
sign of $\varepsilon$ is essential for reality: in the hyperbolic case real motions correspond to the values of $\varphi$
for which $\mathcal G^2<0$; otherwise $\omega_2$ and $\alpha_2$ are imaginary. On the solution $\Gamma=1$, $L=\ell$, and the
energy integral and the Kovalevskaya--Yehia integral take the values
\[
h=2\varkappa^2-\frac{\lambda^2}{2}+\frac{1}{2\tau},\qquad f=\Bigl(\frac{1}{2\tau}-\lambda^2\Bigr)^2+4\lambda^2\bigl(\tau-\varkappa^2\bigr).
\]
For $\lambda=0$ this implies the relation $(h-2\ell^2)^2=f$ corresponding to the especially remarkable motions of Appelrot
classes~II and~III~\cite{Appel40}. Since $\ell$ and $\tau$ are free parameters, for a given $\lambda$ this solution fills a
three-dimensional invariant manifold in the phase space.

Let us compare this solution with the subsystem $\Mf_4$. For $\ell=0$ we have $\varkappa=|\lambda\tau|$ and
$\rho^2=1-2\lambda^2\tau$, and the Kharlamovs' formulas describe the points of $\Mf_4$ for $c=0$. The parameter $s$ of the
curve $\D_4$ equals the value of the partial integral $S$ at these points, and
\[
s=-\frac{1}{2\tau},\qquad \varkappa=\frac{|\lambda|}{2|s|},\qquad \rho^2=\frac{s+\lambda^2}{s} .
\]
Therefore the $s$-axis is divided into three intervals. The values $s>0$ correspond to $\tau<0$ and the trigonometric case
($\rho^2>1$), the values $s<-\lambda^2$ correspond to $0<\tau<1/(2\lambda^2)$ and also to the trigonometric case
($0<\rho^2<1$), and the values $-\lambda^2<s<0$ correspond to $\tau>1/(2\lambda^2)$ and the hyperbolic case ($\rho^2<0$). In
the last case
$\mathcal G^2=\frac12\bigl[(\varepsilon\operatorname{ch}\varphi+\operatorname{sgn}\lambda/\tau)^2+|\rho^2|\operatorname{sh}^2\varphi-1\bigr]$,
and for $\varepsilon=\operatorname{sgn}\lambda$ the quantity $\mathcal G^2$ is positive for all real $\varphi$; real motions
are obtained only for $\varepsilon=-\operatorname{sgn}\lambda$ (for $\lambda>0$, as in \cite{KhRKh16}, for
$(X,Y)=(-\operatorname{ch}\varphi,-\mathrm i\operatorname{sh}\varphi)$).

The Kharlamovs' variables and the variable $q$ are related by mutually inverse formulas. On the one hand,
\[
q=\frac{\omega_2}{\alpha_3}=-\frac{\varkappa\,\mathcal G}{\lambda\sqrt{\tau}\,Y},\qquad \mathcal G^2=\frac{q^2Y^2}{\tau}=-2s\,q^2Y^2 .
\]
On the other hand, from $\omega_3=\lambda+2\varkappa X$, $\alpha_3^2=\rho^2Y^2$ and the explicit formulas \eqref{d4:eq:4.12}
for $c=0$, $\gamma=1$ we obtain
\[
X=\operatorname{sgn}(\lambda s)\,\frac{2s^2-\varepsilon_1\sqrt{\Rc(q)}}{\lambda^2+4s^2q^2},\qquad
Y^2=\frac{s\,\alpha_3^2}{s+\lambda^2}=\frac{4s^2\bigl[\varepsilon_1\sqrt{\Rc(q)}-s(4s^2q^2+2s+\lambda^2)\bigr]}{(\lambda^2+4s^2q^2)^2},
\]
where $\Rc(q)=16s^4q^4+8s^2(2s^3+\lambda^2)q^2+\lambda^4+4s^3(s+\lambda^2)$. Under these substitutions the identity
$X^2+Y^2=1$ is equivalent to the condition $\Gamma=1$, and the definition of $\mathcal G^2$ agrees with the formula
$\mathcal G^2=q^2Y^2/\tau$ given above; the values of $h$, $f$ coincide with $h(s)$, $f(s)$ from \eqref{d4:eq:1.6}; the
equation $\dot\varphi^{\,2}=\operatorname{sgn}(\rho^2)\tau\mathcal G^2$ turns into quadrature \eqref{d4:eq:4.8}; the
explicit formulas \eqref{d4:eq:4.12} reproduce the Kharlamovs' expressions for all six variables. The two signs
$\varepsilon_1=\pm1$ correspond to two values of $\varphi$ with the same $q$.

The families denoted in \cite{KhRKh16} by $\Mf_2$ ($\tau<0$) and $\Mf_3$ ($\tau>0$), which should not be confused with the
subsystems $\Mf_2$, $\Mf_3$ of the present paper, correspond to the values $s>0$ and $s<0$ of one family $\Mf_4$; the
hyperbolic interval $-\lambda^2<s<0$ belongs to the second of them. Thus, for $c=0$ the subsystem $\Mf_4$ is the section by
the level $L=0$ of the Kharlamovs' three-dimensional invariant manifold. Whether there exists a similar continuation of
$\Mf_4$ to the levels $L\ne0$ for $c\ne0$ remains an open question: in the present paper only the level $L=0$ is considered.
\end{remark}

\subsection{The points of $\Mf_4$ are rank-1 critical points of the momentum map}\label{d4:s:crit}
Let us show that all points of $\Mf_4$ are critical points of the momentum map and that the rank at them equals one, except
for finitely many values of $s$.

\subsubsection{Lagrange conditions with explicit multipliers}
Let $G_s=F+2\varrho H$, $\varrho=s+\lambda^2$. We formulate a sufficient condition for the vanishing of the Hamiltonian vector
field of a function $G$ on $e(3)^*$. In the variables $(\mathbf M,\boldsymbol\alpha)$ this field has the form
$\dot{\mathbf M}=\mathbf M\times\partial_{\mathbf M}G+\boldsymbol\alpha\times\partial_{\boldsymbol\alpha}G$,
$\dot{\boldsymbol\alpha}=\boldsymbol\alpha\times\partial_{\mathbf M}G$. If at some point
\begin{equation}\label{d4:eq:5.1}
\frac{\partial G}{\partial\mathbf M}=\mu\,\boldsymbol\alpha,\qquad \frac{\partial G}{\partial\boldsymbol\alpha}=\mu\,\mathbf M+\nu\,\boldsymbol\alpha
\end{equation}
for some $\mu$, $\nu$, then
$\dot{\mathbf M}=\mu\,\mathbf M\times\boldsymbol\alpha+\boldsymbol\alpha\times(\mu\mathbf M+\nu\boldsymbol\alpha)=0$,
$\dot{\boldsymbol\alpha}=\mu\,\boldsymbol\alpha\times\boldsymbol\alpha=0$, i.e., $X_G=0$. Conditions \eqref{d4:eq:5.1} mean
that $dG=\mu\,d(2L)+\nu\,d(\Gamma/2)$, i.e., $dG|_{\Pc_0^4}=0$. Let us show that on $\Mf_4$ these conditions hold with
explicitly computable multipliers.

\begin{theorem}\label{d4:th:crit}
On the set $\{G_1=G_2=G_3=0,\ L=0\}$ with $p=\gamma\lambda/(2s)$ (the integral $\Gamma$ is not fixed), conditions
\eqref{d4:eq:5.1} hold for $G_s=F+2(s+\lambda^2)H$ with the explicit multipliers
\begin{equation}\label{d4:eq:5.2}
\mu=-2c\lambda\,\alpha_3,\qquad \nu=4c(s+\lambda^2)-\frac{2\gamma^2\lambda^2}{s}=4c(s+\lambda^2)-8p^2s .
\end{equation}
In particular, $X_{G_s}=0$ on $\Mf_4(s)$, i.e., $dF=-2(s+\lambda^2)\,dH$ on $T\Pc_0^4$, and all points of $\Mf_4$ are
critical.
\end{theorem}

\begin{proof}
Since $M_1=2\omega_1$, $M_2=2\omega_2$, $M_3=\omega_3+\lambda$, we have
$\partial G/\partial M_{1,2}=\frac12\partial G/\partial\omega_{1,2}$, $\partial G/\partial M_3=\partial G/\partial\omega_3$.

We first compute the gradient of the function $G=G_s$. We set $X=\omega_1^2-\omega_2^2-\gamma\alpha_1+c\alpha_3^2$,
$Y=2\omega_1\omega_2-\gamma\alpha_2$, $K_\omega=\omega_1^2+\omega_2^2$. Then
$F=X^2+Y^2+2\lambda(\omega_3-\lambda)K_\omega-4\lambda\alpha_3\bigl(\omega_1(\gamma+c\alpha_1)-c\omega_2\alpha_2\bigr)$, and
direct differentiation gives
\begin{equation*}
\begin{aligned}
\tfrac12\partial_{\omega_1}G&=2\omega_1X+2\omega_2Y+2\lambda(\omega_3-\lambda)\omega_1-2\lambda\alpha_3(\gamma+c\alpha_1)+2\varrho\omega_1,\\
\tfrac12\partial_{\omega_2}G&=-2\omega_2X+2\omega_1Y+2\lambda(\omega_3-\lambda)\omega_2+2c\lambda\alpha_3\alpha_2+2\varrho\omega_2,\\
\partial_{\omega_3}G&=2\lambda K_\omega+2\varrho\omega_3,\\
\partial_{\alpha_1}G&=-2\gamma X-4c\lambda\alpha_3\omega_1+2\varrho(\gamma+2c\alpha_1),\\
\partial_{\alpha_2}G&=-2\gamma Y+4c\lambda\alpha_3\omega_2-4c\varrho\alpha_2,\\
\partial_{\alpha_3}G&=4cX\alpha_3-4\lambda\bigl(\omega_1(\gamma+c\alpha_1)-c\omega_2\alpha_2\bigr).
\end{aligned}
\end{equation*}

Let us find the values of the quantities involved on the set under consideration. From \eqref{d4:eq:3.7}, \eqref{d4:eq:3.8} and
the computations carried out in the proof of Proposition~\ref{d4:prop:HF}, we have $\omega_1=p\alpha_3$, $\omega_2=q\alpha_3$,
$X=s+\frac{\lambda^2\vartheta B}{\varrho}$, $Y=\frac{2pq\lambda^2\vartheta}{\varrho}$,
$\omega_3-\lambda=-\lambda\bigl(\frac{\vartheta E}{\varrho}+1\bigr)$, $K_\omega=(p^2+q^2)\vartheta$,
$\alpha_1=\frac s\gamma\bigl(\frac{\vartheta B}\varrho-1\bigr)$, $\alpha_2=\frac{\lambda q\vartheta}{\varrho}$, and also
$B+2q^2-E=0$, $2ps=\gamma\lambda$.

Let us now verify the first of conditions \eqref{d4:eq:5.1}: $\partial G/\partial\mathbf M=\mu\boldsymbol\alpha$. Dividing the
first component by $\alpha_3$, we obtain
\[
\begin{aligned}\frac{\partial_{\omega_1}G}{2\alpha_3}&=2pX+2qY-2\lambda^2p\Bigl(\frac{\vartheta E}{\varrho}+1\Bigr)-2\lambda(\gamma+c\alpha_1)+2\varrho p\\
&=2ps+\frac{2p\lambda^2\vartheta}{\varrho}(B+2q^2-E)-2\lambda^2p-2\lambda\gamma+2\varrho p-2c\lambda\alpha_1 .\end{aligned}
\]
Here $B+2q^2-E=0$, and $2ps-2\lambda^2p+2\varrho p=4ps=2\gamma\lambda$; what remains is $-2c\lambda\alpha_1$, i.e.,
$\frac12\partial_{\omega_1}G=-2c\lambda\alpha_3\alpha_1=\mu\alpha_1$. Similarly,
\[
\frac{\partial_{\omega_2}G}{2\alpha_3}=q(-2s-2\lambda^2+2\varrho)+\frac{2q\lambda^2\vartheta}{\varrho}(-B+2p^2-E)+2c\lambda\alpha_2
=-\frac{4cq\lambda^2\vartheta}{\varrho}+2c\lambda\alpha_2=-2c\lambda\alpha_2,
\]
since $-B+2p^2-E=-2c$ and $\lambda q\vartheta/\varrho=\alpha_2$; hence $\frac12\partial_{\omega_2}G=\mu\alpha_2$. Finally,
$\partial_{\omega_3}G=2\lambda(p^2+q^2)\vartheta-\frac{2\varrho\lambda \vartheta E}{\varrho}=2\lambda \vartheta(p^2+q^2-E)=-2c\lambda \vartheta=\mu\alpha_3$.

We turn to the second condition in \eqref{d4:eq:5.1}: $\partial G/\partial\boldsymbol\alpha-\mu\mathbf M=\nu\boldsymbol\alpha$,
where $\mu\mathbf M=-2c\lambda\alpha_3(2\omega_1,2\omega_2,\omega_3+\lambda)$, and consider its components one by one.

For the first component we have $\partial_{\alpha_1}G+4c\lambda\alpha_3\omega_1=-2\gamma X+2\varrho\gamma+4c\varrho\alpha_1$.
From $\gamma\alpha_1=s\vartheta B/\varrho-s$ it follows that $\gamma \vartheta B/\varrho=\gamma(\gamma\alpha_1+s)/s$; therefore
$-2\gamma X+2\varrho\gamma=-2\gamma s-\frac{2\gamma^2\lambda^2\alpha_1}{s}-2\gamma\lambda^2+2\varrho\gamma=-\frac{2\gamma^2\lambda^2}{s}\alpha_1$,
and the sum equals $\bigl(4c\varrho-\frac{2\gamma^2\lambda^2}{s}\bigr)\alpha_1=\nu\alpha_1$.

For the second component we have $\partial_{\alpha_2}G+4c\lambda\alpha_3\omega_2=-2\gamma Y+8c\lambda q\vartheta-4c\varrho\alpha_2$.
Since $q\vartheta=\varrho\alpha_2/\lambda$ and $-2\gamma Y=-4\gamma pq\lambda^2\vartheta/\varrho=-4\gamma\lambda p\,\alpha_2$, we
obtain $(4c\varrho-4\gamma\lambda p)\alpha_2=\nu\alpha_2$, because $4\gamma\lambda p=8p^2s=2\gamma^2\lambda^2/s$.

Finally, consider the third component $\partial_{\alpha_3}G+2c\lambda\alpha_3(\omega_3+\lambda)$. Dividing it by $\alpha_3$ and
using the equality $\omega_3+\lambda=-2(p\alpha_1+q\alpha_2)$, we obtain
$4cX-4\lambda p\gamma-4c\lambda(p\alpha_1-q\alpha_2)-4c\lambda(p\alpha_1+q\alpha_2)=4cX-4\lambda\gamma p-8c\lambda p\alpha_1$.
By \eqref{d4:eq:3.7}, $8c\lambda p\alpha_1=4c\lambda^2(\vartheta B/\varrho-1)$; therefore the expression equals
$4cs+\frac{4c\lambda^2\vartheta B}{\varrho}-4\lambda\gamma p-\frac{4c\lambda^2\vartheta B}{\varrho}+4c\lambda^2=4c\varrho-4\lambda\gamma p=\nu$,
i.e., the third component equals $\nu\alpha_3$.

Thus, on the set under consideration conditions \eqref{d4:eq:5.1} hold with multipliers \eqref{d4:eq:5.2}, and, as shown
above, $X_{G_s}=0$.
\end{proof}

\subsubsection{The rank of the momentum map on $\Mf_4$}
Let us find out at which points of $\Mf_4$ the rank of the momentum map equals one.
\begin{prop}\label{d4:prop:rank}
At a point $x\in\Mf_4(s)$ the rank of the momentum map $(H,F)|_{\Pc_0^4}$ equals 1 if $q(x)$ is not a multiple root of
$\Qc_4$. Multiple roots are possible only in two cases:
\begin{equation}\label{d4:eq:5.4}
q=0\ \ \text{for}\ \ C_q=0,\qquad\text{or}\qquad q^2=-B_q\ \ \text{for}\ \ B_q^2=C_q\iff (s^2-\gamma^2)(s^2+4c\lambda^2)=0 ,
\end{equation}
i.e., for finitely many values of $s$ (singular points of the curve $\D_4$ and its points of tangency with other components).
\end{prop}
\begin{proof}
By Theorem~\ref{d4:th:crit}, the rank does not exceed 1. It equals 0 if and only if $dH|_{\Pc_0^4}=0$, i.e., $X_H(x)=0$: $x$
is an equilibrium. Along a trajectory in $\Mf_4(s)$, $\dot q=\frac{d}{dt}(\omega_2/\alpha_3)$ is the derivative of the function
$\omega_2/\alpha_3$ along the field $X_H$. If $\dot q(x)\ne0$, then $X_H(x)\ne0$. If $\dot q(x)=0$, then $\Qc_4(q)=0$ by
\eqref{d4:eq:4.8}, and $\ddot q=\frac12\Qc_4'(q)$; for $\Qc_4'(q)\ne0$ we have $\ddot q\ne0$, i.e., the trajectory does not
stand still, and again $X_H(x)\ne0$. Hence $X_H(x)=0$ is possible only if $\Qc_4(q)=\Qc_4'(q)=0$. Since
$\Qc_4'(q)=4q(q^2+B_q)$, a multiple root is $q=0$ for $C_q=\Qc_4(0)=0$ or $q^2=-B_q$ for $\Qc_4(q)=C_q-B_q^2=0$, which by
\eqref{d4:eq:4.10} gives \eqref{d4:eq:5.4}.
\end{proof}

Combining the results of Sections~\ref{s:M4}--\ref{d4:s:crit}, we obtain the following theorem.

\begin{theorem}[on the subsystem $\Mf_4$]\label{d4:th:M4}
Let $\gamma\lambda\ne0$ and $\alpha_3\omega_1(\gamma\alpha_3+2\lambda\omega_1)\ne0$. Then:
\begin{enumerate}
\item $\Mf_4=\{\Psi_1=\Psi_2=0\}\cap\Pc_0^4$ is a two-dimensional invariant set defined by the two invariant relations
\eqref{d4:eq:2.11};
\item on $\Mf_4$ the function $\Psi$ vanishes, and $S=\gamma\lambda\alpha_3/(2\omega_1)$ is a partial integral;
\item on $\Mf_4(s)=\Mf_4\cap\{S=s\}$ the integrals take the values $H=h(s)$, $F=f(s)$, i.e., the value of the partial integral
is the parameter of the curve $\D_4$;
\item the motion on $\Mf_4(s)$ reduces to the elliptic quadrature $\dot q^{\,2}=\Qc_4(q)$ with polynomial \eqref{d4:eq:4.7};
all variables are given by formulas \eqref{d4:eq:4.4}, and explicitly by formulas \eqref{d4:eq:4.12};
\item all points of $\Mf_4$ are critical points of the momentum map, $X_{F+2(s+\lambda^2)H}=0$, and the rank equals 1
outside the multiple roots of $\Qc_4$.
\end{enumerate}
\end{theorem}

\section{The theorem on the exhaustion of the critical set}\label{s:isch}
\subsection{Statement and result}
In this section we prove that the subsystems $\Mf_1$--$\Mf_4$ constructed in Sections~\ref{s:diskr} and~\ref{s:podsist}
exhaust the critical set of the momentum map. As above, we consider case \eqref{rcd:8.3}, i.e., $c_1=\gamma$, $c_2=0$,
$c_3=c$, $c_4=0$, on the level $L=0$ with $\gamma\lambda c\ne0$. For convenience, we write out once again the functions
used:
\[
H=\omega_1^2+\omega_2^2+\tfrac12\omega_3^2+\gamma\alpha_1+c(\alpha_1^2-\alpha_2^2),\qquad
L=\omega_1\alpha_1+\omega_2\alpha_2+\tfrac12(\omega_3+\lambda)\alpha_3,\qquad \Gamma=\alpha_1^2+\alpha_2^2+\alpha_3^2,
\]
\[
F=(\omega_1^2-\omega_2^2-\gamma\alpha_1+c\alpha_3^2)^2+(2\omega_1\omega_2-\gamma\alpha_2)^2+2\lambda(\omega_3-\lambda)(\omega_1^2+\omega_2^2)
-4\lambda\alpha_3\bigl[\omega_1(\gamma+c\alpha_1)-c\,\omega_2\alpha_2\bigr];
\]
here $\omega_1=M_1/2$, $\omega_2=M_2/2$, $\omega_3=M_3-\lambda$.

\begin{theorem}\label{r5:t:main}
Let $\gamma\lambda c\ne0$. Then every critical point of the momentum map $(H,F)\colon\Pc_0^4\to\mathbb R^2$ that is not an
equilibrium belongs to the union $\Mf_1\cup\Mf_2\cup\Mf_3\cup\Mf_4$, and the image of the subsystem $\Mf_k$ lies on the
curve $\D_k$.
\end{theorem}

The equilibria, which are the rank-0 points, were found in Section~\ref{s:rank0}; thus Theorem~\ref{r5:t:main} together with
the results of this section describes the whole critical set. The final result is stated in the main theorem,
Theorem~\ref{r5:t:bif} (Section~\ref{r5:s:cor}).

The proof follows the scheme proposed in~\cite{Gash95} for the Kovalevskaya--Yehia gyrostat, and we indicate here the
correspondence with the formulas of that paper. The rank condition is written as a Lagrange system with undetermined
multipliers; this is an analog of system (11) from~\cite{Gash95}. The reflection $(\omega_2,\alpha_2)\mapsto(-\omega_2,-\alpha_2)$
preserves all integrals and splits the system into four ``even'' and two ``odd'' equations. The odd equations form a
homogeneous linear system in $(\omega_2,\alpha_2)$ with a symmetric matrix $\mathbf B$ (an analog of (12)--(13)
from~\cite{Gash95}), and the further splitting into cases is determined by which vector $(\omega_2,\alpha_2)$ lies in the
kernel of this matrix. If $\omega_2=\alpha_2=0$, the odd equations hold identically; this is case~(a). If $\omega_2=0$,
$\alpha_2\ne0$, then the second column of $\mathbf B$ vanishes; this is case~(b). Finally, for $\omega_2\ne0$ the
determinant of $\mathbf B$ equals zero, and either $\mathbf B=0$ (case~(c1)) or the rank of $\mathbf B$ equals one
(case~(c2)). In each case the multipliers are expressed in terms of the phase variables (an analog of (14)
from~\cite{Gash95}), and the remaining equations factor, each factor leading either to one of the subsystems
$\Mf_1$--$\Mf_4$ or to a contradiction with the condition $\Gamma=1$ (an analog of (15) from~\cite{Gash95}). All
eliminations are carried out by substitution from equations linear in the variable being eliminated, followed by
factorization; the degenerate subcase $\Omega_4=0$ is treated separately (Section~\ref{r5:s:w4}).

\subsection{Kovalevskaya-type variables}
\subsubsection{Variables, integrals and equations of motion}
Following S.\,V.~Kovalevskaya~\cite{Kow89}, we introduce the complex variables
\[
w_1=\omega_1+\mathrm i\omega_2,\quad w_2=\omega_1-\mathrm i\omega_2,\quad w_3=\omega_3,\qquad
x_1=\alpha_1+\mathrm i\alpha_2,\quad x_2=\alpha_1-\mathrm i\alpha_2,\qquad z=\alpha_3 ;
\]
they coincide with variables (2.1) of the survey~\cite{KhRKh16}. We also set
\[
\xi_1=w_1^2-\gamma x_1+cz^2,\qquad \xi_2=w_2^2-\gamma x_2+cz^2 .
\]
The quantity $\xi_1$ is an analog of the Kovalevskaya variable $\xi=(p+\mathrm iq)^2+\nu_1+\mathrm i\nu_2$~\cite{Kow89}; it
corresponds to $y_1$ in~\cite{Gash95}. In these variables the functions $F$, $H$, $L$, $\Gamma$ take the form
\[
\begin{gathered}
F=\xi_1\xi_2+2\lambda(w_3-\lambda)w_1w_2-2\lambda z\bigl[\gamma(w_1+w_2)+c(w_1x_1+w_2x_2)\bigr],\\
H=w_1w_2+\tfrac12w_3^2+\tfrac\gamma2(x_1+x_2)+\tfrac c2(x_1^2+x_2^2),\\
L=\tfrac12(w_1x_2+w_2x_1)+\tfrac12(w_3+\lambda)z,\qquad \Gamma=x_1x_2+z^2 ,
\end{gathered}
\]
and the equations of motion \eqref{d4:eq:1.5} are written as follows:
\[
\begin{aligned}
\dot w_1&=\tfrac{\mathrm i}{2}\bigl((2cx_2+\gamma)z-w_1(w_3-\lambda)\bigr), &\qquad
\dot w_3&=\tfrac{\mathrm i}{2}(x_1-x_2)\bigl(2c(x_1+x_2)+\gamma\bigr),\\
\dot x_1&=-\mathrm i\,(w_3x_1-w_1z), &
\dot z&=-\tfrac{\mathrm i}{2}\,(w_1x_2-w_2x_1);
\end{aligned}
\]
the equations for $w_2$ and $x_2$ are obtained by complex conjugation. The functions $H$, $L$, $\Gamma$ are conserved, and the
derivative of $F$ by virtue of the equations of motion equals
\[
\dot F=2\mathrm ic\,L\,\bigl(\gamma z(x_1-x_2)+\lambda(w_1x_1-w_2x_2)-z(w_1^2-w_2^2)\bigr),
\]
so that $F$ is a first integral on the level $L=0$, in agreement with Section~\ref{s:diskr}.

\subsubsection{Criticality conditions in complex variables}
When computing critical points, it is convenient not to introduce a Lagrange multiplier for the constraint $\Gamma=1$ but to
differentiate the functions along vector fields tangent to the levels of $\Gamma$. This device was applied to the Kovalevskaya
top in two constant fields in~\cite[(3.18)--(3.19)]{Kh05}, and then to the Kovalevskaya gyrostat in two fields
in~\cite[Lemma~6]{Kh07} and to the generalized gyrostat in a double field in~\cite[(2.16)]{Kh14}. In the case of one force
field the corresponding vector fields have the form
\begin{equation}\label{r6:Y}
Y_1=z\,\frac{\partial}{\partial x_2}-\frac12x_1\frac{\partial}{\partial z},\qquad
Y_2=z\,\frac{\partial}{\partial x_1}-\frac12x_2\frac{\partial}{\partial z},\qquad
Y_3=x_1\frac{\partial}{\partial x_1}-x_2\frac{\partial}{\partial x_2}.
\end{equation}
They are obtained from the components $R_k$ of the field $\boldsymbol\alpha\times\partial/\partial\boldsymbol\alpha$ by an
invertible linear change with constant coefficients: $Y_1=\frac12(R_2-\mathrm iR_1)$, $Y_2=\frac12(R_2+\mathrm iR_1)$,
$Y_3=-\mathrm iR_3$. In particular, fields \eqref{r6:Y} are tangent to the levels of $\Gamma$ (for example,
$Y_1\Gamma=zx_1-\frac12x_1\cdot2z=0$) and are related by the identity $x_1Y_2-x_2Y_1=zY_3$, so that for $z\ne0$ two of them
suffice.

\begin{lemma}\label{r5:l:31c}
For a smooth function $\Lambda(w_1,w_2,w_3,x_1,x_2,z)$, the conditions $\partial\Lambda/\partial\boldsymbol\omega=0$,
$\partial\Lambda/\partial\boldsymbol\alpha=\nu\boldsymbol\alpha$ for some $\nu$ are equivalent to the system
\[
\frac{\partial\Lambda}{\partial w_1}=\frac{\partial\Lambda}{\partial w_2}=\frac{\partial\Lambda}{\partial w_3}=0,\qquad
Y_1\Lambda=Y_2\Lambda=Y_3\Lambda=0 ,
\]
i.e., $2z\Lambda_{x_2}=x_1\Lambda_z$, $2z\Lambda_{x_1}=x_2\Lambda_z$, $x_1\Lambda_{x_1}=x_2\Lambda_{x_2}$. Moreover,
$\Lambda_{x_1}=\frac\nu2x_2$, $\Lambda_{x_2}=\frac\nu2x_1$, $\Lambda_z=\nu z$.
\end{lemma}
\begin{proof}
The derivatives with respect to the complex variables are expressed in terms of the real ones:
$\Lambda_{w_1}=\frac12(\Lambda_{\omega_1}-\mathrm i\Lambda_{\omega_2})$, $\Lambda_{x_1}=\frac12(\Lambda_{\alpha_1}-\mathrm i\Lambda_{\alpha_2})$
and the conjugate formulas for $w_2$, $x_2$. Therefore the first group of conditions is equivalent to
$\partial\Lambda/\partial\boldsymbol\omega=0$, and the condition $\partial\Lambda/\partial\boldsymbol\alpha=\nu\boldsymbol\alpha$
gives $\Lambda_{x_1}=\frac\nu2(\alpha_1-\mathrm i\alpha_2)=\frac\nu2x_2$, and similarly for $\Lambda_{x_2}$, $\Lambda_z$. For
$\boldsymbol\alpha\ne0$, the condition $\partial\Lambda/\partial\boldsymbol\alpha=\nu\boldsymbol\alpha$ is equivalent to
$\boldsymbol\alpha\times\partial\Lambda/\partial\boldsymbol\alpha=0$, i.e., $R_1\Lambda=R_2\Lambda=R_3\Lambda=0$, and by the
invertibility of the change this is equivalent to $Y_1\Lambda=Y_2\Lambda=Y_3\Lambda=0$.
\end{proof}

\begin{remark}
In the survey~\cite[(3.4)]{KhRKh16}, where one field is considered and the same variables (2.1) are used, the corresponding
equations are written with the factors $x_1$ and $x_2$ interchanged: they contain the operators
$2z\,\partial/\partial x_1-x_1\partial/\partial z$, $2z\,\partial/\partial x_2-x_2\partial/\partial z$ and
$x_1\partial/\partial x_2-x_2\partial/\partial x_1$. These operators are not tangent to the Poisson sphere, as is seen already
from the function $\Gamma$, for which all points of a level are critical: the first operator gives
$2z(x_2-x_1)=-4\mathrm i\alpha_2\alpha_3$, and the third gives $x_1^2-x_2^2=4\mathrm i\alpha_1\alpha_2$. Therefore
in~\cite[(3.4)]{KhRKh16} one should read $x_2$ instead of $x_1$ and vice versa. In~\cite{Kh05,Kh07,Kh14} the fields are
written correctly; for zero intensity of the second field they turn into~\eqref{r6:Y}.
\end{remark}

\subsubsection{The Lagrange system in Kovalevskaya form}
As will be shown in Section~\ref{r5:s:rank}, rank-1 critical points are described by system \eqref{r5:lagr} with the function
$\Lambda=F+2(s+\lambda^2)H-2\mu L$ and the multiplier $\nu$ at $d\Gamma$. On the subsystem $\Mf_4$ the multipliers $s$,
$\mu$, $\nu$ coincide with the parameter of the curve $\D_4$ and with the multipliers from Theorem~\ref{d4:th:crit},
respectively. By Lemma~\ref{r5:l:31c}, system \eqref{r5:lagr} is written in the Kovalevskaya variables as six equations
analogous to system (11) from~\cite{Gash95}:
\begin{align*}
E_{w_1}&\equiv\Lambda_{w_1}=2w_1\xi_2+2(s+\lambda w_3)w_2-\mu x_2-2\lambda z(\gamma+cx_1)=0,\\
E_{w_2}&\equiv\Lambda_{w_2}=2w_2\xi_1+2(s+\lambda w_3)w_1-\mu x_1-2\lambda z(\gamma+cx_2)=0,\\
E_{w_3}&\equiv\Lambda_{w_3}=2(s+\lambda^2)w_3+2\lambda w_1w_2-\mu z=0,\\
E_{x_1}&\equiv\Lambda_{x_1}-\tfrac\nu2x_2=-\gamma\xi_2-2c\lambda zw_1+(s+\lambda^2)(\gamma+2cx_1)-\mu w_2-\tfrac\nu2x_2=0,\\
E_{x_2}&\equiv\Lambda_{x_2}-\tfrac\nu2x_1=-\gamma\xi_1-2c\lambda zw_2+(s+\lambda^2)(\gamma+2cx_2)-\mu w_1-\tfrac\nu2x_1=0,\\
E_z&\equiv\Lambda_z-\nu z=2cz(\xi_1+\xi_2)-2\gamma\lambda(w_1+w_2)-2c\lambda(w_1x_1+w_2x_2)-\mu(w_3+\lambda)-\nu z=0 .
\end{align*}
We keep the multiplier $\nu$, since its values on the subsystems will be needed below; eliminating it, we obtain the form of
Lemma~\ref{r5:l:31c} without the multiplier. These equations are related to the real equations of Section~\ref{r5:s:sym}, up
to constant factors, as follows: $E_{\omega_1}=\tfrac12(E_{w_1}+E_{w_2})$, $E_{\omega_3}=E_{w_3}$,
$E_{\alpha_1}=\tfrac12(E_{x_1}+E_{x_2})$, $E_{\alpha_3}=E_z$, and the odd equations are $\tfrac{1}{2\mathrm i}(E_{w_1}-E_{w_2})$
and $\tfrac{1}{2\mathrm i}(E_{x_1}-E_{x_2})$.

\subsection{The rank-drop condition and two auxiliary lemmas}\label{r5:s:rank}
The rank of the momentum map $J_0=H\times F$ at a point $x\in \Pc_0^4$ drops, i.e., does not exceed~1, if and only if for
some multipliers $(\theta_1,\theta_2)\ne(0,0)$ the differential $\theta_1\,dF+\theta_2\,dH$ belongs to the linear span of $dL$
and $d\Gamma$. For $\theta_1=0$ this implies $dH\in\operatorname{span}(dL,d\Gamma)$, and since $L$ and $\Gamma$ are Casimir
functions, this means that $X_H(x)=0$, i.e., $x$ is an equilibrium; such points were found in Section~\ref{s:rank0}. For
$\theta_1\ne0$ we normalize $\theta_1=1$ and write $\theta_2=2(s+\lambda^2)$; then the condition for the rank to drop to~1
takes the form
\begin{equation}\label{r5:lagr}
\frac{\partial\Lambda}{\partial\boldsymbol\omega}=0,\qquad \frac{\partial\Lambda}{\partial\boldsymbol\alpha}=\nu\boldsymbol\alpha,\qquad
\Lambda=F+2(s+\lambda^2)H-2\mu L ,
\end{equation}
with undetermined multipliers $s$, $\mu$, $\nu$. Two simple lemmas allow us not to return later to the questions of the
uniqueness of the multipliers and of degenerate subsets.

\begin{lemma}[uniqueness of the multipliers]\label{r5:l:uniq}
If at a point $x\in\Pc_0^4$ system \eqref{r5:lagr} holds for two different collections $(s,\mu,\nu)$, then $x$ is an
equilibrium.
\end{lemma}
\begin{proof}
Subtracting one relation from the other, we obtain $(s-s')\,dH\in\operatorname{span}(dL,d\Gamma)$. If $s\ne s'$, then
$X_H(x)=0$; if $s=s'$, then $(\mu-\mu')\,dL+(\nu-\nu')\,d\Gamma/2=0$, which is impossible, since $dL$ and $d\Gamma$ are
independent on $\Pc_0^4$.
\end{proof}

\begin{lemma}[closure, cf.~\cite{Kh05,Kh07}]\label{r5:l:clos}
Let $\mathcal Z$ be a closed set, let $x$ be a critical point that is not an equilibrium, and suppose that there are points of
$\mathcal Z$ on its trajectory arbitrarily close to $x$. Then $x\in\mathcal Z$.
\end{lemma}
\begin{proof}
The momentum map is invariant under the flow of $X_H$; therefore the critical set consists of whole trajectories. The
statement follows from the closedness of $\mathcal Z$.
\end{proof}

Lemma~\ref{r5:l:clos} is used as follows: if on the trajectory of a critical point some auxiliary analytic condition (the
vanishing of a denominator or of a factor) holds only at isolated moments of time, then these moments need not be considered
separately, since the point lies in the closure of the set where the condition is violated.

\paragraph{The case $\alpha_3\equiv0$.} In the subsequent computations many quantities are expressed by division by $\alpha_3$
(for example, $\omega_3$ from the relation $L=0$); therefore we first separate the points where $\alpha_3=0$. If $\alpha_3$
vanishes only at isolated moments of time, then by Lemma~\ref{r5:l:clos} such points lie in the closure of the set
$\{\alpha_3\ne0\}$ and require no separate consideration. It remains to consider the case where $\alpha_3=0$ on a whole
time interval. Then $\dot\alpha_3=\alpha_1\omega_2-\alpha_2\omega_1=0$, and the relation $L=0$ gives
$\omega_1\alpha_1+\omega_2\alpha_2=0$. Since $\alpha_1^2+\alpha_2^2=1$, these two equalities imply $\omega_1=\omega_2=0$,
i.e., the motion belongs to the pendulum subsystem $\Mf_1$ and is mapped to the curve $\D_1$. Therefore everywhere below we
assume that $\alpha_3\ne0$.

\subsection{Splitting of the equations by symmetry}\label{r5:s:sym}
The map $(\omega_2,\alpha_2)\mapsto(-\omega_2,-\alpha_2)$, which in the Kovalevskaya variables reduces to the permutation
$w_1\leftrightarrow w_2$, $x_1\leftrightarrow x_2$, preserves the functions $H$, $F$, $L$, $\Gamma$ and interchanges
$E_{w_1}\leftrightarrow E_{w_2}$, $E_{x_1}\leftrightarrow E_{x_2}$. Therefore system \eqref{r5:lagr} splits into four even
equations, corresponding to the derivatives with respect to $\omega_1$, $\omega_3$, $\alpha_1$, $\alpha_3$, and two odd ones.
After division by constant factors, the even equations have the form
\begin{align*}
E_{\omega_1}&:\ 2\omega_1(\omega_1^2+\omega_2^2+s+\lambda\omega_3+c\alpha_3^2)-\mu\alpha_1-2\gamma(\alpha_1\omega_1+\alpha_2\omega_2)
-2\lambda\alpha_3(\gamma+c\alpha_1)=0,\\
E_{\omega_3}&:\ 2(s+\lambda^2)\omega_3+2\lambda(\omega_1^2+\omega_2^2)-\mu\alpha_3=0,\\
E_{\alpha_1}&:\ \bigl(2c(s+\lambda^2)+\gamma^2-\tfrac\nu2\bigr)\alpha_1-c\gamma\alpha_3^2-2c\lambda\alpha_3\omega_1+\gamma(s+\lambda^2-\omega_1^2+\omega_2^2)-\mu\omega_1=0,\\
E_{\alpha_3}&:\ 4c^2\alpha_3^3+4c\alpha_3(\omega_1^2-\omega_2^2)-4c\gamma\alpha_1\alpha_3-4c\lambda(\alpha_1\omega_1-\alpha_2\omega_2)-4\gamma\lambda\omega_1-\nu\alpha_3-\mu(\lambda+\omega_3)=0,
\end{align*}
where $E_{\omega_1}=\tfrac12\partial\Lambda/\partial\omega_1$, $E_{\omega_3}=\partial\Lambda/\partial\omega_3$,
$E_{\alpha_1}=\tfrac12(\partial\Lambda/\partial\alpha_1-\nu\alpha_1)$, $E_{\alpha_3}=\partial\Lambda/\partial\alpha_3-\nu\alpha_3$.
The odd equations $\partial\Lambda/\partial\omega_2=0$, $\partial\Lambda/\partial\alpha_2=\nu\alpha_2$ form a homogeneous
linear system in $(\omega_2,\alpha_2)$ with a symmetric matrix (cf.~\cite[(12)]{Gash95}):
\begin{equation}\label{r5:odd}
\mathbf B\begin{pmatrix}\omega_2\\ \alpha_2\end{pmatrix}=0,\qquad
\mathbf B=\begin{pmatrix}b_{11} & b_{12}\\ b_{12} & b_{22}\end{pmatrix},\qquad
\begin{aligned}
b_{11}&=-2\bigl(s+\lambda\omega_3+\omega_1^2+\omega_2^2+\gamma\alpha_1-c\alpha_3^2\bigr),\\
b_{12}&=\mu+2\gamma\omega_1-2c\lambda\alpha_3,\qquad b_{22}=2c(s+\lambda^2)-\gamma^2+\tfrac\nu2 ;
\end{aligned}
\end{equation}
more precisely, $\partial\Lambda/\partial\omega_2=-2(b_{11}\omega_2+b_{12}\alpha_2)$ and
$\partial\Lambda/\partial\alpha_2-\nu\alpha_2=-2(b_{12}\omega_2+b_{22}\alpha_2)$. The entries of the matrix $\mathbf B$ are
even, i.e., they depend on $\omega_2$, $\alpha_2$ only through $\omega_2^2$.

In the Kovalevskaya variables the same system is written as the identities
\begin{equation*}
E_{w_1}-E_{w_2}=b_{11}(w_1-w_2)+b_{12}(x_1-x_2),\qquad E_{x_1}-E_{x_2}=b_{12}(w_1-w_2)+b_{22}(x_1-x_2),
\end{equation*}
in which the entries of the matrix are expressed symmetrically:
\[
b_{11}=-2\Bigl(s+\lambda w_3+w_1w_2+\frac\gamma2(x_1+x_2)-cz^2\Bigr),\qquad b_{12}=\mu+\gamma(w_1+w_2)-2c\lambda z ,
\]
and $b_{22}$ does not depend on the phase variables. Here $w_1-w_2=2\mathrm i\omega_2$, $x_1-x_2=2\mathrm i\alpha_2$, so that for
$\omega_2\ne0$ the ratio $\chi=\alpha_2/\omega_2=(x_1-x_2)/(w_1-w_2)$ is real. System \eqref{r5:lagr} is supplemented by the
relations $L=0$, i.e., $2\alpha_1\omega_1+2\alpha_2\omega_2+\alpha_3(\lambda+\omega_3)=0$, and $\Gamma=1$.

The determinant of the matrix $\mathbf B$ equals $b_{11}b_{22}-b_{12}^2$, and system \eqref{r5:odd} leads to three cases. In
case~(a) $\omega_2=\alpha_2=0$, and system \eqref{r5:odd} holds for any matrix $\mathbf B$. In case~(b) $\omega_2=0$,
$\alpha_2\ne0$, and then $b_{12}=b_{22}=0$. In case~(c) $\omega_2\ne0$ and $\det\mathbf B=0$; this case splits into
subcase~(c1), where $\mathbf B=0$, and subcase~(c2), where the matrix $\mathbf B$ has rank~1 and its kernel is spanned by the
vector $(1,\chi)$, i.e.,
\[
b_{11}=-\chi\,b_{12},\qquad b_{22}=-b_{12}/\chi,\qquad b_{12}\ne0 .
\]
Cases (b) and (c) are treated in Sections~\ref{r5:s:b} and~\ref{r5:s:c}, and case~(a) in Section~\ref{r5:s:a}.

\subsection{Case (b): $\omega_2=0$, $\alpha_2\ne0$}\label{r5:s:b}
The equalities $b_{12}=b_{22}=0$ uniquely determine two multipliers:
\[
\mu=2c\lambda\alpha_3-2\gamma\omega_1,\qquad \nu=2\gamma^2-4c(s+\lambda^2).
\]
Let first $s\ne-\lambda^2$ and $\omega_1\ne0$. Then the equation $E_{\omega_3}$ is solved for $\omega_3$, and the relation $L=0$
for $\alpha_1$:
\[
\omega_3=\frac{c\lambda\alpha_3^2-\gamma\alpha_3\omega_1-\lambda\omega_1^2}{s+\lambda^2},\qquad
\alpha_1=-\frac{\alpha_3\bigl(c\lambda\alpha_3^2-\gamma\alpha_3\omega_1-\lambda\omega_1^2+\lambda(s+\lambda^2)\bigr)}{2\omega_1(s+\lambda^2)} .
\]
After this substitution the functions $\widetilde E_{\omega_1}=\omega_1(s+\lambda^2)E_{\omega_1}$,
$\widetilde E_{\alpha_1}=\omega_1(s+\lambda^2)E_{\alpha_1}$, $\widetilde E_{\alpha_3}=\omega_1(s+\lambda^2)E_{\alpha_3}$ become
polynomials with the common factor
\[
\Omega_2=\omega_1^2+s+\lambda^2+c\alpha_3^2 ,
\]
namely,
\begin{align*}
\widetilde E_{\omega_1}&=2\,\Omega_2\bigl(c\lambda^2\alpha_3^2-\gamma\lambda\alpha_3\omega_1+s\omega_1^2\bigr),\\
\widetilde E_{\alpha_1}&=-\Omega_2\,(s+\lambda^2)\,(2c\lambda\alpha_3-\gamma\omega_1),\\
\widetilde E_{\alpha_3}&=2\,\Omega_2\bigl(c\gamma\lambda\alpha_3^2+2c(s+\lambda^2)\alpha_3\omega_1-\gamma^2\alpha_3\omega_1-\gamma\lambda\omega_1^2\bigr).
\end{align*}
Therefore either $\Omega_2=0$ or $\gamma\omega_1=2c\lambda\alpha_3$. In the second case the first equation reduces to
$\widetilde E_{\omega_1}/\Omega_2=2c\lambda^2\alpha_3^2(4cs-\gamma^2)/\gamma^2=0$, i.e., to $4cs=\gamma^2$, and the third
equation holds identically. Direct substitution shows that at these points $Z_1=Z_2=0$, i.e., they belong to the subsystem
$\Mf_3$ from~\eqref{rcd:8.13}.

Consider the branch $\Omega_2=0$, on which $s=-\omega_1^2-\lambda^2-c\alpha_3^2$, and express $\omega_3$ from $E_{\omega_3}$,
but, unlike the previous paragraph, do not express $\alpha_1$ from $L=0$. We introduce the function
\[
\widetilde\Phi=2\alpha_1(c\alpha_3^2+\omega_1^2)+\gamma\alpha_3^2+2\lambda\alpha_3\omega_1 ,
\]
which is obtained from $\Phi$ in \eqref{rcd:8.12} by eliminating $\omega_3$: on this branch
\[
(c\alpha_3^2+\omega_1^2)\,\Phi=c\alpha_3\,\widetilde\Phi,\qquad 2(c\alpha_3^2+\omega_1^2)\,L=\omega_1\widetilde\Phi,\qquad
E_{\alpha_1}=-2c\,\widetilde\Phi,
\]
and $E_{\omega_1}$ and $E_{\alpha_3}$ are also proportional to $\widetilde\Phi$. The denominator $c\alpha_3^2+\omega_1^2$ here
equals $-(s+\lambda^2)$ and is nonzero. Since $c\ne0$, the equation $E_{\alpha_1}$ gives $\widetilde\Phi=0$, and the whole
system reduces to this single relation, which implies $\Phi=0$ and $L=0$; the points of this branch belong to the subsystem
$\Mf_2$. Substituting $\alpha_1$ from $\widetilde\Phi=0$ and $\alpha_2^2=1-\alpha_1^2-\alpha_3^2$, we obtain identically
\[
F=\gamma^2+\Bigl(H+c-\frac{\lambda^2}2\Bigr)^2 ,
\]
i.e., the image lies on the curve $\D_2$.

It remains to consider the two excluded values. If $\omega_1=0$, then $L=0$ gives $\omega_3=-\lambda$, and the equation
$E_{\omega_3}$ takes the form $-2\lambda(s+\lambda^2+c\alpha_3^2)=0$, i.e., $\Omega_2=0$, and we return to the branch already
considered. If $s=-\lambda^2$, then $\omega_3$ drops out of $E_{\omega_3}$, and the equations $E_{\omega_3}$, $E_{\alpha_1}$
become homogeneous quadratic forms in $(\alpha_3,\omega_1)$:
\[
c\lambda\alpha_3^2-\gamma\alpha_3\omega_1-\lambda\omega_1^2=0,\qquad c\gamma\alpha_3^2+4c\lambda\alpha_3\omega_1-\gamma\omega_1^2=0 .
\]
Their resultant with respect to $\omega_1$ equals $-c\,\alpha_3^4(4c\lambda^2+\gamma^2)^2$; therefore, for $\alpha_3\ne0$,
solutions exist only for $c=c_*=-\gamma^2/(4\lambda^2)$, see~\eqref{d4:eq:2.18}. The common root of the forms in this case is
$\omega_1=-\gamma\alpha_3/(2\lambda)$, i.e., $K=\gamma\alpha_3+2\lambda\omega_1=0$ in the notation of \eqref{d4:eq:2.13}, and
after $\omega_3$ is determined from $L=0$ the equations $E_{\omega_1}$, $E_{\alpha_3}$ hold identically. We obtain exactly the
two-dimensional set $\mathcal K$ from Section~\ref{d4:ss:inv} (the exceptional case~(b)), which is mapped to the point
$s=-\lambda^2$ of the curve $\D_4$, see~\eqref{d4:eq:2.19}.

On the set $\mathcal K$ we also have $\Phi=0$, so that $\mathcal K\subset\Mf_2$, and the point $J_0(\mathcal K)$ lies on
$\D_2\cap\D_4$. Thus, in case (b), critical points that are not equilibria belong to $\Mf_2$ or $\Mf_3$.

\subsection{Case (c): $\omega_2\ne0$}\label{r5:s:c}
In this case the vector $(\omega_2,\alpha_2)$ is nonzero and lies in the kernel of the matrix $\mathbf B$, so that
$\det\mathbf B=0$. The subcase $\mathbf B=0$ leads to the subsystem $\Mf_3$ (Section~\ref{r5:s:c1}), and the subcase
$\operatorname{rank}\mathbf B=1$ leads to the subsystem $\Mf_4$ (Sections~\ref{r5:s:c2}--\ref{r5:s:w4}).

\subsubsection{Subcase (c1): $\mathbf B=0$}\label{r5:s:c1}
The equalities $b_{11}=b_{12}=b_{22}=0$ determine all three multipliers (cf.~\cite[(14)]{Gash95}):
\[
s=c\alpha_3^2-\gamma\alpha_1-\lambda\omega_3-\omega_1^2-\omega_2^2,\qquad \mu=2c\lambda\alpha_3-2\gamma\omega_1,\qquad \nu=2\gamma^2-4c(s+\lambda^2).
\]
We substitute them into the even equations and eliminate $\omega_3=-(2\alpha_1\omega_1+2\alpha_2\omega_2+\lambda\alpha_3)/\alpha_3$
by means of $L=0$. Denote by $\mathcal F_s$ the numerator of the quantity $4cs-\gamma^2$, and by $\widetilde E_{\omega_1}$,
$\widetilde E_{\alpha_1}$, $\widetilde E_{\alpha_3}$ the numerators of the even equations after this substitution:
\begin{align*}
\mathcal F_s&=-4c(\gamma\alpha_3-2\lambda\omega_1)\,\alpha_1+8c\lambda\alpha_2\omega_2+\alpha_3\bigl(4c^2\alpha_3^2+4c\lambda^2-4c(\omega_1^2+\omega_2^2)-\gamma^2\bigr),\\
\widetilde E_{\omega_1}&=-2(2c\lambda\alpha_3+\gamma\omega_1)\,\alpha_1-2\gamma\alpha_2\omega_2+2\alpha_3(2c\alpha_3\omega_1-\gamma\lambda).
\end{align*}
The other two equations are expressed in terms of these two identically:
\[
\widetilde E_{\alpha_1}=\alpha_1\mathcal F_s-\lambda \widetilde E_{\omega_1},\qquad \widetilde E_{\alpha_3}=2(\alpha_3\mathcal F_s+\omega_1\widetilde E_{\omega_1}).
\]
Since $\alpha_3\ne0$, it follows from $\widetilde E_{\omega_1}=\widetilde E_{\alpha_3}=0$ that $\mathcal F_s=0$, i.e., $4cs=\gamma^2$.

To find the image, we set $s=\gamma^2/(4c)$, express $\omega_3$ from $b_{11}=0$ (this is possible, since $\lambda\ne0$) and
denote by $\ell$, $e_1$, $e_3$ the functions $L$, $E_{\omega_1}$, $E_{\omega_3}$ after this substitution. Then the identity
\[
4\lambda\bigl(F-f_{\D_3}(H)\bigr)=a_L\,\ell+a_1\,e_1+a_3\,e_3+a_\Gamma(\Gamma-1)
\]
holds with the coefficients
\[
\begin{gathered}
a_L=2\bigl((8c\lambda^2+\gamma^2)\alpha_3-4\gamma\lambda\omega_1\bigr),\qquad a_1=\gamma\alpha_3+4\lambda\omega_1,\qquad
a_\Gamma=2\lambda(\gamma^2-4c\lambda^2),\\
a_3=-\frac{(16c^2\lambda^2+4c\gamma^2)\alpha_1+4c\gamma(\lambda^2+\omega_1^2+\omega_2^2)+\gamma^3}{2c\gamma},
\end{gathered}
\]
therefore the image lies on the line $\D_3$. The points themselves belong to the subsystem $\Mf_3$: for $4cs=\gamma^2$ the
equality $b_{11}=0$ is equivalent to $Z_1=0$, and $Z_2=0$ follows from the equation $E_{\omega_3}$ and the relation $L=0$
(see Section~\ref{r5:s:subkov}).

\subsubsection{Subcase (c2): $\operatorname{rank}\mathbf B=1$}\label{r5:s:c2}
We set $\alpha_2=\chi\omega_2$, $\chi\ne0$ (the value $\chi=0$ is considered in Section~\ref{r5:s:sub}). The rank conditions
$b_{11}=-\chi b_{12}$, $b_{22}=-b_{12}/\chi$ allow us to express the multipliers in terms of $b_{12}$ and $\chi$:
\begin{equation}\label{r5:m4a}
s=\frac{\chi b_{12}}{2}-\lambda\omega_3-\omega_1^2-\omega_2^2-\gamma\alpha_1+c\alpha_3^2,\qquad
\mu=b_{12}-2\gamma\omega_1+2c\lambda\alpha_3,\qquad
\nu=2\gamma^2-4c(s+\lambda^2)-\frac{2b_{12}}{\chi}.
\end{equation}
The relation $L=0$, in which now $\alpha_2\omega_2=\chi\omega_2^2$, gives
\begin{equation}\label{r5:m4d}
\omega_3=-\frac{2\alpha_1\omega_1+2\chi\omega_2^2+\lambda\alpha_3}{\alpha_3}.
\end{equation}
After substitution of \eqref{r5:m4a} and \eqref{r5:m4d}, the equation $E_{\omega_1}$ becomes linear in $b_{12}$, whence
\begin{equation}\label{r5:m4e}
b_{12}=-\frac{2\bigl(2c\lambda\alpha_1\alpha_3+\gamma\alpha_1\omega_1-2c\alpha_3^2\omega_1+\gamma\lambda\alpha_3+\gamma\chi\omega_2^2\bigr)}{\alpha_1-\chi\omega_1}
\end{equation}
(the value $\alpha_1=\chi\omega_1$ is considered in Section~\ref{r5:s:sub}). Then the numerator of the equation $E_{\alpha_1}$
turns out to be linear in $\omega_2^2$ with a coefficient proportional to $\chi\,\Omega_4$, where
\[
\Omega_4=4c(\alpha_3-2\chi\lambda)\,\alpha_1^2+2\bigl((1+2c\chi^2)\gamma\alpha_3-\gamma\chi\lambda-2c\chi\omega_1(\alpha_3-2\chi\lambda)\bigr)\alpha_1+\gamma\chi K_\chi ,
\]
and $K_\chi=\chi K-2\alpha_3\omega_1$, where $K=\gamma\alpha_3+2\lambda\omega_1$ is the function from \eqref{d4:eq:2.13}. For
$\Omega_4\ne0$ we find from this that
\[
\omega_2^2=\frac{\mathcal N}{\chi\,\Omega_4},
\]
\begin{align*}
\mathcal N={}&-4c\chi(\gamma\alpha_3-2\lambda\omega_1)\,\alpha_1^3\\
&+\bigl(4c\alpha_3(\alpha_3-2\chi\lambda)(c\chi\alpha_3-\lambda)-4c\chi\omega_1^2(\alpha_3+2\chi\lambda)-\gamma^2\chi\alpha_3-2\gamma\omega_1(\alpha_3-\chi\lambda)\bigr)\alpha_1^2\\
&+2\bigl(2c(1+c\chi^2)\alpha_3^3\omega_1-(1+3c\chi^2)\gamma\lambda\alpha_3^2+2c\chi^2\alpha_3\omega_1(\omega_1^2-2\lambda^2)\\
&\qquad+\gamma\chi\alpha_3(\lambda^2+\omega_1^2)-\gamma\chi^2\lambda\omega_1^2\bigr)\alpha_1
+\chi\alpha_3(2c\alpha_3\omega_1-\gamma\lambda)K_\chi .
\end{align*}
The case $\Omega_4=0$ is treated separately in Section~\ref{r5:s:w4}.

After substitution of $b_{12}$ and $\omega_2^2$, the numerators of the two remaining equations factor:
\begin{align*}
\widetilde E_{\omega_3}&=2\,K_\chi\,\bigl(\alpha_{1} - \chi \omega_{1}\bigr)^{2}\,\alpha_{3}^{2}\,\mathcal F_0\,\mathcal F_3,\\
\widetilde E_{\alpha_3}&=2\,\bigl(\alpha_{1} - \chi \omega_{1}\bigr)\,K_\chi\,\chi\,\alpha_{3}\,\mathcal F_0\,\bigl(4 c\alpha_{1} + \gamma\bigr)\,\mathcal F_3 ,
\end{align*}
where
\begin{align*}
\mathcal F_0&=2\alpha_1(\alpha_1-\chi\omega_1)^2+2\alpha_3\bigl((1+c\chi^2)\alpha_3-\chi\lambda\bigr)\alpha_1+\chi\alpha_3K_\chi,\\
\mathcal F_3&=k_3\,\alpha_1+4c^2\alpha_3^2(\gamma\chi-2\omega_1)+4c\lambda\alpha_3(4c\chi\omega_1+\gamma)-\gamma\chi(4c\lambda^2+\gamma^2+4c\omega_1^2),\\
k_3&=4c\bigl(\gamma\omega_1+2c\lambda\alpha_3-\chi(4c\lambda^2+\gamma^2)\bigr).
\end{align*}
The factors $\alpha_3$ and $\chi$ are nonzero, the factor $\alpha_1-\chi\omega_1$ corresponds to the degenerate subcase of
Section~\ref{r5:s:sub}, and the factor $4c\alpha_1+\gamma$ enters only the second equation. Thus three possibilities remain:
$K_\chi=0$, $\mathcal F_3=0$ or $\mathcal F_0=0$.

To find out the meaning of each of them, we compute on the same set the multiplier $\mu$, the entry $b_{12}$ and the function
$\Gamma$. After cancellation of $\alpha_1-\chi\omega_1$ we obtain
\[
\mu+2c\lambda\alpha_3=-\frac{2\,K_\chi\,\mathcal F_\mu}{\Omega_4},\qquad
b_{12}=-\frac{2\,\alpha_1\alpha_3\,\mathcal F_3}{\Omega_4},\qquad
\Gamma=\frac{\mathcal F_\Gamma\,\mathcal F_0}{\Omega_4},
\]
where $\mathcal F_\Gamma=2c(\alpha_3-2\chi\lambda)\alpha_1+\alpha_3(\gamma+2c\chi\omega_1)-\gamma\chi\lambda$ and
\[
\mathcal F_\mu=-4c\gamma\,\alpha_1^2+\bigl(4c^2\alpha_3(\alpha_3-2\chi\lambda)+4c\gamma\chi\omega_1-\gamma^2\bigr)\alpha_1-\gamma\chi(2c\lambda\alpha_3-\gamma\omega_1).
\]
Here, as in the expression for $\omega_2^2$, the denominators are equal to $\Omega_4$ up to the factors $\chi$ and
$\alpha_1-\chi\omega_1$; therefore, for $\Omega_4\ne0$ these formulas are legitimate. They immediately show what each of the
three possibilities leads to (cf.~\cite[(15)]{Gash95}). The equality $K_\chi=0$ gives $\mu=-2c\lambda\alpha_3$, i.e., the value
of the multiplier on the subsystem $\Mf_4$; this branch is analyzed in detail in Section~\ref{r5:s:m4}. The equality
$\mathcal F_3=0$ gives $b_{12}=0$, and together with it $b_{11}=b_{22}=0$, i.e., subcase (c1) and the subsystem $\Mf_3$.
Finally, the equality $\mathcal F_0=0$ means $\Gamma=0$, which is incompatible with $\Gamma=1$.

\subsubsection{The branch $K_\chi=0$: explicit parametrization of $\Mf_4$ and its image on $\D_4$}\label{r5:s:m4}
On this branch $\omega_1\ne0$, since for $\omega_1=0$ we have $K_\chi=\chi\gamma\alpha_3\ne0$. Therefore also $K\ne0$: for $K=0$
the equality $K_\chi=\chi K-2\alpha_3\omega_1=0$ would give $\alpha_3\omega_1=0$. Consequently,
\begin{equation}\label{r5:m4k}
\chi=\frac{2\alpha_3\omega_1}{K}=\frac{2\alpha_3\omega_1}{\gamma\alpha_3+2\lambda\omega_1}.
\end{equation}
Substitution of \eqref{r5:m4k} into the solution of the equation $E_{\alpha_1}$ gives
\begin{equation}\label{r5:m4f}
\omega_2^2=\frac{2\alpha_3\omega_1^3-4\lambda\alpha_1\omega_1^2-2\gamma\alpha_1\alpha_3\omega_1+2c\alpha_3^3\omega_1-2\lambda^2\alpha_3\omega_1-\gamma\lambda\alpha_3^2}{2\alpha_3\omega_1},
\end{equation}
and then formulas \eqref{r5:m4e} and \eqref{r5:m4a} give
\[
b_{12}=2(\gamma\omega_1-2c\lambda\alpha_3),\qquad \mu=-2c\lambda\alpha_3,\qquad s=\frac{\gamma\lambda\alpha_3}{2\omega_1}.
\]
For these values the equations $E_{\omega_3}$ and $E_{\alpha_3}$ hold identically. Hence all equations \eqref{r5:lagr} are
satisfied and the points of the branch are indeed critical, the multipliers $s$ and $\mu$ coinciding with the partial integral
$S$ and the value $\mu=-2c\lambda\alpha_3$ from Theorem~\ref{d4:th:crit}.

We now pass to the parameter $s$. From $s=\gamma\lambda\alpha_3/(2\omega_1)$ we find
\[
\omega_1=\frac{\gamma\lambda\alpha_3}{2s},\qquad
\chi=\frac{\lambda\alpha_3}{s+\lambda^2},
\]
and substitution into \eqref{r5:m4f} and \eqref{r5:m4d} gives
\[
\omega_2^2=-\frac{4\gamma s(s+\lambda^2)\alpha_1-4cs^2\alpha_3^2-\gamma^2\lambda^2\alpha_3^2+4s^2(s+\lambda^2)}{4s^2},\qquad
\alpha_2=\chi\omega_2,
\]
\[
\omega_3=\frac{\lambda\bigl(2\gamma s(s+\lambda^2)\alpha_1-4cs^2\alpha_3^2-\gamma^2\lambda^2\alpha_3^2+2s^2(s+\lambda^2)\bigr)}{2s^2(s+\lambda^2)},
\qquad \nu=4c(s+\lambda^2)-\frac{2\gamma^2\lambda^2}{s}.
\]
All denominators are nonzero: $s\ne0$, since $\omega_1\ne0$ and $\gamma\lambda\alpha_3\ne0$, and
$s+\lambda^2=\lambda K/(2\omega_1)\ne0$. Thus the branch $K_\chi=0$ is parametrized by the quantities $(s,\alpha_1,\alpha_3)$
related by the single condition $\Gamma=1$; this is a two-dimensional family, and the signs of $\omega_2$ and
$\alpha_2=\chi\omega_2$ are consistent.

Substituting this parametrization into $\Gamma$, $H$, $F$, we obtain
\[
H-h(s)=\frac{2cs^2+\gamma^2\lambda^2}{2s^2}\,(\Gamma-1),\qquad
F-f(s)=-\frac{\gamma^2\lambda^2(\lambda^2+2s)}{s^2}\,(\Gamma-1),
\]
i.e., exactly identities \eqref{d4:eq:3.4} of Proposition~\ref{d4:prop:HF} with $p=\gamma\lambda/(2s)$. Since $\Gamma=1$ on
$\Pc_0^4$, we have $H=h(s)$, $F=f(s)$, and the image of the branch lies on the curve $\D_4$. This also agrees with the slope of
the curve: from $h'(s)=-1-\gamma^2\lambda^2/s^3$ and $f'(s)=-2(s+\lambda^2)h'(s)$ it follows that $df/dh=-2(s+\lambda^2)$,
as it should be, since $dF+2(s+\lambda^2)\,dH\in\operatorname{span}(dL,d\Gamma)$ on the branch. Thus we have obtained a proof,
independent of Section~\ref{s:podsist}, that the points of the subsystem $\Mf_4$ are critical and are mapped to $\D_4$.

\subsubsection{The degenerate values $\chi=0$ and $\alpha_1=\chi\omega_1$}\label{r5:s:sub}
Let first $\chi=0$, i.e., $\alpha_2=0$ with $\omega_2\ne0$. Then $b_{11}=b_{12}=0$, and the equation $E_{\omega_1}$ reduces to
\[
E_*=2c\lambda\alpha_1\alpha_3+\gamma\alpha_1\omega_1-2c\alpha_3^2\omega_1+\gamma\lambda\alpha_3=0 .
\]
If $2c\lambda\alpha_3+\gamma\omega_1\ne0$, then $\alpha_1$ is found from this equation, and after eliminating $\omega_2^2$ by
means of $b_{11}=0$ and $\omega_3$ by means of $L=0$ we obtain
\[
E_{\omega_3}=-\frac{2\alpha_3(\lambda^2+\omega_1^2)(4cs-\gamma^2)}{2c\lambda\alpha_3+\gamma\omega_1},
\]
so that $4cs=\gamma^2$ and the point lies on $\Mf_3$. If $2c\lambda\alpha_3+\gamma\omega_1=0$, then
$E_{\omega_1}=-2\lambda\alpha_3(4c^2\alpha_3^2+\gamma^2)/\gamma\ne0$, and there are no solutions.

Let now $\alpha_1=\chi\omega_1$, i.e., the denominator in \eqref{r5:m4e} vanishes. In this case the equation $E_{\omega_1}$ is
linear in $\omega_2^2$, and the equation $E_{\alpha_1}$ is linear in $b_{12}$, and
\[
\omega_2^2=\frac{2c\alpha_3\omega_1(\alpha_3-\chi\lambda)-\gamma(\lambda\alpha_3+\chi\omega_1^2)}{\gamma\chi},\qquad
b_{12}=-\frac{2\omega_1\,\mathcal F'_3}{\gamma\chi\,(4c\chi\omega_1+\gamma)}.
\]
After these substitutions $\widetilde E_{\omega_3}\equiv0$, and
\[
\widetilde E_{\alpha_3}=2\,K_\chi\,\alpha_{3}\,\bigl(2 c \chi \omega_{1} + \gamma\bigr)\,\mathcal F'_3,\qquad \mathcal F_s=\gamma\,\alpha_{3}\,\mathcal F'_3,
\]
where $\mathcal F_s$ is the numerator of $4cs-\gamma^2$, and
\[
\mathcal F'_3=-4c\bigl(2c\alpha_3^2-6c\chi\lambda\alpha_3+4c\chi^2\lambda^2+\gamma^2\chi^2\bigr)\omega_1+\gamma\bigl(4c^2\chi\alpha_3^2+4c\lambda\alpha_3-\chi(4c\lambda^2+\gamma^2)\bigr).
\]
The equality $K_\chi=0$ again leads to the subsystem $\Mf_4$. The equality $\mathcal F'_3=0$ gives simultaneously $4cs=\gamma^2$
and $b_{12}=0$, i.e., the subsystem $\Mf_3$. For $2c\chi\omega_1+\gamma=0$ we obtain $\Gamma=0$, which is impossible. There
remains the value $4c\chi\omega_1+\gamma=0$, at which the denominator of $b_{12}$ vanishes. Then the equations $E_{\alpha_1}$
and $E_{\alpha_3}$ hold for $2c\chi^2\alpha_3+\alpha_3-\chi\lambda=0$ and any $b_{12}$, i.e., the multipliers are not uniquely
determined, and by Lemma~\ref{r5:l:uniq} the point is an equilibrium.

\subsubsection{The subcase $\Omega_4=0$}\label{r5:s:w4}
Here $\chi\ne0$, $\alpha_3\ne0$, $\alpha_1\ne\chi\omega_1$, and the coefficient of $\omega_2^2$ in $E_{\alpha_1}$ vanishes, so
the elimination of Section~\ref{r5:s:c2} does not work. We use a different order of elimination: we express $\omega_2^2$ from
$E_{\omega_1}$, where the coefficient of $\omega_2^2$ equals $-2\gamma\chi\ne0$. After this,
\begin{equation*}
\widetilde E_{\alpha_1}=\Omega_4\,b_{12}+2\,\alpha_1\alpha_3\,\mathcal F_3 ,
\end{equation*}
and for $\Omega_4=0$ we obtain $\alpha_1\mathcal F_3=0$. The numerators $\widetilde E_{\omega_3}$, $\widetilde E_{\alpha_3}$ of
the equations $E_{\omega_3}$, $E_{\alpha_3}$ after substitution of $\omega_2^2$ are polynomials of second degree in $b_{12}$.
Recall that $k_3$ is the coefficient of $\alpha_1$ in the polynomial $\mathcal F_3$. We shall need one more consequence of
Lemma~\ref{r5:l:clos}.

\begin{lemma}[finite sets]\label{r5:l:fin}
If in some subcase the set of critical points that are not equilibria is finite, then these points lie in the closure of the
other subcases.
\end{lemma}
\begin{proof}
The trajectory of such a point is a curve, and the points of the trajectory arbitrarily close to the given one do not belong
to the finite set. It remains to apply Lemma~\ref{r5:l:clos}.
\end{proof}

\paragraph{The value $\alpha_1=0$.} In this case $\Omega_4=\gamma\chi K_\chi$; therefore $K_\chi=0$ and $\chi$ is given by
formula \eqref{r5:m4k}. Up to nonzero factors, both remaining equations reduce to $(\mu+2c\lambda\alpha_3)\,\mathcal V=0$, where
\[
\mathcal V=2b_{12}\omega_1^3+4c\gamma\alpha_3^2\omega_1^2+\gamma^3\alpha_3^2+8c\lambda\alpha_3\omega_1^3+2\gamma^2\lambda\alpha_3\omega_1 ,
\]
and $\mu+2c\lambda\alpha_3=b_{12}+4c\lambda\alpha_3-2\gamma\omega_1$. Hence either $\mu=-2c\lambda\alpha_3$, and the point lies on
$\Mf_4$, or $\mathcal V=0$; in the second case substitution of $b_{12}$ from $\mathcal V=0$ gives $\Gamma=0$, which is
impossible.

\paragraph{The equality $\mathcal F_3=0$ for $k_3\ne0$.} For $\alpha_1\ne0$ we have $\mathcal F_3=0$. If $k_3\ne0$, then
$\alpha_1$ is expressed from $\mathcal F_3=0$, and the numerator of $\Omega_4$ after substitution equals $K_\chi\,\Omega_{12}$,
where $\Omega_{12}$ is an irreducible polynomial of second degree in $\omega_1$:
\[
\Omega_{12}=-8c\,\kappa\Bigl(2c\gamma\chi\,\omega_1^2+\bigl(4c^2\alpha_3(\alpha_3-2\chi\lambda)+\gamma^2\bigr)\omega_1-2c\gamma\alpha_3(c\chi\alpha_3+\lambda)\Bigr)
+\gamma^3\bigl(4c\lambda\alpha_3-\chi(4c\lambda^2+\gamma^2)\bigr),
\]
\[
\kappa=c(\alpha_3-2\chi\lambda)^2+\gamma^2\chi^2 .
\]

Let $K_\chi=0$. After substitution of $\chi$ from \eqref{r5:m4k}, the functions $\widetilde E_{\omega_3}$ and
$\widetilde E_{\alpha_3}$ are equal, up to nonzero factors, to the product
\[
b_{12}\,(\mu+2c\lambda\alpha_3)\,\mathcal V_2,\qquad \mathcal V_2=8c\alpha_3\omega_1^2+\gamma^2\alpha_3+2\gamma\lambda\omega_1 .
\]
Note that on this branch $k_3=4c(\gamma\alpha_3-2\lambda\omega_1)(2c\lambda\alpha_3-\gamma\omega_1)/K$, and by assumption this
coefficient is nonzero. The equality $b_{12}=0$ gives $\mathbf B=0$, i.e., subcase (c1) and the subsystem $\Mf_3$, and the
equality $\mu=-2c\lambda\alpha_3$ gives the subsystem $\Mf_4$. Finally, for $\mathcal V_2=0$
\[
\Gamma-1=-\frac{256c^3\omega_1^4+64c^2\gamma^2\omega_1^2+4c\gamma^4+\gamma^4\lambda^2}{4c(8c\omega_1^2+\gamma^2)^2}
\]
does not depend on $b_{12}$. Therefore either $\Gamma\ne1$, or all equations hold for any $b_{12}$, the multipliers are not
unique, and by Lemma~\ref{r5:l:uniq} the point is an equilibrium.

Let now $\Omega_{12}=0$. Division with remainder by $\Omega_{12}$ with respect to $\omega_1$ gives the congruences modulo
$\Omega_{12}$
\[
\widetilde E_{\omega_3}\equiv b_{12}\,(\eta_2b_{12}+\eta_1),\qquad \widetilde E_{\alpha_3}\equiv b_{12}\,(\zeta_2b_{12}+\zeta_1),\qquad \eta_2\zeta_1-\eta_1\zeta_2\equiv0,
\]
\[
\eta_2\,\widetilde\Gamma\equiv g_1\,(\eta_2b_{12}+\eta_1),\qquad \zeta_2\,\widetilde\Gamma\equiv g_1\,(\zeta_2b_{12}+\zeta_1),
\]
where $\widetilde\Gamma=g_1b_{12}+g_0$ is the numerator of the function $\Gamma$, linear in $b_{12}$. Consequently, for
$b_{12}\ne0$ we have $\eta_2\widetilde\Gamma=\zeta_2\widetilde\Gamma=0$. If $\eta_2\ne0$ or $\zeta_2\ne0$, then
$\widetilde\Gamma=0$, which contradicts the condition $\Gamma=1$. If $\eta_2=\zeta_2=0$, then also $\eta_1=\zeta_1=0$; the
computation of the resultants $\operatorname{Res}_{\omega_1}(\Omega_{12},\cdot)$ shows that this is possible only for
$\chi(4c\lambda^2+\gamma^2)=4c\lambda\alpha_3$ or for $\varpi=0$, where
\[
\varpi=4c^2(\alpha_3-2\chi\lambda)^2+\gamma^2(4c\chi^2+1).
\]
In the first case
$\Omega_{12}\propto(2c\lambda\alpha_3-\gamma\omega_1)(4c^2\gamma\alpha_3^2+8c^2\lambda\alpha_3\omega_1+4c\gamma\lambda^2+\gamma^3)$;
the first factor gives $k_3=0$, and on the second $\eta_2=\alpha_3^3\gamma^2(4c^2\alpha_3^2+\gamma^2)^2/\lambda^2\ne0$. In the
second case $\Omega_{12}\equiv\mathrm{const}\cdot k_3^2\pmod{\varpi}$, i.e., again $k_3=0$. Thus, for $\Omega_{12}=0$ only
$b_{12}=0$ remains, i.e., subcase (c1) and the subsystem $\Mf_3$.

\paragraph{The equality $\mathcal F_3=0$ for $k_3=0$.} The condition $k_3=0$ means
$\omega_1=\bigl(\chi(4c\lambda^2+\gamma^2)-2c\lambda\alpha_3\bigr)/\gamma$, and then
\[
\mathcal F_3=\gamma^{-1}\bigl(4c\lambda\alpha_3-\chi(4c\lambda^2+\gamma^2)\bigr)\,\varpi .
\]
If the first factor vanishes, i.e., $\chi=4c\lambda\alpha_3/(4c\lambda^2+\gamma^2)$, then $\omega_1=2c\lambda\alpha_3/\gamma$,
and $\alpha_1$ remains free. In this case
$\Omega_4=2\alpha_1\alpha_3\,\mathcal V_1/\bigl(\gamma(4c\lambda^2+\gamma^2)\bigr)$, where
$\mathcal V_1=2c\gamma(\gamma^2-4c\lambda^2)\alpha_1+16c^3\lambda^2\alpha_3^2+\gamma^4$, and since $\alpha_1\ne0$, we have
$\mathcal V_1=0$. For $\gamma^2=4c\lambda^2$ this is impossible, since then $\mathcal V_1=16c^2\lambda^2(c\alpha_3^2+\lambda^2)>0$.
Otherwise, substitution of $\alpha_1$ from $\mathcal V_1=0$ gives
\[
\widetilde E_{\omega_3}\propto\alpha_3b_{12}^2(4c\lambda^2-\gamma^2)(4c\lambda^2+\gamma^2)\mathcal V_3,\qquad \widetilde E_{\alpha_3}\propto\lambda\alpha_3b_{12}^2\mathcal V_3,\qquad
\mathcal V_3=32c^3\lambda^2\alpha_3^2+4c\gamma^2\lambda^2+\gamma^4 .
\]
The equality $b_{12}=0$ leads to the subsystem $\Mf_3$. The equality $\mathcal V_3=0$ admits at most two values of $\alpha_3$,
for each of which $\omega_1$, $\chi$, $\alpha_1$ are uniquely determined, and $b_{12}$ is found from $\Gamma=1$; the set of such
points is finite, and by Lemma~\ref{r5:l:fin} they need not be considered.

If $\varpi=0$, then $\Omega_4$ (for the indicated $\omega_1$) is a quadratic trinomial in $\alpha_1$ with leading coefficient
$4c\gamma(\alpha_3-2\chi\lambda)$ and discriminant
\[
\operatorname{disc}_{\alpha_1}\Omega_4\equiv-16\,c^2\alpha_3^2(\alpha_3-2\chi\lambda)^2\pmod{\varpi};
\]
here we used the equality $4c\chi^2+1=-4c^2(\alpha_3-2\chi\lambda)^2/\gamma^2$, which holds for $\varpi=0$. Therefore, for
$\alpha_3\ne2\chi\lambda$ there are no real roots $\alpha_1$. For $\alpha_3=2\chi\lambda$ it follows from $\varpi=0$ that
$4c\chi^2+1=0$, $\omega_1=\gamma\chi$, the polynomial $\Omega_4$ vanishes identically, and
\[
\widetilde E_{\omega_3},\ \widetilde E_{\alpha_3}\propto b_{12}\,(\alpha_1-\chi\omega_1)\,(\chi b_{12}-2\gamma^2\chi^2-2\lambda^2).
\]
The equality $b_{12}=0$ again leads to the subsystem $\Mf_3$; otherwise the value $b_{12}=2(\gamma^2\chi^2+\lambda^2)/\chi$ is
fixed, $\alpha_1$ is found from the quadratic equation $\Gamma=1$, the set of points is finite, and Lemma~\ref{r5:l:fin}
applies.

Thus, in the subcase $\Omega_4=0$ every critical point that is not an equilibrium lies on $\Mf_3$ or $\Mf_4$ or in the closure
of the other subcases.

\subsection{Case (a): $\omega_2=\alpha_2=0$}\label{r5:s:a}
In this case the odd equations hold identically, and there remain the four even equations together with $L=0$. From
$E_{\omega_3}$, $L=0$ and $E_{\alpha_1}$ we find (the last division is legitimate for $\alpha_1\ne0$)
\[
\mu=\frac{2\bigl((s+\lambda^2)\omega_3+\lambda\omega_1^2\bigr)}{\alpha_3},\qquad
\omega_3=-\frac{2\alpha_1\omega_1+\lambda\alpha_3}{\alpha_3},
\]
\[
\nu=\frac{2}{\alpha_1}\Bigl(\bigl(2c(s+\lambda^2)+\gamma^2\bigr)\alpha_1-c\alpha_3(\gamma\alpha_3+2\lambda\omega_1)+\gamma(s+\lambda^2-\omega_1^2)-\mu\omega_1\Bigr).
\]
After substitution of $\mu$ and $\nu$ (even before eliminating $\omega_3$), the numerators $\widehat E_{\omega_1}$,
$\widehat E_{\alpha_3}$ of the equations $E_{\omega_1}$, $E_{\alpha_3}$ become linear in $s$:
\begin{align*}
\widehat E_{\omega_1}={}&-2(\alpha_1\omega_3-\alpha_3\omega_1)(s+\lambda^2)-2\alpha_1(c\lambda\alpha_3^2+\gamma\alpha_3\omega_1+\lambda\omega_1^2)\\
&+2\alpha_3\bigl(c\alpha_3^2\omega_1-\gamma\lambda\alpha_3+\omega_1^3+\lambda\omega_1(\omega_3-\lambda)\bigr),\\
\widehat E_{\alpha_3}={}&-2\bigl(2c\alpha_1\alpha_3^2+\alpha_1\omega_3(\omega_3+\lambda)+\gamma\alpha_3^2-2\alpha_3\omega_1\omega_3\bigr)s
-4c\alpha_3(\gamma\alpha_3+\lambda\omega_1)\,\alpha_1^2\\
&+2\bigl(2c\alpha_3^2(c\alpha_3^2-\lambda^2+\omega_1^2)-\gamma\alpha_3(\gamma\alpha_3+2\lambda\omega_1)-\lambda(\omega_3+\lambda)(\lambda\omega_3+\omega_1^2)\bigr)\alpha_1\\
&+2\alpha_3\bigl(c\alpha_3^2(\gamma\alpha_3+2\lambda\omega_1)+\gamma\alpha_3(\omega_1^2-\lambda^2)+2\lambda\omega_1(\omega_1^2+\lambda\omega_3)\bigr).
\end{align*}
The system is consistent with respect to $s$ if and only if the resultant of these polynomials vanishes. After substitution of
$\omega_3$ it equals
\[
\begin{gathered}
\operatorname{Res}_s\bigl(\widehat E_{\omega_1},\widehat E_{\alpha_3}\bigr)=4\alpha_3\,(\alpha_1^2+\alpha_3^2)\,\widetilde\Phi\,\mathcal N_0,\\
\mathcal N_0=2\alpha_3\omega_1(\omega_1^2+c\alpha_3^2-\lambda^2)-2\alpha_1\omega_1(2\lambda\omega_1+\gamma\alpha_3)-\gamma\lambda\alpha_3^2 ,
\end{gathered}
\]
where $\widetilde\Phi$ is the function from Section~\ref{r5:s:b}. The factor $\alpha_1^2+\alpha_3^2$ here equals $\Gamma=1$. If
$\widetilde\Phi=0$, then also $\Phi=\widetilde\Phi/\alpha_3=0$ (for the chosen $\omega_3$), so that the point belongs to the
subsystem $\Mf_2$. The polynomial $\mathcal N_0$ is the numerator of formula \eqref{r5:m4f}:
$\mathcal N_0=2\alpha_3\omega_1\,\omega_2^2\big|_{\Mf_4}$. Therefore, for $\mathcal N_0=0$ the common root of the equations in
$s$ equals $s=\gamma\lambda\alpha_3/(2\omega_1)$, as on $\Mf_4$, and the point lies on the boundary of the subsystem $\Mf_4$
where $\omega_2=0$; its image lies on $\D_4$.

It remains to consider the value $\alpha_1=0$, at which the formula for $\nu$ loses its meaning. If $\alpha_1=\alpha_2=0$ on a
time interval, then $\alpha_3=\pm1$, and $\dot\alpha_2=\alpha_3\omega_1-\alpha_1\omega_3=0$ implies $\omega_1=0$. But then
$\dot\omega_2=(\gamma+2c\alpha_1)\alpha_3/2=\pm\gamma/2\ne0$, which contradicts the condition $\omega_2\equiv0$. Hence such
points occur on a trajectory only at isolated moments of time, and by Lemma~\ref{r5:l:clos} they need not be considered.

\subsection{The subsystems in Kovalevskaya variables and their images}\label{r5:s:subkov}
The inclusions $\Mf_2,\Mf_3,\Mf_4\subset\mathcal C_0$ and the location of the images of the subsystems on the curves $\D_2$,
$\D_3$, $\D_4$ were established in Section~\ref{s:podsist}. In Sections~\ref{r5:s:b}--\ref{r5:s:a} the same facts were
obtained anew as a consequence of system \eqref{r5:lagr}. Here we give one more proof, in terms of symmetric functions of the
Kovalevskaya variables. Thus, for the subsystem $\Mf_4$ there are three independent proofs: Proposition~\ref{d4:prop:HF}
together with Theorem~\ref{d4:th:crit}, Section~\ref{r5:s:m4} and Section~\ref{r5:s:m4kov}; for the subsystems $\Mf_2$ and
$\Mf_3$ there are two proofs each, in Sections~\ref{r5:s:b}, \ref{r5:s:c1} and in Sections~\ref{r5:s:m2kov}, \ref{r5:s:m3kov}.

\subsubsection{Reduction to symmetric functions}
Functions invariant under the permutation $w_1\leftrightarrow w_2$, $x_1\leftrightarrow x_2$ are expressed in terms of
\[
u_1=w_1+w_2,\qquad u_2=w_1w_2,\qquad v_1=x_1+x_2,\qquad v_2=x_1x_2,\qquad m=w_1x_2+w_2x_1,
\]
and $w_1x_1+w_2x_2=u_1v_1-m$. In particular,
\[
\xi_1\xi_2=u_2^2-\gamma(u_1m-u_2v_1)+cz^2(u_1^2-2u_2)+\gamma^2v_2-\gamma cz^2v_1+c^2z^4,
\]
\[
H=u_2+\tfrac12w_3^2+\tfrac\gamma2v_1+\tfrac c2(v_1^2-2v_2),\qquad
F=\xi_1\xi_2+2\lambda(w_3-\lambda)u_2-2\lambda z\bigl(\gamma u_1+c(u_1v_1-m)\bigr),
\]
\[
L=\tfrac12m+\tfrac12(w_3+\lambda)z,\qquad \Gamma=v_2+z^2,
\]
\[
\tfrac12(E_{w_1}+E_{w_2})=u_1u_2-\gamma m+cz^2u_1+(s+\lambda w_3)u_1-\tfrac\mu2v_1-2\gamma\lambda z-c\lambda zv_1 .
\]
On $\Pc_0^4$ we have $v_2=1-z^2$ and $m=-(w_3+\lambda)z$.

\subsubsection{The subsystem $\Mf_1$}
Here $z=0$ and $w_1=w_2=0$; therefore $F=\xi_1\xi_2=\gamma^2x_1x_2=\gamma^2\Gamma=\gamma^2$, and the image lies on $\D_1$.

\subsubsection{The subsystem $\Mf_2$: $w_1=w_2=w\in\mathbb R$}\label{r5:s:m2kov}
According to Section~\ref{r5:s:b}, here $\mu=2c\lambda z-\gamma u_1$, $\nu=2\gamma^2-4c(s+\lambda^2)$ and
$s=-w^2-\lambda^2-cz^2$ (the branch $\Omega_2=0$). The equation $E_{w_3}$ gives
\[
w_3=\frac{\lambda w^2+\gamma wz-c\lambda z^2}{w^2+cz^2},
\]
and the function $\widetilde\Phi$ is written in the form $\widetilde\Phi=v_1(w^2+cz^2)+\gamma z^2+2\lambda wz$ (here
$v_1=2\alpha_1$). Then
\[
L=\frac{w\,\widetilde\Phi}{2(w^2+cz^2)},\qquad z(cv_1+\gamma)-w(w_3-\lambda)=\frac{cz\,\widetilde\Phi}{w^2+cz^2},
\]
i.e., for $w\ne0$ on the level $L=0$ relation \eqref{rcd:8.12} holds. Substituting
$v_1=-(\gamma z^2+2\lambda wz)/(w^2+cz^2)$, $u_1=2w$, $u_2=w^2$, $m=wv_1$ and $v_2=1-z^2$ into $H$ and $F$, we obtain
identically
\[
F=\gamma^2+\Bigl(H+c-\frac{\lambda^2}2\Bigr)^2 ,
\]
i.e., the image lies on $\D_2$.

\subsubsection{The subsystem $\Mf_3$: $\mathbf B=0$, $4cs=\gamma^2$}\label{r5:s:m3kov}
On the level $\Gamma=1$ relations \eqref{rcd:8.13} in the Kovalevskaya variables take the form
\[
Z_1=4c\bigl(u_2+\lambda w_3+\tfrac\gamma2v_1\bigr)-4c^2z^2+\gamma^2=-2c\,b_{11}-4cs+\gamma^2,\qquad
Z_2=2czu_1+\gamma(w_3+\lambda)-2\lambda(cv_1+\gamma),
\]
therefore, for $4cs=\gamma^2$ the condition $b_{11}=0$ is equivalent to $Z_1=0$. The multipliers here are $s=\gamma^2/(4c)$,
$\mu=2c\lambda z-\gamma u_1$, $\nu=2\gamma^2-4c(s+\lambda^2)$. The equations $b_{11}=0$, $E_{w_3}=0$ and $L=0$ are solved for
$w_3$, $m$, $u_2$:
\[
w_3=\frac{2c\lambda v_1-2czu_1+\gamma\lambda}{\gamma},\qquad m=\frac{2z\bigl(czu_1-c\lambda v_1-\gamma\lambda\bigr)}{\gamma},
\]
\[
u_2=\frac{-2c(4c\lambda^2+\gamma^2)v_1+4c^2\gamma z^2+8c^2\lambda u_1z-4c\gamma\lambda^2-\gamma^3}{4c\gamma},
\]
and after this the equation $E_{w_1}+E_{w_2}=0$ holds identically. The formula for $w_3$ is exactly $Z_2=0$. Substitution
into $H$ and $F$ (with $v_2=1-z^2$) gives identically $F=f_{\D_3}(H)$, i.e., the image lies on the line $\D_3$.

\subsubsection{The subsystem $\Mf_4$: relations of Kovalevskaya type}\label{r5:s:m4kov}
The parametrization of Section~\ref{r5:s:m4} (the formulas $\omega_1=\gamma\lambda\alpha_3/(2s)$,
$\alpha_2/\omega_2=\lambda\alpha_3/(s+\lambda^2)$, the expression for $\omega_2^2$ and the equation $E_{w_3}$ with
$\mu=-2c\lambda z$) implies the four relations
\begin{gather}
s\,(w_1+w_2)=\gamma\lambda z,\label{r5:k1}\\
(s+\lambda^2)(x_1-x_2)=\lambda z\,(w_1-w_2),\label{r5:k2}\\
s\,(\xi_1+\xi_2)-\gamma\lambda^2(x_1+x_2)=2s(s+\lambda^2),\label{r5:k3}\\
(s+\lambda^2)\,w_3+\lambda(w_1w_2+cz^2)=0,\label{r5:k4}
\end{gather}
and the multipliers are $\mu=-2c\lambda z$, $\nu=4c(s+\lambda^2)-2\gamma^2\lambda^2/s$. Relation \eqref{r5:k3} is an analog of
\cite[(15)]{Gash95}: $\operatorname{Re}\bigl(s\xi_1-\gamma\lambda^2x_1\bigr)=s(s+\lambda^2)$.

Let us show that these relations by themselves determine the image of the subsystem. According to \eqref{r5:k1} and
\eqref{r5:k4}, we set $u_1=\gamma\lambda z/s$ and $w_3=-\lambda(u_2+cz^2)/(s+\lambda^2)$. From \eqref{r5:k2} it follows that
$(w_1-w_2)(x_1-x_2)=\lambda z(u_1^2-4u_2)/(s+\lambda^2)$; therefore
$m=\tfrac12\bigl(u_1v_1-\lambda z(u_1^2-4u_2)/(s+\lambda^2)\bigr)$. Since $\xi_1+\xi_2=u_1^2-2u_2-\gamma v_1+2cz^2$, relation
\eqref{r5:k3} gives
\[
u_2=\frac{\bigl(2cs^2+\gamma^2\lambda^2\bigr)z^2-2s^2(s+\lambda^2)-\gamma s(s+\lambda^2)v_1}{2s^2},
\]
and for these values $L=0$ holds identically, i.e., the relation $L=0$ follows from \eqref{r5:k1}--\eqref{r5:k4}. One relation
remains, namely the square of equality \eqref{r5:k2} taking into account $\Gamma=1$, i.e., $v_2=1-z^2$:
\[
\mathcal V_\Gamma\equiv(x_1-x_2)^2-\frac{\lambda^2z^2(w_1-w_2)^2}{(s+\lambda^2)^2}
=v_1^2-4(1-z^2)-\frac{\lambda^2z^2(u_1^2-4u_2)}{(s+\lambda^2)^2}=0 ,
\]
where, after substitution,
\[
s^2(s+\lambda^2)^2\,\mathcal V_\Gamma=s^2(s+\lambda^2)^2v_1^2-2\gamma\lambda^2s(s+\lambda^2)z^2v_1+\lambda^2(4cs^2+\gamma^2\lambda^2)z^4+4s^3(s+\lambda^2)z^2-4s^2(s+\lambda^2)^2 .
\]
Substitution into $H$ and $F$ gives the identities
\[
H-h(s)=\frac{4cs^2+\gamma^2\lambda^2}{8s^2}\,\mathcal V_\Gamma,\qquad F-f(s)=-\frac{\gamma^2(s+\lambda^2)^2}{4s^2}\,\mathcal V_\Gamma .
\]
Since $\mathcal V_\Gamma=0$, we obtain $H=h(s)$, $F=f(s)$, i.e., the image of $\Mf_4$ lies on $\D_4$. The factors in these
identities differ from the factors in \eqref{d4:eq:3.4}, since here the condition $\Gamma=1$ has already been used in the
equality $v_2=1-z^2$.

\subsection{The main theorem}\label{r5:s:cor}
Let us combine Theorem~\ref{r5:t:main} with the results of Sections~\ref{s:rank0} and~\ref{s:podsist}. Recall that the
critical set $\mathcal C_0=\mathcal C_0^0\cup\mathcal C_0^1$ of the momentum map on $\Pc_0^4$ is stratified by rank
(Section~\ref{s:intro}). Denote by $\Mf_0$ the set of equilibria on $\Pc_0^4$.

\begin{theorem}[main theorem]\label{r5:t:bif}
Let the center of mass lie on a principal axis of the quadratic potential and let $\gamma\lambda c\ne0$. Then
\begin{enumerate}
\item the critical set of the momentum map $J_0=H\times F\colon\Pc_0^4\to\mathbb R^2$ is the union
\[
\mathcal C_0=\Mf_0\cup\Mf_1\cup\Mf_2\cup\Mf_3\cup\Mf_4 ,
\]
where $\Mf_0=\mathcal C_0^0$, i.e., the equilibria coincide with the rank-$0$ points, and
$\mathcal C_0^1=(\Mf_1\cup\Mf_2\cup\Mf_3\cup\Mf_4)\setminus\Mf_0$;
\item the bifurcation set is the union of the images of the critical subsystems and of the equilibria,
\[
\Sigma_0=J_0(\Mf_0)\cup J_0(\Mf_1)\cup J_0(\Mf_2)\cup J_0(\Mf_3)\cup J_0(\Mf_4)\subset\D_1\cup\D_2\cup\D_3\cup\D_4 ,
\]
where $J_0(\Mf_k)\subset\D_k$, and the images of the equilibria are intersection points of the curves $\D_k$.
\end{enumerate}
\end{theorem}
\begin{proof}
The inclusion $\mathcal C_0\subset\Mf_0\cup\Mf_1\cup\dots\cup\Mf_4$ and the inclusions $J_0(\Mf_k)\subset\D_k$ constitute the
content of Theorem~\ref{r5:t:main}. Conversely, the equilibria are rank-$0$ critical points (Proposition~\ref{s:rank0:prop}),
and all points of the subsystems $\Mf_1$--$\Mf_4$ are critical: for $\Mf_1$, $\Mf_2$, $\Mf_3$ this was shown in
Sections~\ref{s:M1} and~\ref{s:M23:inv}, and for $\Mf_4$ in Theorem~\ref{d4:th:crit}. Finally, by Theorem~\ref{v3:t:eq} and
Proposition~\ref{s:rank0:prop}, the images of the equilibria are intersection points of the curves $\D_k$.
\end{proof}

The curves $\D_k$ are written out explicitly in Section~\ref{s:diskr}, the subsystems $\Mf_k$ are defined by invariant
relations and integrated in Section~\ref{s:podsist}, and the equilibria are found in Section~\ref{s:rank0}. Thus the bifurcation
set and the bifurcation diagram are described completely.

\section{Conclusion}\label{s:zakl}

For the integrable Kovalevskaya--Chaplygin--Yehia gyrostat with the center of mass on a principal axis of the quadratic
potential ($c_1=\gamma$, $c_2=c_4=0$, $c_3=c$, $\lambda\ne0$) at zero area constant, we have obtained a complete description of
the bifurcation set of the momentum map $J_0=H\times F\colon \Pc_0^4\to\mathbb R^2$. The main results are as follows.

\begin{enumerate}
\item The polynomial $R(s)$ of degree five from~\cite{RCD} factors into a product of a quadratic and a cubic
factor~\eqref{rcd:8.4}, and the discriminant set consists of four curves: the straight lines $\D_1$, $\D_3$ (common roots of
the factors), the parabola $\D_2$ (multiple roots of the quadratic factor) and the parametric curve $\D_4$ (multiple roots of
the cubic factor), formulas \eqref{rcd:8.5}--\eqref{rcd:8.7}. By virtue of the symmetry $\gamma\mapsto-\gamma$
(Remark~\ref{v9:r:gamma}), one may assume that $\gamma>0$.

\item Each curve $\D_k$ corresponds to a critical subsystem $\Mf_k$ defined by invariant relations, and on each of them the
motion is reduced to elliptic quadratures: $\Mf_1$ consists of pendulum motions~\eqref{rcd:8.11}; $\Mf_2$ is a generalization
of Appelrot class~IV and of the solution of P.\,V.~Kharlamov~\cite{Kh71} to the case of a quadratic potential,
quadrature~\eqref{rcd:8.17}; $\Mf_3$ is the subsystem of the line $\D_3$ with quadrature~\eqref{rcd:8.21}; $\Mf_4$ is a
generalization of the solution of E.\,I.~Kharlamova and P.\,V.~Kharlamov~\cite{KhKh69}, with which it coincides for $c=0$ on
the zero level of the area constant (Remark~\ref{d4:rem:KhKh}). For $\Mf_4$ the invariant relations $\Psi_1=\Psi_2=0$ are
constructed by P.\,V.~Kharlamov's method (Theorem~\ref{d4:th:inv}); the function $S=\gamma\lambda\alpha_3/(2\omega_1)$ is a
partial integral on $\Mf_4$, and its value $s$ is the parameter of the curve $\D_4$. It is proved that all points of $\Mf_4$
are critical, with explicit Lagrange multipliers (Theorem~\ref{d4:th:crit}), and that the rank of the momentum map on
$\Mf_4(s)$ equals one everywhere except at the points lying over finitely many values of $s$
(Proposition~\ref{d4:prop:rank}); all phase variables on $\Mf_4$ are expressed explicitly in terms of $s$ and the auxiliary
variable~$q$, formulas \eqref{d4:eq:4.11}--\eqref{d4:eq:4.13}. For the exceptional value $c=c_*=-\gamma^2/(4\lambda^2)$, the
set $\mathcal K\subset\{\Psi_1=\Psi_2=0\}$ separated by the condition $K\ne0$ lies in $\Mf_2$. In passing, a misprint in the
formula for $\alpha_1$ on $\Mf_3$ in~\cite[(8.19)]{RCD} has been corrected.

\item The exhaustion theorem (Theorem~\ref{r5:t:main}) is proved: for $\gamma\lambda c\ne0$ every critical point of the map
$J_0$ other than an equilibrium belongs to $\Mf_1\cup\Mf_2\cup\Mf_3\cup\Mf_4$, and $J_0(\Mf_k)\subset\D_k$. The proof is carried
out in Kovalevskaya-type variables following the scheme of~\cite{Gash95}; all cases, including the degenerate subcase
$\Omega_4=0$, are analyzed by substitutions, factorizations, division with remainder and resultants. The subsystems
themselves are also obtained in the Kovalevskaya variables (Section~\ref{r5:s:subkov}); for $\Mf_4$ these are the four
relations \eqref{r5:k1}--\eqref{r5:k4}, one of which, $\operatorname{Re}(s\xi_1-\gamma\lambda^2x_1)=s(s+\lambda^2)$, is an
analog of relation~\cite[(15)]{Gash95} for the Kovalevskaya--Yehia case. For $\Mf_4$ three independent proofs of criticality
and of the inclusion $J_0(\Mf_4)\subset\D_4$ are obtained, and for $\Mf_2$ and $\Mf_3$ two proofs each.

\item The main theorem (Theorem~\ref{r5:t:bif}): the critical set is the union
$\mathcal C_0=\Mf_0\cup\Mf_1\cup\Mf_2\cup\Mf_3\cup\Mf_4$, where $\Mf_0=\mathcal C_0^0$ is the set of equilibria, and the
bifurcation diagram $\Sigma_0$ is the union of the images $J_0(\Mf_0)$, $J_0(\Mf_1)$, \dots, $J_0(\Mf_4)$; the equilibria are
found explicitly, coincide with the rank-0 points and are mapped to intersection points of the curves, so that
$\Sigma_0\subset\D_1\cup\D_2\cup\D_3\cup\D_4$. Thus the bifurcation set and the bifurcation diagram are described completely,
and an affirmative answer is given to the question posed in~\cite{RCD}: the critical subsystems found there exhaust the
critical set.
\end{enumerate}

The description of the bifurcation set obtained here is the first stage of the topological analysis of the problem according
to the program implemented in the construction of the topological atlas of the integrable Kovalevskaya--Yehia
case~\cite{KhRKh16}. The natural next steps are: the classification of rank-0 points (characteristic exponents, types,
degenerate points); the description of the types of rank-1 critical points on each subsystem; the identification of the
segments of the curves $\D_k$ actually filled by the images of the subsystems, and of the rearrangements of the bifurcation
diagrams as the parameters $c$, $\lambda$ vary, including the exceptional value $c=c_*=-\gamma^2/(4\lambda^2)$, at which the
condition $K\ne0$ in the definition of $\Mf_4$ degenerates and the set $\mathcal K\subset\Mf_2$ appears; the construction of
Smale diagrams and isoenergy manifolds; the computation of the Fomenko--Zieschang invariants, in particular, of the marks on
the loop molecules~\cite{BF99,Top96,BRF00,Mor07,Slav14}. The analytical study of these questions will be the subject of
the continuation of the present paper. The explicit formulas obtained in the present paper (the invariant relations of the
subsystems, the parametrizations of the curves $\D_k$, the explicit expressions of the phase variables on the subsystems and
the Lagrange multipliers) lay the groundwork for constructing the topological atlas of the integrable
Kovalevskaya--Chaplygin--Yehia case. In particular, the explicit analytical formulas make it possible to develop an
interactive program for such an atlas that displays the bifurcation diagrams and all marked Fomenko--Zieschang molecules.

In the second part, the case of the center of mass off the axes of the quadratic potential ($c_2\ne0$) will be considered.
Here one naturally expects that the singularities which have increased complexity for $c_2=0$ split under perturbation; the
corresponding mechanism is described by the theory of integrable perturbations of saddle singularities~\cite{OT18}.

Finally, the question of a real algebraic separation of variables for the gyrostat under consideration remains open. Such a
separation would make it possible to express the phase variables in terms of radicals of the separated variables and to apply
M.\,P.~Kharlamov's method of Boolean functions to the study of the phase topology. Note that the case $\gamma=\delta=0$
(a purely quadratic potential), excluded in the present paper, leads to the Kirchhoff equations with an additional integral of
fourth degree, whose topology was studied in~\cite{OR01,Ryab99}.

\appendix
\section{The coefficients $\mathbf c^{(2)}$, $\mathbf c^{(3)}$ and $r_j$}\label{d4:app:c}
The coefficients are obtained by recurrence \eqref{d4:eq:2.8zh} from $\mathbf c^{(1)}$ (the first row of $\mathbb M$);
$p$ is a parameter, $K_p=\gamma+2\lambda p$.

\subsection*{$\mathbf c^{(2)}$}
{\small
\begin{align*}
c_{21}&=\frac{1}{2 \alpha_{3}^{2} p}\Bigl[- 2 \alpha_{1}^{2} \alpha_{3}^{2} c p- 2 \alpha_{1} \alpha_{2} \omega_{1} \omega_{2} p- 2 \alpha_{2}^{2} \alpha_{3}^{2} p^{3}- 4 \alpha_{1}^{2} \alpha_{3}^{2} p^{3}- 4 \alpha_{2}^{2} \alpha_{3}^{2} c p- \alpha_{1} \alpha_{3} \lambda \omega_{1} p\\
&\quad +2 \alpha_{1}^{2} \gamma \lambda+2 \alpha_{3}^{2} \omega_{2}^{2} p+2 \alpha_{3}^{3} \omega_{1} p^{2}+4 \alpha_{1}^{2} \lambda^{2} p+4 \alpha_{1}^{2} \omega_{2}^{2} p+4 \alpha_{1}^{3} \gamma p+4 \alpha_{1} \alpha_{2} \alpha_{3} \omega_{2} p^{2}+8 \alpha_{1}^{3} \lambda p^{2}\\
&\quad +\alpha_{1} \alpha_{3}^{2} \gamma p+\alpha_{1} \alpha_{3} \omega_{1} \omega_{3} p+\alpha_{3}^{2} \gamma \lambda+\alpha_{3}^{2} \lambda^{2} p+\alpha_{3}^{2} \lambda \omega_{3} p\Bigr]
\end{align*}
\begin{align*}
c_{22}&=\frac{1}{2 \alpha_{3}^{2} p}\Bigl[- 2 \alpha_{1} \alpha_{2} \alpha_{3} p^{2}- 2 \alpha_{3}^{2} \omega_{2} p- \alpha_{2} \alpha_{3} \lambda p+2 \alpha_{1} \alpha_{2} \omega_{1} p+\alpha_{2} \lambda \omega_{1}\Bigr]
\end{align*}
\begin{align*}
c_{23}&=\frac{1}{2 \alpha_{3}^{2} p}\Bigl[- \alpha_{2}^{2} \omega_{1}- \alpha_{3}^{2} \omega_{1}+2 \alpha_{1}^{2} \alpha_{3} p+2 \alpha_{1} \alpha_{2} \omega_{2}+\alpha_{1} \alpha_{3} \lambda+\alpha_{1} \alpha_{3} \omega_{3}+\alpha_{2}^{2} \alpha_{3} p\Bigr]
\end{align*}
\begin{align*}
c_{24}&=\frac{1}{2 \alpha_{3}^{2} p}\Bigl[- 2 \alpha_{1} \gamma \lambda- 2 \alpha_{2} \alpha_{3} \omega_{2} p^{2}- 4 \alpha_{1}^{2} \gamma p- 4 \alpha_{1} \lambda^{2} p- 4 \alpha_{1} \omega_{2}^{2} p- 8 \alpha_{1}^{2} \lambda p^{2}- \alpha_{3} \omega_{1} \omega_{3} p+2 \alpha_{1} \alpha_{3}^{2} c p\\
&\quad +2 \alpha_{2} \omega_{1} \omega_{2} p+2 \alpha_{3}^{2} \lambda p^{2}+4 \alpha_{1} \alpha_{3}^{2} p^{3}+\alpha_{3}^{2} \gamma p+\alpha_{3} \lambda \omega_{1} p\Bigr]
\end{align*}
}
\subsection*{$\mathbf c^{(3)}$}
{\footnotesize
\begin{align*}
c_{31}&=\frac{1}{4 \alpha_{3}^{3} p}\Bigl[- 10 \alpha_{1} \alpha_{3}^{2} \gamma \lambda \omega_{2}- 12 \alpha_{1}^{2} \alpha_{2} \alpha_{3}^{2} c \omega_{1} p- 12 \alpha_{1}^{3} \gamma \lambda \omega_{2}- 12 \alpha_{2} \alpha_{3}^{3} \omega_{2}^{2} p^{2}- 12 \alpha_{2} \alpha_{3}^{4} \omega_{1} p^{3}- 13 \alpha_{1} \alpha_{3}^{2} \lambda^{2} \omega_{2} p\\
&\quad - 2 \alpha_{1} \alpha_{2} \alpha_{3}^{3} c \lambda p- 2 \alpha_{2} \alpha_{3}^{3} \gamma \lambda p- 2 \alpha_{3}^{3} \omega_{1} \omega_{2} \omega_{3} p- 2 \alpha_{3}^{4} \gamma \omega_{2} p- 2 \alpha_{3}^{4} \omega_{2} \omega_{3} p^{2}- 20 \alpha_{1} \alpha_{3}^{2} \omega_{2}^{3} p\\
&\quad - 24 \alpha_{1}^{2} \alpha_{2} \alpha_{3} \omega_{2}^{2} p^{2}- 24 \alpha_{1}^{2} \alpha_{3}^{2} \omega_{2} \omega_{3} p^{2}- 24 \alpha_{1}^{3} \lambda^{2} \omega_{2} p- 24 \alpha_{1}^{3} \omega_{2}^{3} p- 24 \alpha_{1}^{4} \gamma \omega_{2} p- 24 \alpha_{2} \alpha_{3}^{4} c \omega_{1} p\\
&\quad - 26 \alpha_{1}^{2} \alpha_{3}^{2} \gamma \omega_{2} p- 3 \alpha_{1} \alpha_{3}^{2} \omega_{2} \omega_{3}^{2} p- 4 \alpha_{1} \alpha_{2} \alpha_{3}^{3} \omega_{3} p^{3}- 4 \alpha_{1} \alpha_{2} \alpha_{3} \lambda \omega_{1}^{2} p- 4 \alpha_{1} \alpha_{3}^{2} \lambda \omega_{2} \omega_{3} p\\
&\quad - 4 \alpha_{1} \alpha_{3}^{2} \omega_{1}^{2} \omega_{2} p- 4 \alpha_{2} \alpha_{3}^{3} \omega_{1}^{2} p^{2}- 48 \alpha_{1}^{4} \lambda \omega_{2} p^{2}- 6 \alpha_{3}^{4} \lambda \omega_{2} p^{2}- 64 \alpha_{1}^{2} \alpha_{3}^{2} \lambda \omega_{2} p^{2}- 8 \alpha_{1}^{2} \alpha_{2} \alpha_{3}^{2} \omega_{1} p^{3}\\
&\quad - 8 \alpha_{1}^{2} \alpha_{3} \omega_{1} \omega_{2} \omega_{3} p- 8 \alpha_{1}^{3} \alpha_{3}^{2} \omega_{2} p^{3}- 8 \alpha_{1} \alpha_{2}^{2} \omega_{1}^{2} \omega_{2} p- 8 \alpha_{2}^{3} \alpha_{3}^{2} c \omega_{1} p- 8 \alpha_{2}^{3} \alpha_{3}^{2} \omega_{1} p^{3}+10 \alpha_{1} \alpha_{2} \alpha_{3} \lambda \omega_{2}^{2} p\\
&\quad +12 \alpha_{1}^{2} \alpha_{2} \gamma \lambda \omega_{1}+12 \alpha_{1}^{2} \alpha_{3} \lambda \omega_{1} \omega_{2} p+12 \alpha_{1} \alpha_{2}^{2} \alpha_{3}^{2} \omega_{2} p^{3}+16 \alpha_{1}^{2} \alpha_{2} \alpha_{3}^{3} p^{4}+16 \alpha_{1} \alpha_{2} \alpha_{3} \lambda^{2} \omega_{3} p\\
&\quad +16 \alpha_{1} \alpha_{3}^{3} \omega_{1} \omega_{2} p^{2}+16 \alpha_{1} \alpha_{3}^{4} c \omega_{2} p+18 \alpha_{1} \alpha_{2} \alpha_{3}^{3} c \omega_{3} p+2 \alpha_{1} \alpha_{2} \alpha_{3}^{2} \lambda \omega_{1} p^{2}+2 \alpha_{1} \alpha_{2} \alpha_{3}^{2} \omega_{1} \omega_{3} p^{2}\\
&\quad +2 \alpha_{1} \alpha_{2} \alpha_{3}^{3} \gamma p^{2}+2 \alpha_{2} \alpha_{3}^{2} \gamma \lambda \omega_{1}+2 \alpha_{2} \alpha_{3}^{2} \lambda^{2} \omega_{1} p+2 \alpha_{2} \alpha_{3}^{2} \omega_{1} \omega_{3}^{2} p+2 \alpha_{2} \alpha_{3}^{3} \gamma \omega_{3} p+2 \alpha_{3}^{3} \lambda \omega_{1} \omega_{2} p\\
&\quad +20 \alpha_{1}^{2} \alpha_{2} \alpha_{3}^{3} c p^{2}+20 \alpha_{1}^{3} \alpha_{3}^{2} c \omega_{2} p+20 \alpha_{1} \alpha_{2}^{2} \alpha_{3}^{2} c \omega_{2} p+20 \alpha_{1} \alpha_{2}^{2} \alpha_{3} \omega_{1} \omega_{2} p^{2}+24 \alpha_{1}^{2} \alpha_{2} \alpha_{3} \gamma \omega_{3} p\\
&\quad +24 \alpha_{1}^{2} \alpha_{2} \lambda^{2} \omega_{1} p+24 \alpha_{1}^{3} \alpha_{2} \gamma \omega_{1} p+24 \alpha_{1} \alpha_{3}^{4} \omega_{2} p^{3}+28 \alpha_{1}^{2} \alpha_{2} \omega_{1} \omega_{2}^{2} p+4 \alpha_{1} \alpha_{2} \alpha_{3} \omega_{1}^{2} \omega_{3} p+4 \alpha_{2}^{2} \alpha_{3}^{2} \omega_{2} \omega_{3} p^{2}\\
&\quad +4 \alpha_{2}^{3} \alpha_{3}^{3} p^{4}+4 \alpha_{2} \alpha_{3}^{2} \omega_{1} \omega_{2}^{2} p+4 \alpha_{2} \alpha_{3}^{5} c p^{2}+48 \alpha_{1}^{2} \alpha_{2} \alpha_{3} \lambda \omega_{3} p^{2}+48 \alpha_{1}^{3} \alpha_{2} \lambda \omega_{1} p^{2}+6 \alpha_{1} \alpha_{2} \alpha_{3} \omega_{2}^{2} \omega_{3} p\\
&\quad +8 \alpha_{1} \alpha_{2} \alpha_{3}^{3} \lambda p^{3}+8 \alpha_{1} \alpha_{2} \alpha_{3} \gamma \lambda \omega_{3}\Bigr]
\end{align*}
\begin{align*}
c_{32}&=\frac{1}{4 \alpha_{3}^{3} p^{2}}\Bigl[- 12 \alpha_{1} \alpha_{2}^{2} \alpha_{3} \omega_{1} p^{3}- 2 \alpha_{1}^{2} \alpha_{3}^{2} c \lambda p- 2 \alpha_{1}^{2} \alpha_{3} \lambda \omega_{1} p^{2}- 2 \alpha_{1}^{2} \alpha_{3} \omega_{1} \omega_{3} p^{2}- 2 \alpha_{1} \alpha_{2} \lambda \omega_{1} \omega_{2} p\\
&\quad - 2 \alpha_{2}^{2} \alpha_{3}^{2} c \lambda p- 2 \alpha_{3}^{3} \omega_{1} \omega_{3} p^{2}- 2 \alpha_{3}^{4} \gamma p^{2}- 4 \alpha_{1}^{2} \alpha_{2} \omega_{1} \omega_{2} p^{2}- 4 \alpha_{1}^{3} \alpha_{3}^{2} c p^{2}- 4 \alpha_{1} \alpha_{2}^{2} \alpha_{3}^{2} c p^{2}- 4 \alpha_{1} \alpha_{3}^{2} \omega_{2}^{2} p^{2}\\
&\quad - 4 \alpha_{1} \alpha_{3}^{4} c p^{2}- 4 \alpha_{2} \alpha_{3}^{2} \omega_{1} \omega_{2} p^{2}- 6 \alpha_{2}^{2} \alpha_{3} \lambda \omega_{1} p^{2}- 6 \alpha_{3}^{3} \lambda \omega_{1} p^{2}- 8 \alpha_{1} \alpha_{3}^{3} \omega_{1} p^{3}- \alpha_{1} \alpha_{3} \lambda^{2} \omega_{1} p\\
&\quad - \alpha_{1} \alpha_{3} \lambda \omega_{1} \omega_{3} p- \alpha_{2} \alpha_{3} \lambda^{2} \omega_{2} p+10 \alpha_{1} \alpha_{2} \alpha_{3} \omega_{2} \omega_{3} p^{2}+12 \alpha_{1}^{2} \alpha_{3}^{2} \lambda p^{3}+12 \alpha_{1} \alpha_{3}^{2} \lambda \omega_{3} p^{2}+16 \alpha_{1}^{3} \lambda^{2} p^{2}\\
&\quad +16 \alpha_{1}^{4} \lambda p^{3}+2 \alpha_{1}^{2} \alpha_{3}^{2} \gamma p^{2}+2 \alpha_{1}^{2} \gamma \lambda^{2}+2 \alpha_{2}^{2} \alpha_{3}^{2} \lambda p^{3}+2 \alpha_{3}^{2} \lambda \omega_{1}^{2} p+2 \alpha_{3}^{2} \lambda \omega_{2}^{2} p+20 \alpha_{1}^{2} \alpha_{2} \alpha_{3} \omega_{2} p^{3}\\
&\quad +20 \alpha_{1}^{2} \alpha_{3}^{2} \omega_{3} p^{3}+3 \alpha_{1} \alpha_{3}^{2} \gamma \lambda p+4 \alpha_{1}^{2} \lambda^{3} p+4 \alpha_{1}^{2} \lambda \omega_{2}^{2} p+4 \alpha_{1} \alpha_{2}^{2} \alpha_{3}^{2} p^{4}+4 \alpha_{1} \alpha_{3}^{2} \omega_{1}^{2} p^{2}+4 \alpha_{1} \alpha_{3}^{2} \omega_{3}^{2} p^{2}\\
&\quad +4 \alpha_{2}^{2} \lambda \omega_{1}^{2} p+4 \alpha_{2} \alpha_{3}^{3} \omega_{2} p^{3}+6 \alpha_{1} \alpha_{3}^{2} \lambda^{2} p^{2}+8 \alpha_{1}^{3} \alpha_{3}^{2} p^{4}+8 \alpha_{1}^{3} \gamma \lambda p+8 \alpha_{1}^{3} \omega_{2}^{2} p^{2}+8 \alpha_{1}^{4} \gamma p^{2}+8 \alpha_{1} \alpha_{2}^{2} \omega_{1}^{2} p^{2}\\
&\quad +8 \alpha_{1} \alpha_{2} \alpha_{3} \lambda \omega_{2} p^{2}+\alpha_{2} \alpha_{3} \lambda \omega_{2} \omega_{3} p+\alpha_{3}^{2} \gamma \lambda^{2}+\alpha_{3}^{2} \lambda^{2} \omega_{3} p+\alpha_{3}^{2} \lambda^{3} p\Bigr]
\end{align*}
\begin{align*}
c_{33}&=\frac{1}{4 \alpha_{3}^{3} p^{2}}\Bigl[- 12 \alpha_{1}^{2} \alpha_{2} \omega_{2}^{2} p- 12 \alpha_{1} \alpha_{3}^{3} \omega_{2} p^{2}- 14 \alpha_{1} \alpha_{2}^{2} \alpha_{3} \omega_{2} p^{2}- 2 \alpha_{1}^{2} \alpha_{2} \alpha_{3}^{2} c p- 2 \alpha_{1}^{2} \alpha_{2} \gamma \lambda- 2 \alpha_{1}^{2} \alpha_{3} \lambda \omega_{2} p\\
&\quad - 2 \alpha_{2}^{3} \alpha_{3}^{2} p^{3}- 2 \alpha_{2} \alpha_{3}^{4} c p- 3 \alpha_{3}^{3} \omega_{2} \omega_{3} p- 4 \alpha_{1}^{2} \alpha_{2} \lambda^{2} p- 4 \alpha_{1}^{3} \alpha_{2} \gamma p- 4 \alpha_{1}^{3} \alpha_{3} \omega_{2} p^{2}- 4 \alpha_{2}^{3} \omega_{1}^{2} p- 4 \alpha_{2} \alpha_{3}^{2} \omega_{1}^{2} p\\
&\quad - 6 \alpha_{1}^{2} \alpha_{3} \omega_{2} \omega_{3} p- 6 \alpha_{1} \alpha_{2} \alpha_{3}^{2} \lambda p^{2}- 6 \alpha_{2} \alpha_{3}^{2} \omega_{2}^{2} p- 8 \alpha_{1}^{2} \alpha_{2} \alpha_{3}^{2} p^{3}- 8 \alpha_{1}^{3} \alpha_{2} \lambda p^{2}- \alpha_{1} \alpha_{2} \alpha_{3}^{2} \gamma p\\
&\quad - \alpha_{2} \alpha_{3}^{2} \gamma \lambda- \alpha_{2} \alpha_{3}^{2} \lambda^{2} p- \alpha_{3}^{3} \lambda \omega_{2} p+14 \alpha_{1} \alpha_{2}^{2} \omega_{1} \omega_{2} p+2 \alpha_{2}^{3} \alpha_{3}^{2} c p+2 \alpha_{2} \alpha_{3}^{2} \omega_{3}^{2} p+3 \alpha_{1} \alpha_{2} \alpha_{3} \omega_{1} \omega_{3} p\\
&\quad +3 \alpha_{2}^{2} \alpha_{3} \omega_{2} \omega_{3} p+4 \alpha_{1} \alpha_{3}^{2} \omega_{1} \omega_{2} p+6 \alpha_{2}^{3} \alpha_{3} \omega_{1} p^{2}+6 \alpha_{2} \alpha_{3}^{3} \omega_{1} p^{2}+7 \alpha_{1} \alpha_{2} \alpha_{3} \lambda \omega_{1} p+8 \alpha_{1}^{2} \alpha_{2} \alpha_{3} \omega_{1} p^{2}\\
&\quad +\alpha_{2}^{2} \alpha_{3} \lambda \omega_{2} p+\alpha_{2} \alpha_{3}^{2} \lambda \omega_{3} p\Bigr]
\end{align*}
\begin{align*}
c_{34}&=\frac{1}{4 \alpha_{3}^{3} p}\Bigl[- 12 \alpha_{1} \alpha_{2} \gamma \lambda \omega_{1}- 12 \alpha_{1} \alpha_{3} \lambda \omega_{1} \omega_{2} p- 12 \alpha_{2}^{2} \alpha_{3} \omega_{1} \omega_{2} p^{2}- 16 \alpha_{1} \alpha_{2} \alpha_{3} \gamma \omega_{3} p- 16 \alpha_{3}^{4} \omega_{2} p^{3}- 2 \alpha_{2} \alpha_{3}^{3} \gamma p^{2}\\
&\quad - 2 \alpha_{2} \alpha_{3} \lambda \omega_{2}^{2} p- 20 \alpha_{1}^{2} \alpha_{3}^{2} c \omega_{2} p- 24 \alpha_{1}^{2} \alpha_{2} \gamma \omega_{1} p- 24 \alpha_{1} \alpha_{2} \lambda^{2} \omega_{1} p- 28 \alpha_{1} \alpha_{2} \omega_{1} \omega_{2}^{2} p- 32 \alpha_{1} \alpha_{2} \alpha_{3} \lambda \omega_{3} p^{2}\\
&\quad - 4 \alpha_{1} \alpha_{2} \alpha_{3}^{3} c p^{2}- 4 \alpha_{2}^{2} \alpha_{3}^{2} c \omega_{2} p- 4 \alpha_{2} \alpha_{3}^{3} \lambda p^{3}- 4 \alpha_{2} \alpha_{3} \gamma \lambda \omega_{3}- 4 \alpha_{2} \alpha_{3} \omega_{1}^{2} \omega_{3} p- 4 \alpha_{3}^{4} c \omega_{2} p\\
&\quad - 48 \alpha_{1}^{2} \alpha_{2} \lambda \omega_{1} p^{2}- 6 \alpha_{2} \alpha_{3} \omega_{2}^{2} \omega_{3} p- 8 \alpha_{1} \alpha_{2} \alpha_{3}^{3} p^{4}- 8 \alpha_{2} \alpha_{3} \lambda^{2} \omega_{3} p- 8 \alpha_{3}^{3} \omega_{1} \omega_{2} p^{2}- \alpha_{3}^{2} \omega_{2} \omega_{3}^{2} p\\
&\quad +12 \alpha_{1}^{2} \gamma \lambda \omega_{2}+12 \alpha_{1} \alpha_{2} \alpha_{3}^{2} c \omega_{1} p+12 \alpha_{1} \alpha_{3}^{2} \omega_{2} \omega_{3} p^{2}+12 \alpha_{3}^{2} \omega_{2}^{3} p+16 \alpha_{1}^{2} \alpha_{2} \alpha_{3} \lambda p^{3}+18 \alpha_{1} \alpha_{3}^{2} \gamma \omega_{2} p\\
&\quad +2 \alpha_{2} \alpha_{3}^{2} \lambda \omega_{1} p^{2}+2 \alpha_{2} \alpha_{3}^{2} \omega_{1} \omega_{3} p^{2}+2 \alpha_{2} \alpha_{3}^{3} c \lambda p+2 \alpha_{2} \alpha_{3}^{3} c \omega_{3} p+24 \alpha_{1}^{2} \lambda^{2} \omega_{2} p+24 \alpha_{1}^{2} \omega_{2}^{3} p+24 \alpha_{1}^{3} \gamma \omega_{2} p\\
&\quad +28 \alpha_{1} \alpha_{2} \alpha_{3} \omega_{2}^{2} p^{2}+4 \alpha_{1} \alpha_{2} \alpha_{3} \gamma \lambda p+4 \alpha_{2}^{2} \alpha_{3}^{2} \omega_{2} p^{3}+4 \alpha_{2} \alpha_{3}^{2} \gamma \omega_{1} p+4 \alpha_{2} \alpha_{3} \lambda \omega_{1}^{2} p+4 \alpha_{3}^{2} \lambda \omega_{2} \omega_{3} p\\
&\quad +4 \alpha_{3}^{2} \omega_{1}^{2} \omega_{2} p+48 \alpha_{1}^{3} \lambda \omega_{2} p^{2}+56 \alpha_{1} \alpha_{3}^{2} \lambda \omega_{2} p^{2}+6 \alpha_{3}^{2} \gamma \lambda \omega_{2}+8 \alpha_{1}^{2} \alpha_{2} \alpha_{3} \gamma p^{2}+8 \alpha_{1}^{2} \alpha_{3}^{2} \omega_{2} p^{3}\\
&\quad +8 \alpha_{1} \alpha_{2} \alpha_{3}^{2} \omega_{1} p^{3}+8 \alpha_{1} \alpha_{2} \alpha_{3} \lambda^{2} p^{2}+8 \alpha_{1} \alpha_{3} \omega_{1} \omega_{2} \omega_{3} p+8 \alpha_{2}^{2} \omega_{1}^{2} \omega_{2} p+8 \alpha_{2} \alpha_{3}^{3} \omega_{3} p^{3}+9 \alpha_{3}^{2} \lambda^{2} \omega_{2} p\Bigr]
\end{align*}
}
\subsection*{$r_0,r_1,r_2,r_3$ on $S_p$ ($\omega_1=p\alpha_3$, $\omega_2=q\alpha_3$, $\vartheta=\alpha_3^2$)}
{\footnotesize
\begin{align*}
r_{0}\big|_{S_p}&=q\,\frac{1}{8 p^{3} \left(\gamma + 2 \lambda p\right)^{3} \left(c + p^{2} + q^{2}\right)}\Bigl[\\
&\quad \vartheta^{3}\bigl(- 168 c p^{11}- 240 c p^{9} q^{2}- 264 c^{4} p^{5}- 32 p^{11} q^{2}- 32 p^{7} q^{6}- 40 c^{5} p^{3}- 48 p^{9} q^{4}- 496 c^{2} p^{9}- 560 c^{3} p^{7}- 8 p^{13}\\
&\qquad - 8 p^{5} q^{8}- 80 c^{2} p^{5} q^{4}- 80 c^{2} p^{7} q^{2}- 96 c^{3} p^{3} q^{4}+112 c^{4} p^{3} q^{2}+112 c p^{5} q^{6}+16 c^{2} p^{3} q^{6}+240 c^{3} p^{5} q^{2}\\
&\qquad +32 c p^{7} q^{4}+8 c p^{3} q^{8}\bigr)\\
&\quad +\vartheta^{2}\bigl(- 108 c^{3} \gamma \lambda p^{2} q^{2}- 124 \gamma \lambda p^{8} q^{2}- 140 c \gamma^{2} p^{7}- 172 c^{2} \gamma^{2} p^{5}- 176 c \lambda^{2} p^{9}\\
&\qquad - 20 c \gamma \lambda p^{6} q^{2}- 20 \gamma^{2} p^{9}- 20 \gamma \lambda p^{4} q^{6}- 216 c^{3} \lambda^{2} p^{3} q^{2}- 24 \lambda^{2} p^{11}\\
&\qquad - 24 \lambda^{2} p^{5} q^{6}- 28 \gamma^{2} p^{5} q^{4}- 328 c^{2} \gamma \lambda p^{6}- 368 c \gamma \lambda p^{8}- 4 \gamma^{2} p^{3} q^{6}- 44 \gamma^{2} p^{7} q^{2}\\
&\qquad - 52 c^{3} \gamma^{2} p^{3}- 52 \gamma \lambda p^{10}- 72 \lambda^{2} p^{7} q^{4}- 72 \lambda^{2} p^{9} q^{2}- 8 c \gamma^{2} p^{5} q^{2}- 8 c \lambda^{2} p^{7} q^{2}\\
&\qquad - 88 c^{2} \lambda^{2} p^{5} q^{2}- 92 \gamma \lambda p^{6} q^{4}+104 c \gamma \lambda p^{4} q^{4}+12 c \gamma \lambda p^{2} q^{6}+120 c^{4} \lambda^{2} p^{3}\\
&\qquad +192 c \lambda^{2} p^{5} q^{4}+24 c \lambda^{2} p^{3} q^{6}+304 c^{3} \lambda^{2} p^{5}+32 c^{2} \lambda^{2} p^{7}+36 c^{2} \gamma \lambda p^{2} q^{4}\\
&\qquad +4 c \gamma^{2} p^{3} q^{4}+48 c^{3} \gamma \lambda p^{4}+52 c^{2} \gamma^{2} p^{3} q^{2}+60 c^{2} \gamma \lambda p^{4} q^{2}+60 c^{4} \gamma \lambda p^{2}\\
&\qquad +72 c^{2} \lambda^{2} p^{3} q^{4}\bigr)\\
&\quad +\vartheta\bigl(- 108 \gamma^{2} \lambda^{2} p^{5} q^{2}- 118 \gamma^{2} \lambda^{2} p^{7}- 12 c \gamma^{4} p^{3}- 12 \gamma^{4} p^{5}- 120 c^{3} \gamma \lambda^{3} p^{2}\\
&\qquad - 120 c^{3} \lambda^{4} p^{3}- 128 \gamma \lambda^{3} p^{6} q^{2}- 22 \gamma^{2} \lambda^{2} p^{3} q^{4}- 24 \lambda^{4} p^{5} q^{4}- 24 \lambda^{4} p^{9}\\
&\qquad - 30 c^{3} \gamma^{2} \lambda^{2} p- 32 c \gamma^{3} \lambda p^{4}- 36 \gamma^{3} \lambda p^{4} q^{2}- 4 c \gamma^{3} \lambda p^{2} q^{2}\\
&\qquad - 4 \gamma^{3} \lambda p^{2} q^{4}- 4 \gamma^{4} p^{3} q^{2}- 40 \gamma \lambda^{3} p^{4} q^{4}- 48 \lambda^{4} p^{7} q^{2}- 64 \gamma^{3} \lambda p^{6}\\
&\qquad - 72 c^{2} \lambda^{4} p^{5}- 88 \gamma \lambda^{3} p^{8}+110 c^{2} \gamma^{2} \lambda^{2} p^{3}+112 c \lambda^{4} p^{5} q^{2}+12 c \gamma^{2} \lambda^{2} p^{3} q^{2}\\
&\qquad +22 c \gamma^{2} \lambda^{2} p^{5}+24 c^{2} \gamma^{2} \lambda^{2} p q^{2}+24 c \gamma \lambda^{3} p^{2} q^{4}+24 c \lambda^{4} p^{3} q^{4}+24 c \lambda^{4} p^{7}\\
&\qquad +32 c^{2} \gamma^{3} \lambda p^{2}+56 c^{2} \gamma \lambda^{3} p^{4}+6 c \gamma^{2} \lambda^{2} p q^{4}+88 c \gamma \lambda^{3} p^{6}\\
&\qquad +96 c^{2} \gamma \lambda^{3} p^{2} q^{2}+96 c^{2} \lambda^{4} p^{3} q^{2}+96 c \gamma \lambda^{3} p^{4} q^{2}\bigr)\\
&\quad +\bigl(- 12 c \gamma^{2} \lambda^{4} p^{3}- 14 c \gamma^{3} \lambda^{3} p^{2}- 18 \gamma^{2} \lambda^{4} p^{3} q^{2}- 19 \gamma^{3} \lambda^{3} p^{4}\\
&\qquad - 20 \gamma \lambda^{5} p^{4} q^{2}- 3 c \gamma^{4} \lambda^{2} p- 3 \gamma^{4} \lambda^{2} p^{3}- 36 \gamma \lambda^{5} p^{6}- 42 \gamma^{2} \lambda^{4} p^{5}\\
&\qquad - 7 \gamma^{3} \lambda^{3} p^{2} q^{2}- 8 \lambda^{6} p^{5} q^{2}- 8 \lambda^{6} p^{7}- \gamma^{4} \lambda^{2} p q^{2}+12 c \gamma \lambda^{5} p^{2} q^{2}\\
&\qquad +24 c \gamma \lambda^{5} p^{4}+30 c^{2} \gamma^{2} \lambda^{4} p+32 c \lambda^{6} p^{5}+40 c^{2} \lambda^{6} p^{3}+5 c^{2} \gamma^{3} \lambda^{3}\\
&\qquad +6 c \gamma^{2} \lambda^{4} p q^{2}+60 c^{2} \gamma \lambda^{5} p^{2}+8 c \lambda^{6} p^{3} q^{2}+c \gamma^{3} \lambda^{3} q^{2}\bigr)\Bigr]
\end{align*}
\begin{align*}
r_{1}\big|_{S_p}&=\frac{1}{4 p^{2} \left(\gamma + 2 \lambda p\right)^{2} \left(c + p^{2} + q^{2}\right)}\Bigl[\\
&\quad \vartheta^{2}\bigl(- 12 p^{6} q^{4}- 12 p^{8} q^{2}- 32 c p^{4} q^{4}- 36 c^{2} p^{4} q^{2}- 4 c^{2} p^{2} q^{4}- 4 c^{3} p^{2} q^{2}- 4 p^{10}- 4 p^{4} q^{6}- 44 c p^{6} q^{2}- 8 c p^{8}\\
&\qquad +4 c^{4} p^{2}+4 c p^{2} q^{6}+8 c^{3} p^{4}\bigr)\\
&\quad +\vartheta\bigl(- 16 \lambda^{2} p^{6} q^{2}- 2 c^{2} \gamma^{2} p^{2}- 2 \gamma^{2} p^{2} q^{4}- 20 c \gamma \lambda p^{5}- 24 c^{2} \gamma \lambda p^{3}- 4 c^{3} \gamma \lambda p\\
&\qquad - 40 c^{2} \lambda^{2} p^{4}- 40 c \lambda^{2} p^{6}- 8 c^{3} \lambda^{2} p^{2}- 8 \gamma \lambda p^{3} q^{4}- 8 \gamma \lambda p^{5} q^{2}- 8 \lambda^{2} p^{4} q^{4}\\
&\qquad - 8 \lambda^{2} p^{8}+12 c \gamma^{2} p^{2} q^{2}+2 \gamma^{2} p^{6}+32 c \lambda^{2} p^{4} q^{2}+4 c \gamma \lambda p q^{4}+40 c \gamma \lambda p^{3} q^{2}\\
&\qquad +8 c \lambda^{2} p^{2} q^{4}\bigr)\\
&\quad +\bigl(- 13 \gamma^{3} \lambda p^{3}- 2 \gamma^{4} p^{2}- 24 \gamma \lambda^{3} p^{5}- 29 \gamma^{2} \lambda^{2} p^{4}- 4 \lambda^{4} p^{4} q^{2}- 4 \lambda^{4} p^{6}\\
&\qquad - 5 \gamma^{2} \lambda^{2} p^{2} q^{2}- 8 \gamma \lambda^{3} p^{3} q^{2}- \gamma^{3} \lambda p q^{2}+20 c \gamma^{2} \lambda^{2} p^{2}+3 c \gamma^{3} \lambda p\\
&\qquad +32 c \lambda^{4} p^{4}+4 c^{2} \gamma \lambda^{3} p+4 c^{2} \lambda^{4} p^{2}+4 c \gamma \lambda^{3} p q^{2}+4 c \lambda^{4} p^{2} q^{2}+44 c \gamma \lambda^{3} p^{3}\\
&\qquad +c^{2} \gamma^{2} \lambda^{2}+c \gamma^{2} \lambda^{2} q^{2}\bigr)\Bigr]
\end{align*}
\begin{align*}
r_{2}\big|_{S_p}&=q\,\frac{1}{2 p \left(\gamma + 2 \lambda p\right) \left(c + p^{2} + q^{2}\right)}\Bigl[\\
&\quad \vartheta\bigl(- 2 p^{5}- 2 p q^{4}- 4 p^{3} q^{2}- 8 c p q^{2}+10 c^{2} p+8 c p^{3}\bigr)\\
&\quad +\bigl(- 10 c \lambda^{2} p- 2 \lambda^{2} p^{3}- 2 \lambda^{2} p q^{2}- 5 c \gamma \lambda- \gamma \lambda q^{2}+2 \gamma^{2} p+3 \gamma \lambda p^{2}\bigr)\Bigr]
\end{align*}
\begin{align*}
r_{3}\big|_{S_p}&=q\,\frac{1}{4 p^{2} \left(\gamma + 2 \lambda p\right)^{2} \left(c + p^{2} + q^{2}\right)}\Bigl[\\
&\quad \vartheta^{2}\bigl(- 12 c^{2} p^{4} q^{2}- 36 c^{3} p^{2} q^{2}+12 c^{2} p^{2} q^{4}+12 p^{6} q^{4}+12 p^{8} q^{2}+16 c p^{8}+20 c^{4} p^{2}+24 c p^{4} q^{4}+36 c p^{6} q^{2}\\
&\qquad +4 c p^{2} q^{6}+4 p^{10}+4 p^{4} q^{6}+40 c^{2} p^{6}+48 c^{3} p^{4}\bigr)\\
&\quad +\vartheta\bigl(- 2 \gamma^{2} p^{2} q^{4}- 2 \gamma^{2} p^{6}- 20 c^{3} \gamma \lambda p- 32 c^{2} \lambda^{2} p^{4}- 4 \gamma^{2} p^{4} q^{2}- 4 \gamma \lambda p^{3} q^{4}\\
&\qquad - 4 \gamma \lambda p^{7}- 40 c^{3} \lambda^{2} p^{2}- 8 \gamma \lambda p^{5} q^{2}+10 c^{2} \gamma^{2} p^{2}+16 c^{2} \gamma \lambda p q^{2}+20 c \gamma \lambda p^{5}\\
&\qquad +24 c \gamma \lambda p^{3} q^{2}+32 c^{2} \lambda^{2} p^{2} q^{2}+4 c^{2} \gamma \lambda p^{3}+4 c \gamma \lambda p q^{4}+48 c \lambda^{2} p^{4} q^{2}\\
&\qquad +8 c \gamma^{2} p^{4}+8 c \lambda^{2} p^{2} q^{4}+8 c \lambda^{2} p^{6}\bigr)\\
&\quad +\bigl(- 13 \gamma^{2} \lambda^{2} p^{4}- 16 \gamma \lambda^{3} p^{5}- 3 c \gamma^{3} \lambda p- 3 \gamma^{3} \lambda p^{3}- 4 \lambda^{4} p^{4} q^{2}- 4 \lambda^{4} p^{6}\\
&\qquad - 5 \gamma^{2} \lambda^{2} p^{2} q^{2}- 8 c \gamma^{2} \lambda^{2} p^{2}- 8 \gamma \lambda^{3} p^{3} q^{2}- \gamma^{3} \lambda p q^{2}+16 c \lambda^{4} p^{4}\\
&\qquad +20 c^{2} \gamma \lambda^{3} p+20 c^{2} \lambda^{4} p^{2}+4 c \gamma \lambda^{3} p^{3}+4 c \gamma \lambda^{3} p q^{2}+4 c \lambda^{4} p^{2} q^{2}\\
&\qquad +5 c^{2} \gamma^{2} \lambda^{2}+c \gamma^{2} \lambda^{2} q^{2}\bigr)\Bigr]
\end{align*}
}

\end{document}